\documentclass[aps,prx,reprint,superscriptaddress,nofootinbib,longbibliography,floatfix]{revtex4-2}
\makeatletter\appdef\@mkpream@relax{\let\@endpbox\relax\let\do@row@strut\relax\let\ar@align@mcell\relax}\makeatother

\usepackage[utf8]{inputenc}
\usepackage{amsmath,amssymb,amsfonts,bm}
\usepackage{booktabs,multirow,array,tabularx}
\usepackage{graphicx}
\usepackage{xcolor}
\usepackage[colorlinks=true,linkcolor=blue!50!black,citecolor=blue!50!black,urlcolor=blue!50!black]{hyperref}
\usepackage[capitalise,nameinlink]{cleveref}
\usepackage[noend]{algpseudocode}
\usepackage[normalem]{ulem}
\usepackage[T1]{fontenc}
\usepackage{XCharter}
\usepackage[cmbraces]{newtxmath}
\makeatletter
\newcounter{algorithm}
\renewcommand\thealgorithm{\arabic{algorithm}}
\def\fps@algorithm{tbp}
\def\ftype@algorithm{4}
\def\ext@algorithm{loa}
\def\fnum@algorithm{Algorithm~\thealgorithm}
\newcommand\alg@rulecaption[1]{\hrule height.8pt depth0pt\kern3pt\refstepcounter{algorithm}%
  {\small\leftskip\z@\rightskip\z@\parfillskip\z@ plus1fil\noindent\textbf{\fnum@algorithm}\enskip#1\par}\kern3pt\hrule height.4pt depth0pt\kern3pt}
\newenvironment{algorithm}[1][\fps@algorithm]{\@float{algorithm}[#1]\let\caption\alg@rulecaption}%
  {\par\kern2pt\hrule height.4pt depth0pt\relax\end@float}
\newenvironment{algorithm*}[1][\fps@algorithm]{\@dblfloat{algorithm}[#1]\let\caption\alg@rulecaption}%
  {\par\kern2pt\hrule height.4pt depth0pt\relax\end@dblfloat}
\makeatother
\crefname{algorithm}{Algorithm}{Algorithms}
\usepackage{enumitem}
\setlist{itemsep=1pt,topsep=2pt,leftmargin=*}

\newcommand{\pt}{p_{\mathrm{T}}}
\newcommand{\dEta}{\Delta\eta}
\newcommand{\dPhi}{\Delta\phi}
\newcommand{\dR}{\Delta R}
\newcommand{\sg}{\operatorname{sg}}
\newcommand{\LN}{\operatorname{LN}}
\newcommand{\KL}{\operatorname{KL}}
\newcommand{\Ctx}{\mathcal{C}}
\newcommand{\Hid}{\mathcal{H}}
\newcommand{\enc}{f_{\theta}}
\newcommand{\tea}{f_{\bar\theta}}
\newcommand{\pred}{g_{\phi}}

\newcommand{\ours}{HEP-JEPA2}
\newcommand{\Hbb}{$H\!\to\! b\bar b$}
\newcommand{\Hcc}{$H\!\to\! c\bar c$}
\newcommand{\Hgg}{$H\!\to\! gg$}
\newcommand{\Hfq}{$H\!\to\! 4q$}
\newcommand{\Hlnu}{$H\!\to\!\ell\nu qq'$}
\newcommand{\Tbqq}{$t\!\to\! bqq'$}
\newcommand{\Tbl}{$t\!\to\! b\ell\nu$}
\newcommand{\Wqq}{$W\!\to\! qq'$}
\newcommand{\Zqq}{$Z\!\to\! q\bar q$}
\algrenewcommand\algorithmicrequire{\textbf{Input:}}
\algrenewcommand\algorithmicensure{\textbf{Output:}}
\newcommand{\hjS}{\ours-S}
\newcommand{\hjSd}{\ours-S-distilled}
\newcommand{\hjW}{\ours-W}
\newcommand{\hjD}{\ours-D}
\newcommand{\hjP}{HEP-JEPA-P}

\makeatletter
\def\@join@fmsplit#1#2#3{#2\@if@empty{#2}{}{\comma@space}\frontmatter@footnote{#3}}%
\def\doauthor#1#2#3{%
  \ignorespaces#1\unskip\@listcomma
  \begingroup
   #3%
  \@if@empty{#2}{\endgroup{}{}}{\endgroup{\comma@space}{}{\let\@join\@join@fmsplit#2}}%
  \space \@listand
}%
\makeatother
\begin{document}

\title{HEP-JEPA2: Dissecting Self-supervised Latent Prediction for Collider Physics}

\author{Cyrin Neeraj}
\thanks{These authors contributed equally to this work.}
\email{Contact author: cneeraj@iisertvm.ac.in}
\affiliation{School of Physics, Indian Institute of Science Education and Research Thiruvananthapuram, Vithura, Kerala, 695 551, India}

\author{Jai Bardhan}
\thanks{These authors contributed equally to this work.}
\email{jai.bardhan@cvut.cz}
\affiliation{Czech Institute of Informatics, Robotics and Cybernetics, Czech Technical University in Prague}

\author{Abhiram Tilak}
\thanks{These authors contributed equally to this work.}
\email{abhiram.tilak@research.iiit.ac.in}
\affiliation{Center for Computational Natural Sciences and Bioinformatics, International Institute of Information Technology Hyderabad, Hyderabad 500 032, India}

\author{Subhadip Mitra}
\email{subhadip.mitra@iiit.ac.in}
\affiliation{Center for Computational Natural Sciences and Bioinformatics, International Institute of Information Technology Hyderabad, Hyderabad 500 032, India}
\affiliation{Center for Quantum Science and Technology, International Institute of Information Technology Hyderabad, Hyderabad 500 032, India}

\date{\today}

\begin{abstract}
\noindent Self-supervised pretraining on unlabelled jets promises a single encoder for many collider tasks, trained without simulated labels. Joint-embedding predictive architectures (JEPAs) predict the representations of hidden particles from visible ones; because the targets come from the model itself, the prediction task and targets decide what the encoder learns. Here we dissect this behaviour on jets and introduce \ours{}. Starting from the HEP-JEPA task applied to single particles, we vary one choice at a time and probe what the encoder and teacher retain. We query hidden particles by momentum rank rather than position, deepen the predictor, and mask Cambridge/Aachen subtrees; for the targets, we combine each particle's input features with teacher embeddings at every depth across hidden and visible particles. Together, these changes raise the JetClass frozen linear probe from $66.3\%$ to $80.2\%$. The resulting encoders save over an order of magnitude of labels and improve background rejection over training from scratch in quark/gluon tagging and in fast and full-simulation ATLAS top tagging. Fine-tuned with all labels and generator-level masses, the deepest model matches the best published supervised tagger on JetClass. On the LHC Olympics anomaly-detection benchmark, a fine-tuned encoder yields the largest signal enhancement once sufficient signal is present, while frozen features with boosted trees remain effective below that. Probing across depth shows that early blocks keep particle-level detail while deep blocks encode prong roles and jet class, illustrating how task and target design can guide label-free pretraining for collider physics. Project website: \url{https://hep-jepa.github.io/}.

\end{abstract}

\maketitle

\section{Introduction}
\label{sec:intro}

\noindent Experiments at the Large Hadron Collider probe hard-scattering physics primarily through jets, which are collimated sprays of particles produced by the showering and hadronisation of quarks, gluons, and boosted heavy resonances. Mapping a measured particle cloud back to the initiating parton or decay process is inherently stochastic. Hence, extracting physics from jets usually involves a range of complicated tasks (e.g., object identification, energy and mass calibration, internal substructure reconstruction, and model-independent anomaly searches) performed under conditions where truth labels are either scarce or biased by simulations, or even unavailable altogether. Since every task processes the same input of constituent detector measurements, a foundation model (FM) could learn the general structure of jets once from a large unlabelled dataset. Downstream tasks would then require only a small network trained on the frozen representation, reducing the need for simulated labels.

Pretraining objectives determine how an FM learns from large datasets, setting the limits of what it can do later. For jet physics, various pretraining objectives have been used to build FMs. They differ primarily in their reliance on simulated labels during pretraining. Supervised models require per-jet labels. The Particle Transformer (ParT)~\citep{qu2022part} and Lorentz-equivariant transformers~\citep{brehmer2024lgatrlhc} are pretrained as classifiers on the JetClass dataset~\citep{qu2022part}, a simulated sample of $100$ million jets in ten classes. OmniLearn~\citep{mikuni2024omnilearn,mikuni2025omnilearnprd} adds a generative objective, while its successor OmniLearned~\citep{bhimji2025omnilearned} scales this approach to over a billion jets using both simulations and CMS open data. Self-supervised methods remove the need for labels, though some still rely on a simulator. Resimulation-based learning, for example, contrasts jets that share a hard process but undergo different showering and detector responses~\citep{harris2025resim}. Other self-supervised methods need only unlabelled jets, so they can be pretrained directly on collision data. JetCLR~\citep{dillon2022jetclr} and jBOT~\citep{tsoi2026jbot} align altered views of the same jet using contrastive learning and self-distillation. OmniJet-$\alpha$~\citep{birk2024omnijet,birk2025omnijetntp} predicts constituents sequentially. Masked particle modelling (MPM)~\citep{golling2024mpm,leigh2024mpmv2} reconstructs hidden constituents from the rest of the jet. Joint-embedding predictive architectures (JEPAs)~\citep{lecun2022path,assran2023ijepa} also hide a portion of the jet, but predict its latent representation rather than the constituents themselves~\citep{jjepa2024,bardhan2025hepjepa,jetparticlejepa2026}. HEP-JEPA~\citep{bardhan2025hepjepa}, which we introduced previously, belongs to this family. Recent comparative studies demonstrate that no single objective dominates across all regimes and that combining complementary objectives can improve downstream performance~\citep{birk2025omnijetntp,objectives2026}. Yet the field still lacks a mechanistic understanding of \emph{what} these objectives force an encoder to retain or discard during training, why seemingly sensible architectural choices fail, and how to design or combine pretraining signals in a principled way.

\begin{figure*}[t]
\centering
\includegraphics[width=\linewidth]{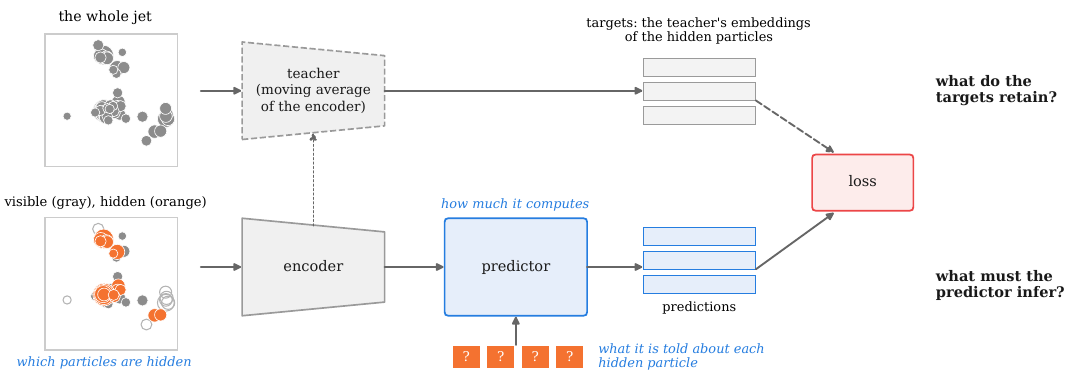}
\caption{\textbf{A joint-embedding predictive architecture on a jet, and where the design choices of this paper act.} We show the schematic of a JEPA forward pass on one top-quark jet in the $(\dEta,\dPhi)$ plane.
The teacher sees the whole jet and the encoder only the visible particles (grey). The predictor receives the encoder's embeddings and one query per hidden particle (orange) and predicts the teacher's embeddings of the hidden particles. Blue labels mark the choices studied in \cref{sec:task}: which particles are hidden, what the predictor is told, and how much it computes. \Cref{sec:targets} studies what the targets retain.}
\label{fig:overview}
\end{figure*}

Among self-supervised paradigms, JEPAs appear conceptually well-suited to jets: by predicting hidden constituents (targets) in latent space rather than reconstructing raw inputs, they avoid discrete input tokenisation and should, in principle, discard unpredictable detector noise in favour of global jet physics~\citep{bardhan2025hepjepa,jetparticlejepa2026}. Yet how a particle-level JEPA actually behaves on jets remains poorly understood. Because a JEPA trains its encoder solely through a predictor matching targets from a moving-average teacher, the objective sets up a self-reinforcing loop governed by two coupled questions (\cref{fig:overview}). The first is \emph{what the predictor must infer}: whenever spatial queries, shallow predictors, or contiguous chain masks allow hidden particles to be interpolated from nearby visible neighbours, the encoder has no incentive to represent global jet structure. The second is \emph{what the targets retain}: particle-level observables rewarded only weakly by the pretext task, such as track displacement, particle identity, and electric charge, are progressively discarded from the evolving targets alongside noise.

In \cref{sec:building}, we dissect both mechanisms by pairing controlled pretraining experiments on JetClass with representation-level diagnostics that track single-particle jet context and per-block teacher retention throughout training. Resolving each failure mode systematically yields \ours, a grounded JEPA model. Hidden-particle momentum-rank queries, a deeper predictor, and Cambridge/Aachen subtree masking force the encoder to capture global jet structure, while grounding predictions in a frozen codebook of particle input features alongside multi-depth teacher targets and context self-distillation across every block reduces forgetting and separates shallow particle detail from deep jet abstraction. Ablations confirm that input-space grounding and multi-depth latent prediction are genuinely complementary (\cref{sec:recipe,app:mpm}). Scaling studies further show that deeper encoders outperform wider ones at half the parameters and compute, while distilling a frozen large encoder into a compact one retains much of the representation gain at small-model inference cost (\cref{sec:scaling}).

Across a broad suite of benchmarks (\cref{sec:benchmarks}), \ours{} provides frozen representations that save more than an order of magnitude of labelled data on JetClass. The pretrained encoders transfer to quark/gluon tagging and, through label-free distillation, to kinematics-only top tagging in fast and full ATLAS simulation, improving background rejection over training from scratch. Fine-tuned with all labels and generator-level particle masses, the deep encoder matches the strongest supervised taggers on JetClass. In weakly supervised anomaly detection, frozen features find smaller signals on JetClass than standard observables. On the LHC Olympics, a fine-tuned encoder gives the largest signal enhancement once enough signal is present, while frozen features with boosted trees remain effective below that. Probing the frozen encoders directly (\cref{sec:physics}) further shows that the learned representations span energy-flow polynomials and resolve particle-level subjets and top-decay prong roles. Information is organised by depth, from particle properties in the shallow blocks to decay structure and jet class in the deep blocks, so different analyses can draw on different blocks of the same encoder. We summarise our conclusions and limitations in \cref{sec:conclusion}.

\section{Building \ours}
\label{sec:building}

\noindent Applying a particle-level JEPA to jets brings four difficulties. First, the prediction task decides what the encoder must represent. If the predictor can predict each hidden particle from the visible particles next to it, the encoder does not need to describe the jet or the identity of its particles (\cref{sec:task}). Second, hiding windows of a chain through the particles often cuts a prong into pieces or hides it entirely (\cref{sec:emissions}). Third, the targets of a JEPA are defined by the model itself. The predictor can then reach a low loss by predicting the average of a hidden particle's neighbours, without determining what the particle is (\cref{sec:grounding}). Fourth, these targets contain only what the encoder currently encodes, so particle properties that the task does not reward can disappear from them during training (\cref{sec:targets}).

\Cref{sec:jepa} recalls how a JEPA works, how we measure a representation, and our particle-level starting point. \Cref{sec:task,sec:targets} address the four difficulties in turn, \cref{sec:recipe} collects the resulting \ours{} architecture.
Readers interested primarily in the final architecture and the downstream results may skip directly to \cref{sec:recipe}.

\subsection{Joint-embedding predictive architectures}
\label{sec:jepa}

\noindent A JEPA learns from unlabelled jets by hiding part of each jet and predicting the hidden part in representation space. For a jet $\mathcal{X} = \{x_1, \dots, x_N\}$ of $N$ constituent particles, the constituents are partitioned into a visible context set $\Ctx \subset \mathcal{X}$ and one or more hidden target regions $\Hid_1, \dots, \Hid_M \subset \mathcal{X} \setminus \Ctx$. Three networks participate in pretraining: an \emph{encoder}, a \emph{teacher}, and a \emph{predictor} (see \cref{fig:overview}). The encoder $\enc$ sees only the visible particles and produces an embedding $h^{(\ell)}_i$ of each particle after every block $\ell$. The teacher $\tea$ is a copy of the encoder whose weights are a moving average of the encoder's weights; it sees the whole jet and produces embeddings $\bar h^{(\ell)}_i$ of all particles. We drop the superscript $\ell$ when we refer to the last block.
The predictor $\pred$ predicts each hidden region $\Hid_m$ in a separate pass, taking the encoder's embeddings together with one query $q_j$ per hidden particle to specify which particle to predict. It outputs a prediction $\hat y_j$ of the teacher's embedding of that particle. The loss is
\begin{align}
\mathcal{L}_{\mathrm{lat}} &= \mathop{\mathbb{E}}_{\mathcal{X},m}\Bigl[\frac{1}{|\Hid_m|}\sum_{j\in\Hid_m} d\bigl(\hat y_j,\, y_j\bigr)\Bigr],\quad y_j=\sg\bigl[\LN(\bar h_j)\bigr], \nonumber\\
\bar\theta &\leftarrow m\,\bar\theta + (1-m)\,\theta,
\label{eq:jepa}
\end{align}
where $y_j$ is the latent target of hidden particle $j$, $d$ is the smooth-$L_1$ distance averaged over channels, $\LN$ is a layer normalisation without learned parameters, $\sg[\cdot]$ is the stop-gradient operation that stops the gradient flow, and the expectation runs over jets and over the hidden regions of each jet so that every region has the same weight whatever its number of particles. The teacher's weights $\bar\theta$ are an exponential moving average of the encoder's weights $\theta$, with momentum $m$ close to one, and only the encoder and the predictor receive gradients. Intuitively, the encoder must describe the visible particles well enough for the predictor to infer what the teacher, which sees the whole jet, says about the hidden ones. The moving-average teacher and the narrow predictor prevent the trivial solution in which every embedding is the same \citep{grill2020byol,assran2023ijepa}. After pretraining, only the encoder is kept.

Because the pretraining loss does not tell us how useful a representation is, we directly evaluate the frozen encoder without updating its weights, using two cheap, complementary read-outs on pooled jet features (the concatenated maximum and mean of each of the encoder's last four blocks, evaluated on the 5M validation jets from 1M labelled jets; \cref{app:details-readouts}). The linear probe fits a single linear classifier to predict the jet label. Because a linear layer cannot extract new nonlinear features on its own, its accuracy tests whether the pretrained encoder has already made different jet classes linearly separable, and it serves as a reliable proxy for downstream performance across our models (\cref{sec:benchmarks}). The kNN read-out trains no parameters at all and assigns each jet the class of its nearest labelled neighbours. It probes the local geometry of the embedding space directly, testing whether jets of the same class cluster close together, a property that linear separability does not guarantee and that matters directly for retrieval and anomaly scoring. Every design choice in this section is guided by these two read-outs on the validation jets, keeping the test jets untouched for \cref{sec:benchmarks}. Neither read-out explains why a change helps, so we pair them with targeted diagnostics that inspect what the frozen networks encode, such as how much jet-level information sits in a single particle's embedding or which particle properties the teacher keeps during training.
\medskip

\noindent \textbf{Baseline - A minimal particle-level JEPA:} HEP-JEPA \citep{bardhan2025hepjepa} applied this architecture to jets using patches of eight particles as the units that are hidden and predicted. To work directly at the particle level, we start from a variant called \texttt{\hjP}, which embeds each of up to 80 particles separately from its 17 features with a small network and is pretrained without labels on JetClass \citep{qu2022part} (100M simulated anti-$k_\mathrm{T}$ $R=0.8$ jets with $\pt\in[500,1000]$\,GeV from ten processes; every model in this paper is pretrained for four passes, or 238k steps of 1680 jets, \cref{app:details-arch}). It retains the prediction task of HEP-JEPA, including its masking, its queries, and a predictor of six blocks at half the encoder's width, while using the encoder, input features, and training schedule of the later steps. As a result, \hjP{} is not the published HEP-JEPA model, and \cref{app:start} lists every difference. Evaluated on the validation jets, \hjP{} reaches $66.3\%$ with the linear probe and $52.9\%$ with the kNN read-out (\cref{fig:ladder}).

\subsection{What the predictor must infer}
\label{sec:task}

\noindent
Let us start with the predictor network first. Since the encoder receives gradients only through the predictor, what it learns depends on what the predictor is told about each hidden particle (\cref{sec:queries}), how deep the predictor is (\cref{sec:depth}), and which particles are hidden (\cref{sec:emissions}). We investigate these in the following.

\subsubsection{Queries}
\label{sec:queries}

\begin{figure}[t]
\centering
\includegraphics[width=\linewidth]{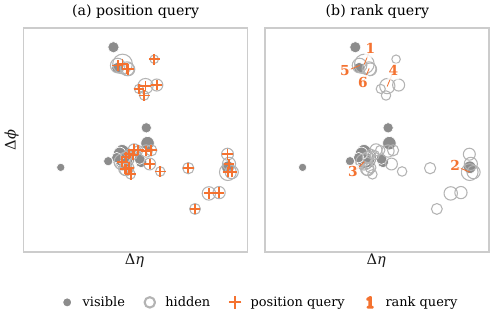}
\caption{\textbf{A position query lets the predictor infer a hidden particle from its neighbours; a rank query does not.} One jet in the $(\dEta,\dPhi)$ plane, with visible particles filled and hidden particles open. (a) \hjP{} gives the predictor each hidden particle's coordinates (crosses). (b) From step 1 onwards, the predictor receives only the hidden particles' $\pt$ rank among themselves (numbers, hardest first) and must infer their positions.}
\label{fig:querytypes}
\end{figure}

\noindent Each hidden particle is specified to the predictor by a query. In image JEPAs, that query is simply the position of the hidden patch \citep{assran2023ijepa}. Following this, \hjP{} supplies the angular coordinates $(\dEta,\dPhi)$ of each hidden particle, which we call a \emph{position query} (\cref{fig:querytypes}a). In a jet, however, a particle's coordinates are themselves informative features, and nearby particles tend to share similar kinematics. Knowing where a hidden particle sits already lets the predictor guess much of it from its visible neighbours.

\begin{figure*}[t]
\centering
\includegraphics[width=\linewidth]{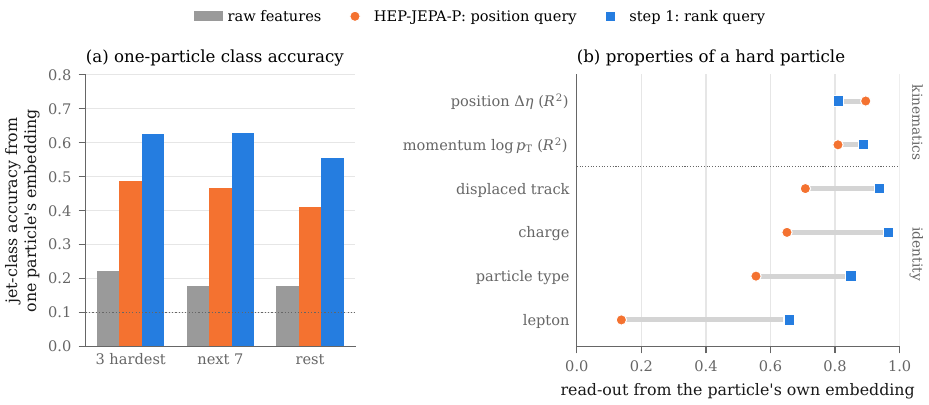}
\caption{\textbf{The query determines which particle properties the encoder retains.} Frozen encoders of \hjP{} (position query) and step 1 (rank query). (a) One-particle class accuracy of a linear read-out predicting the jet class from the last-block embedding of a single particle, grouped into the three hardest particles, the next seven, and the rest. Grey bars show raw particle features and the dotted line marks random guessing among ten classes. (b) Linear read-outs of a hard particle's own properties from its embedding, showing $R^2$ for pseudorapidity and momentum alongside accuracy for track displacement ($|d_0/\sigma_{d_0}|>3$, balanced), charge, particle type (recall averaged over the five types), and leptons (recall). Position queries keep the particle's position but encode its identity poorly, whereas rank queries keep identity and spread jet-level information across every particle.}
\label{fig:queries}
\end{figure*}

To see how this shapes the representation, we probe the frozen encoder with two diagnostics (\cref{fig:queries}). The first is the one-particle class accuracy, which tests how much jet-level information lives in a single particle's last-block embedding. We fit a linear read-out from one particle at a time to predict the jet class, evaluated separately on the three hardest particles, the next seven, and the rest. On raw particle features, even the hardest particles reach only $22\%$ (compared with $10\%$ for random guessing), so a high score means the embedding has absorbed global jet context. The second diagnostic reads out a particle's own properties from its embedding, testing its position, type, charge, track displacement from the collision point, and lepton identity.

With position queries, hard-particle embeddings encode pseudorapidity and momentum well, yet capture particle type, charge, and track displacement poorly, and miss most leptons (\cref{fig:queries}). Each embedding still carries some information about the jet label. Given a hidden particle's coordinates, the predictor can interpolate its direction and momentum from nearby visible particles, but it cannot tell from coordinates alone whether that particle is a kaon from a charm decay or a radiated photon. Because the encoder retains only what the predictor uses, it keeps kinematics and discards particle identity.

We therefore replace position queries with rank-based ones, as in MPMv2~\citep{leigh2024mpmv2}. In a rank-based query, each hidden particle is identified only by its rank in transverse momentum $\pt$ among the hidden particles of that jet (\cref{fig:querytypes}b). Counting ranks within the hidden set alone avoids leaking which of the hardest particles in the jet remain visible. Each rank corresponds to a learned query vector, so the predictor might be asked, for example, for the third-hardest hidden particle without being told where it lies. We hypothesise that because the visible inputs are given relative to the full jet, inferring where the $k$-th hardest hidden particle sits requires surveying the whole visible jet to see where momentum is missing and what kind of jet it belongs to. That global task guides the encoder to store jet-wide context and particle identity in its embeddings.

Switching to rank queries produces the largest single gain in our design (step 1 in \cref{fig:ladder}), raising the linear probe by $+8\%$ and the kNN read-out by $\sim 13\%$. The encoder now preserves particle identity, and individual particle embeddings describe the jet far better, with the one-particle class accuracy of the hardest particles rising from $0.49$ to $0.63$ (\cref{fig:queries}). Pseudorapidity is the only property encoded slightly less accurately, as the new query no longer relies on coordinates.

\subsubsection{Predictor depth}
\label{sec:depth}

\noindent Predictor depth directly affects what the encoder learns. A shallow predictor has only a few layers to map visible embeddings to hidden ones, so it favours simple combinations of neighbouring particles and encourages the encoder to keep local correlations. A deeper predictor can infer a hidden particle from a global description of the jet, letting the encoder build one. In a controlled comparison on a preliminary configuration (\cref{app:depth}), increasing predictor depth from three blocks to twelve raises the one-particle class accuracy of the hardest particles from $0.59$ to $0.64$ and improves the linear probe by $2.6$ points. Because the twelve-block predictor also has more parameters, this comparison does not separate depth from size. We therefore move from six blocks of width 64 to 22 blocks of width 48 (step 2), which gains $\sim 1\%$ on the linear probe while narrowing the predictor and roughly doubling its parameter count.

\subsubsection{C/A subtree masking}
\label{sec:emissions}

\begin{figure}[t]
\centering
\includegraphics[width=\linewidth]{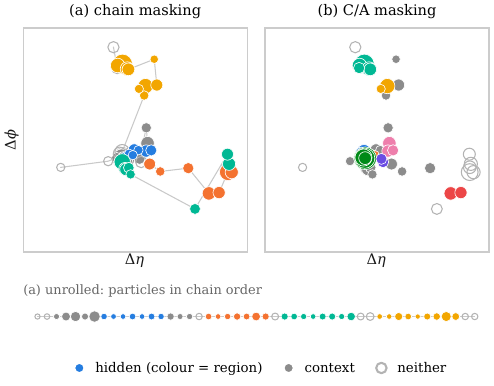}
\caption{\textbf{Chain masking cuts across prongs, whereas C/A subtree masking hides compact angular subtrees.} One top-quark jet in the $(\dEta,\dPhi)$ plane, with marker area proportional to $\sqrt{\pt}$. Coloured points mark hidden particles (one colour per hidden region), filled grey points mark visible context particles, and open circles mark particles in neither set. (a) Chain masking hides four contiguous windows along a nearest-neighbour path through the particles (grey line), unrolled in the strip below; each window is contiguous along the chain yet spans several prongs in the plane. (b) C/A subtree masking hides disjoint subtrees of the Cambridge/Aachen clustering, subject to $\pt$ and leading-subjet caps.}
\label{fig:masking}
\end{figure}

\noindent HEP-JEPA hides particles by \emph{chain masking}. The particles are arranged on a chain that starts at the particle with the smallest $\dEta+\dPhi$ and always steps to the nearest unvisited particle. Four contiguous windows along this chain are hidden (\cref{fig:masking}a). A chain is a one-dimensional path through a two-dimensional, hierarchical jet, so a single window often cuts across several angular branches or sweeps up an entire prong. When a window slices across branches, hidden particles still have visible neighbours from the same branch that can provide a local shortcut; when it covers a whole prong, no visible particle of that prong remains to predict it from. With these wide chain windows, an entire soft-drop prong is hidden in $27\%$ of jets (\cref{app:masking-stats}).

We therefore hide angular subtrees instead. We cluster each jet with the Cambridge/Aachen (C/A) algorithm \citep{dokshitzer1997ca,wobisch1998ca}, which merges particles in order of their angular distance. C/A clustering follows the approximate angular ordering of QCD radiation, and each subtree groups angularly close particles into one branch of the clustering tree. The Lund plane \citep{dreyer2018lund} and soft-drop grooming \citep{larkoski2014softdrop} rely on the same structure. The sampler visits the internal subtrees in random order. It hides a subtree if it does not overlap those already hidden and carries at most a set fraction of the momentum of the jet and of either leading subjet. It stops once the hidden particles reach a target fraction, drawn at random for each jet (\cref{fig:masking}b; \cref{app:masking-strategies} gives the values). We expect that hiding a full angular subtree removes this local same-branch shortcut so the predictor must infer the hidden region from the rest of the jet, while the momentum caps make it rare for a whole prong to be hidden. With C/A subtree masking, an entire soft-drop prong is hidden in only $10\%$ of jets.

Switching to C/A subtree masking, together with a wider $k_{\mathrm{T}}$-ordered context window, raises the linear probe by $1.5\%$ and the kNN read-out by $5.3\%$, the largest kNN jump after rank queries (\cref{fig:ladder}). A control run that keeps the earlier $\dR$-chain context window attributes $+0.7\%$ on the linear probe and $+3.4\%$ on the kNN read-out to C/A subtree masking alone (\cref{app:masking-improvement}). On the preliminary configuration (\cref{app:depth}), we also compare with chain masking using smaller $k_{\mathrm{T}}$-chain windows that hide whole prongs at about the same rate. Switching to C/A subtree masking still adds $1.3\%$ on the linear probe (\cref{app:masking-improvement}).

\subsection{What the targets retain}
\label{sec:targets}

\begin{figure*}[t]
\centering
\includegraphics[width=\linewidth]{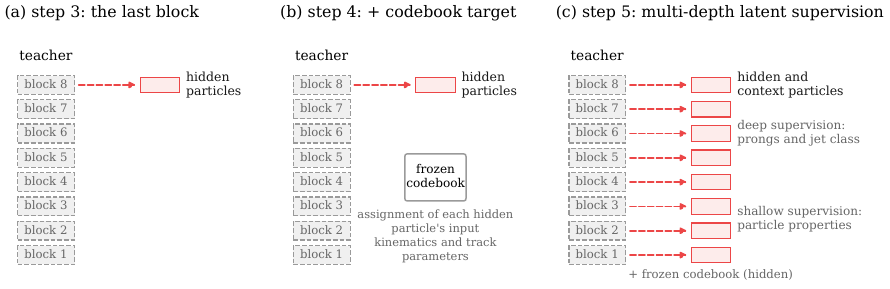}
\caption{\textbf{Adding a codebook target and multi-depth latent supervision with context self-distillation to last-block latent prediction.} (a) Up to step~3, the predictor regresses the teacher's last-block embedding of each hidden particle. (b) Step~4 adds the codebook target, the assignment of each hidden particle's input kinematics and track parameters to a frozen codebook. (c) In step~5, the teacher's embeddings after several blocks (blocks~2, 4, 6 and 8, then every block) provide multi-depth latent supervision for both hidden and context particles, alongside the codebook target. The shallow teacher blocks encode the properties of each particle, and the deep ones the prong roles and the class of the jet.}
\label{fig:targets}
\end{figure*}

\begin{figure}[t]
\centering
\includegraphics[width=\linewidth]{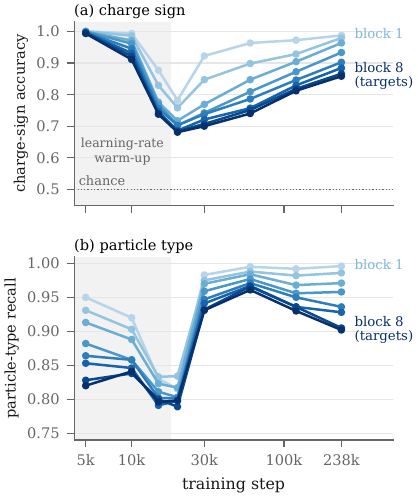}
\caption{\textbf{The teacher forgets particle detail that the task does not reward} (step 3). Properties of each particle read out from each block of the teacher by a small network, at checkpoints saved during pretraining (gray band: learning-rate warm-up). Light to dark: block 1 to block 8, whose embeddings are the targets. (a) Charge sign of charged particles (balanced accuracy, chance $0.5$). Every block loses the sign around the end of the warm-up, and the deep blocks recover it only partly. (b) Particle type (recall averaged over the five types). It drops at the same time, and at the end of training each deeper block encodes it less well.}
\label{fig:forgetting}
\end{figure}

\noindent Next, we study the predictor's targets (\cref{fig:targets}). In a supervised classifier, discarding task-irrelevant detail through an information bottleneck is desirable. In a self-supervised JEPA, however, predicting masked particles from visible ones is only a proxy for downstream jet physics. Because the loss rewards only what is mutually predictable across the mask boundary, the teacher's last block can discard real physical signatures that are weakly predictable from the rest of the jet, such as displaced tracks from heavy-flavour decays or isolated particle species. Once those properties disappear from the targets, the encoder has no supervision to retain them.
To see this, we follow the targets through training and audit the teacher. At checkpoints saved during pretraining, small read-outs predict the properties of each particle from the teacher's embedding after every block. The clearest signal is the sign of a charged particle's charge (\cref{fig:forgetting}a). Early in training, every block of the teacher encodes it almost perfectly. Around the end of the learning-rate warm-up, the accuracy drops in every block. The shallow blocks recover, but the deep blocks, which provide the targets, recover only partly.
The teacher encodes a property early in training and loses it later. The particle type, which matters for tagging, behaves in the same way (\cref{fig:forgetting}b). It drops in every block at the end of the warm-up, and at the end of training the first block of the teacher encodes it almost perfectly while each deeper block encodes it less well.

The charge sign itself is not something a tagger needs; it is a clean test of the mechanism. It is only weakly predictable from the rest of the jet and no term of the objective rewards it, so it disappears from the targets, and the encoder, trained only on the targets, loses it as well. This matches theoretical analyses of JEPA training dynamics, where objectives favour predictable directions over high-variance ones and representation directions persist only while gradient drive outweighs decay \citep{littwin2024jepabias,costa2026drivedecay}. The same mechanism acts on properties that matter for classification. The flavour of a jet shows in the displacement of individual tracks and in the types of individual particles.\footnote{A small four-block supervised transformer trained on 300k JetClass jets loses eight points of accuracy when track-displacement features are removed.} These are real physical signatures that the prediction task rewards too weakly for the teacher to retain. Crucially, the remedy is not to stop the last block from compressing detail altogether, since forcing block~8 to keep local particle detail degrades jet-level semantics (\cref{app:twobytwo}). Instead, the targets should preserve physical particle properties while freeing deep blocks to shed low-level coordinates in favour of jet-level structure.

\subsubsection{Grounding in particle features}
\label{sec:grounding}

\noindent One way to keep physical particle properties in the targets is to ground them directly in each particle's input features, which also addresses a second limitation of purely latent regression. The regression loss of \cref{eq:jepa} could be minimised by predicting the average whenever several particles plausibly occupy a hidden region. Since the teacher's embeddings vary smoothly across a jet, averaging nearby visible particles already gives a reasonable approximation. We compare the predictor from the previous step with a simple baseline that is given each hidden particle's position and averages the teacher embeddings of the three nearest visible particles (\cref{app:grounding}). The trained predictor beats this local average by only a modest margin. Pure latent regression therefore leaves weak pressure to sharpen predictions beyond local interpolation.

To penalise averaging and anchor predictions to the hidden particle's kinematics and track parameters,
we add an auxiliary loss computed directly from those input features (\cref{fig:targets}b).
A linear head maps each prediction $\hat y_j$ to logits $z_j=W_c\hat y_j+b_c$ over the $K$ centroids of a frozen codebook and is trained to match the particle's soft assignment via the Kullback--Leibler (KL) divergence:
\begin{align}
\pi_{jk} &= \frac{e^{-\lVert u_j - \mu_k\rVert^2 / T}}{\sum_{k'} e^{-\lVert u_j - \mu_{k'}\rVert^2 / T}}, \nonumber\\
\mathcal{L}_{\mathrm{code}} &= \frac{1}{\log K}\,\mathop{\mathbb{E}}_{x,m}\Bigl[\frac{1}{|\Hid_m|}\sum_{j\in\Hid_m}\KL\bigl(\pi_j \,\Vert\, \operatorname{softmax}(z_j)\bigr)\Bigr],
\label{eq:code}
\end{align}
where $u_j$ collects the kinematic and track-displacement features of hidden particle $j$ (\cref{app:details-arch}), $\mu_k$ are the $K=16384$ centroids from a frozen $k$-means codebook following MPMv2 \citep{leigh2024mpmv2}, and $T$ is a temperature. The soft assignment $\pi_j$ defines a distribution over centroids, and the factor $1/\log K$ scales the loss to lie between zero and about one.
We call $\mathcal{L}_{\mathrm{code}}$ the codebook grounding loss.
Setting $T$ to twice the cluster variance makes $\pi_j$ the posterior of a Gaussian mixture centred on the codebook, concentrating each particle's target on roughly ten centroids on average (\cref{app:details-arch}). Unlike a regression loss, which collapses uncertainty into a single intermediate vector, predicting a distribution over discrete cells lets the model place probability on several plausible particles at once while penalising probability mass placed in between. The weight of the codebook target decreases during training (\cref{eq:total}) so that the latent targets take a larger share over time, though the codebook target is never switched off. Similar decaying or auxiliary training-time grounding losses have been used in speech JEPAs \citep{gmmjepa2026} and robotic JEPA world models \citep{psgjepa2026}, with the grounding head discarded after pretraining.

Adding the codebook target (step 4 in \cref{fig:ladder}) gains more than a point on the linear probe and two points on the kNN read-out, while widening the predictor's margin over this local-average baseline. Single-particle linear read-outs likewise confirm that each particle's embedding predicts both its own momentum and the jet class more accurately (\cref{app:grounding}). The largest gains appear in $W$ bosons and in Higgs decays to four quarks or charm quarks, the classes most strongly separated by the prong kinematics and displaced tracks represented in the codebook.

Even so, the codebook target does not stop forgetting. It covers only kinematics and track parameters, so it gives no reward for other particle properties. In the deep blocks, charge is encoded even less well than before (\cref{fig:depth}a, step 4; \cref{app:grounding}). Preserving the full set of particle properties requires targets that still carry them, which the teacher's shallower blocks already provide.

\subsubsection{Multi-depth latent supervision}
\label{sec:everydepth}

\noindent Standard JEPA training supervises the predictor only with the teacher's last block, where particle properties such as charge and type have already faded (\cref{fig:forgetting}). Those properties remain intact in the teacher's shallow blocks, which receive no supervision signal. Relying on the last block alone also asks one layer to do two conflicting jobs. Downstream tasks read jet-level features from it, while the prediction loss asks it to supply per-particle detail. Following V-JEPA~2.1 \citep{vjepa21}, we introduce two mechanisms. First, we apply \emph{multi-depth latent supervision}: the predictor is supervised by embeddings from multiple teacher blocks, and the encoder's embeddings from those same blocks are fed into the predictor (\cref{fig:targets}c), a form of deep supervision \citep{lee2015dsn}. Second, we add \emph{context self-distillation}, in which the predictor also regresses the teacher's embeddings at the context particles $\Ctx$. For $D$ supervised blocks $\ell_1<\dots<\ell_D=L$, where $L$ is the last block, the multi-depth teacher representation of particle $i$ is $y_i = \sg\bigl[\LN(\bar h^{(\ell_1)}_i);\dots;\LN(\bar h^{(\ell_D)}_i)\bigr]$, and the masked latent and context self-distillation losses are
\begin{align}
\mathcal{L}_{\mathrm{lat}} &= \mathop{\mathbb{E}}_{\mathcal{X},m}\Bigl[\frac{1}{|\Hid_m|}\sum_{j\in\Hid_m} d\bigl(\hat y_j, y_j\bigr)\Bigr], \nonumber\\
\mathcal{L}_{\mathrm{ctx}} &= \mathop{\mathbb{E}}_{\mathcal{X},m}\Bigl[\frac{1}{|\Ctx|}\sum_{i\in\Ctx} \frac{1}{\sqrt{n_i}}\,d\bigl(\hat y^{\,\mathrm{ctx}}_i, y_i\bigr)\Bigr],
\label{eq:dense}
\end{align}
where $[\,\cdot\,;\cdot\,]$ concatenates the normalised embeddings of the supervised blocks, $\hat y^{\,\mathrm{ctx}}_i$ is the predictor's output at context particle $i$ in the pass that predicts hidden region $\Hid_m$, and $n_i\geq 1$ is the number of steps along the $k_{\mathrm{T}}$ chain from context particle $i$ to the nearest particle of $\Hid_m$ (counting every particle of the jet, so that context particles closest to the hidden region carry the largest weight). The codebook head of \cref{eq:code} reads only the last-block slice $\hat y^{(L)}_j$ of the prediction. Shallow supervision keeps each particle's embedding close to its input properties, while deep supervision rewards jet-level structure.

\begin{figure*}[t]
\centering
\includegraphics[width=\linewidth]{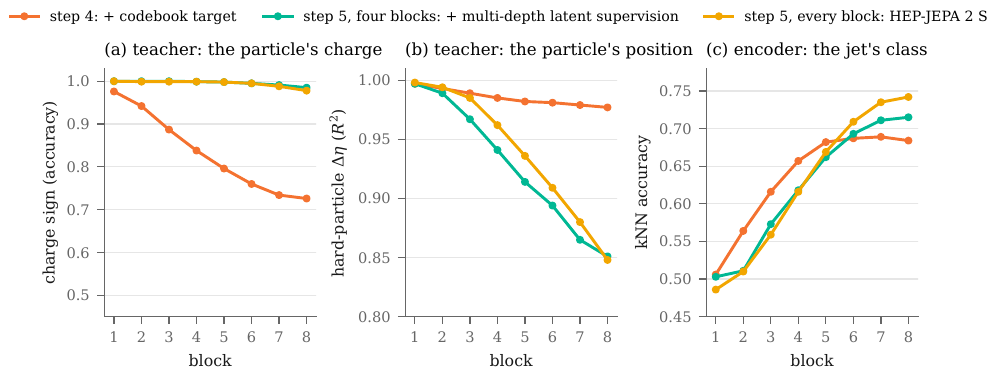}
\caption{\textbf{With multi-depth latent supervision and context self-distillation, the shallow blocks keep particle detail and the deep blocks encode the jet class.} Read-outs from every block at the end of training, comparing the codebook model (step~4) with step~5 at four supervised blocks and at every block (\hjS{}). (a) Teacher blocks: accuracy of the charge sign. With multi-depth supervision every block keeps the sign, whereas with the codebook target alone each deeper block encodes it less well. (b) Teacher blocks: $R^2$ of a hard particle's $\dEta$. With multi-depth supervision, the deep blocks encode the particle's position less tightly. (c) Encoder blocks: kNN accuracy of the jet class on the [max, mean] of each block's particle embeddings, with 20 neighbours and 16k reference and 4k query validation jets, a smaller version of the kNN read-out of \cref{fig:ladder}. With multi-depth supervision, the class information increases up to the last block.}
\label{fig:depth}
\end{figure*}

With both terms active, every block of the teacher retains the charge sign at the end of training (\cref{fig:depth}a). At the same time, the deep blocks encode a hard particle's position less tightly (\cref{fig:depth}b). Because the predictor can draw per-particle detail from the shallow blocks, the deep blocks no longer need to carry it and can represent the jet instead. Class accuracy from the encoder blocks then rises all the way to the final block, whereas with the codebook target alone it flattens after the fifth block (\cref{fig:depth}c).

Neither term works on its own. In four runs on a simpler configuration without the codebook, which add each term alone or both together (\cref{app:twobytwo}), either term alone shifts the linear probe by only $+0.16$ and $+0.20$ points, while both together gain $2.4$ points. Applying context self-distillation at the last block alone pins the final layer to local particle properties (impact-parameter $R^2$ rises from $0.25$ to $0.70$ at block~8), which restricts jet-level abstraction and lowers the kNN accuracy by three points. V-JEPA~2.1 reports the same trade-off between dense local detail and global recognition when its context-token loss is used without multi-depth supervision \citep{vjepa21}. Multi-depth latent supervision alone constrains only hidden particles. Properties that cannot be inferred from the context particles, such as a track's charge sign, still receive no reward at any depth and fade in every block. When both terms are combined, the shallow blocks retain the particle properties (block~1 impact-parameter $R^2$ reaches $0.88$, and charge sign stays at $1.00$ across every block) while the deeper blocks shed local detail (impact-parameter $R^2$ drops to $0.45$ at block~8), raising the kNN accuracy by $2.7$ points alongside the $2.4$-point linear-probe gain.

Adding multi-depth latent supervision and context self-distillation on top of the codebook model raises the linear probe by $1.6$ points overall and the kNN read-out by $2.4$ points. We reached this configuration in three stages. First, introducing both terms across four teacher blocks (blocks~2, 4, 6 and 8) gains $0.9$ points on the linear probe and $1.2$ points on the kNN read-out. Second, the predictor must now output four 128-dimensional representations per particle, so doubling its width from 48 to 96 adds another $0.5$ points on the linear probe ($+0.4$ on kNN). Third, extending supervision to all eight blocks adds only $0.25$ points on the linear probe but lifts the kNN read-out by $0.8$ points and sharpens the deep-block diagnostics. One-particle class accuracy rises from $0.71$ to $0.73$, and the fraction of jets whose nearest neighbour shares the same class rises from $0.56$ to $0.60$ (\cref{app:diagnostics}). We therefore supervise every block.

\subsection{\ours}
\label{sec:recipe}
\begin{figure*}[t]
\centering
\includegraphics[width=\linewidth]{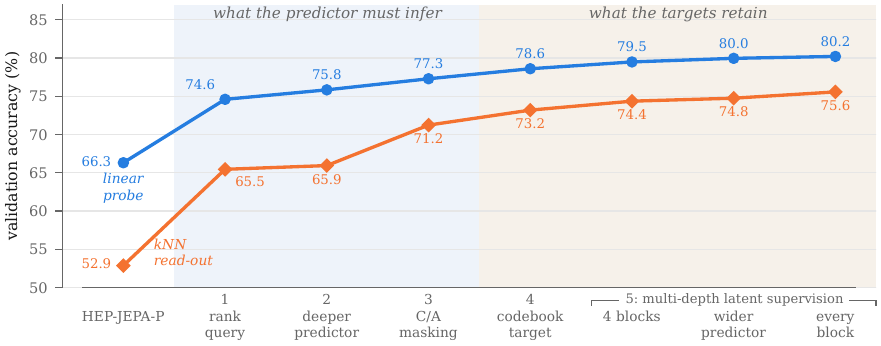}
\caption{\textbf{Five design changes raise the linear probe from $66.3\%$ to $80.2\%$ and the kNN read-out from $52.9\%$ to $75.6\%$} (128 dimensions). Each change modifies one design choice of the model on its left. The deeper predictor changes both the depth and the width of the predictor, C/A subtree masking also changes the chain and the context window (C/A subtree masking alone gives about half of its gain on the linear probe and two thirds on the kNN read-out, \cref{app:masking-improvement}), and multi-depth latent supervision is added together with context self-distillation, in three stages. All models have an eight-block encoder and the same training budget. Circles: linear probe on the frozen features (1M labelled jets). Diamonds: kNN read-out on the same features, which trains no parameters. Both are measured on the 5M validation jets. The first three changes alter what the predictor must infer (\cref{sec:task}) and the last two change the targets (\cref{sec:targets}). Two identical runs of a preliminary configuration differed by $0.3\%$ in the linear probe (\cref{app:details-readouts}).}
\label{fig:ladder}
\end{figure*}

\noindent
\Cref{fig:ladder} summarises the five design changes, which together raise the linear probe from $66.3\%$ to $80.2\%$ and the kNN read-out from $52.9\%$ to $75.6\%$. The rank queries and C/A subtree masking, which change what the predictor must infer, give the largest gains in the kNN read-out, while the codebook target and multi-depth latent supervision change the targets and add steady gains on both read-outs.

\begin{table}[t]
\caption{\textbf{\ours{} at a glance} (128 dimensions; \cref{app:details-arch} lists every hyperparameter and the settings of the larger encoders).}
\label{tab:recipe}
\begin{ruledtabular}
\begin{tabular}{l>{\raggedright\arraybackslash}p{3.6cm}l}
Component & Choice & Section \\
\colrule
Inputs & each particle embedded separately, 17 features & \ref{sec:jepa} \\
Encoder & $8$ blocks of width $128$, pairwise bias & \ref{sec:jepa} \\
Hidden particles & C/A subtree masking, budget 30--50\% of the particles & \ref{sec:emissions} \\
Queries & rank query & \ref{sec:queries} \\
Predictor & $22$ blocks of width $96$ & \ref{sec:depth}, \ref{sec:everydepth} \\
Latent supervision & teacher at every block, hidden and context particles & \ref{sec:everydepth} \\
Grounding & codebook target, soft assignment & \ref{sec:grounding} \\
Teacher & moving average, $m$: $0.9997\to0.9999$ & \ref{sec:jepa} \\
\end{tabular}
\end{ruledtabular}
\end{table}

\ours{} combines the choices above (\cref{tab:recipe}); \cref{fig:overview} shows the architecture and \cref{fig:targets}c its supervision. Its objective is
\begin{equation}
\label{eq:total}
\mathcal{L} = \mathcal{L}_{\mathrm{lat}} + \tfrac12\,\mathcal{L}_{\mathrm{ctx}} + \lambda(s)\,\mathcal{L}_{\mathrm{code}},\quad \lambda(s) = 1 - 0.9\,\tfrac{s}{S},
\end{equation}
where $\mathcal{L}_{\mathrm{lat}}$ and $\mathcal{L}_{\mathrm{ctx}}$ are the multi-depth masked latent and context self-distillation losses of \cref{eq:dense}, $\mathcal{L}_{\mathrm{code}}$ is the codebook loss of \cref{eq:code}, $s$ is the training step and $S$ the total number of steps. Intuitively, latent supervision provides the jet-level context and the codebook target makes each prediction depend on the particle's input features. The weight of the codebook loss decreases from one to $0.1$, so latent supervision becomes more important over time. With width 128 and eight blocks, we call the model \texttt{\hjS{}}. Only its encoder is used after pretraining, while the predictor and the codebook head are discarded. \Cref{app:details-arch} lists every hyperparameter and parameter count and gives the training step as pseudo-code.

Although \ours{} shares rank queries and a frozen $k$-means codebook with MPMv2 \citep{leigh2024mpmv2}, the codebook here is added to a multi-depth latent target rather than being the target itself. To measure how much each loss term in \cref{eq:total} contributes, we ablate codebook and latent supervision on the validation linear probe and compare against MPM-S, a retraining of MPMv2 at \hjS{}'s encoder size that we reuse as the masked-particle-modelling baseline in \cref{sec:benchmarks,sec:physics} (\cref{app:mpm}). At matched predictor width, codebook supervision alone matches MPM-S, multi-depth latent supervision with context self-distillation outperforms every codebook-only variant, and retaining the decaying codebook loss adds a small further linear-probe gain ($79.8\%$ to $80.2\%$) while improving single-particle momentum recovery (own $\log\pt$ $R^2$ from $0.67$ to $0.75$) and recall on boosted decays (\cref{app:grounding,app:mpm}).

\section{Scaling}
\label{sec:scaling}

\noindent Every design choice of \cref{sec:building} was made with an encoder of width 128 and eight blocks. We now ask whether the recipe works for larger encoders, and whether capacity is better spent on width or on depth.
We also train two larger encoders with the same recipe: \texttt{\hjW} (wide), with width 512 and eight blocks like the encoders of MPMv2 \citep{leigh2024mpmv2}, and \texttt{\hjD} (deep), with width 256 and 16 blocks and half the parameters and half the compute of \hjW. Depth is a more natural scaling direction for \ours{}: because every block of the encoder has its own target, an additional block adds a supervised stage between the particles and the jet, not only more capacity.

Both larger encoders give a better frozen representation than \texttt{\hjS}, measured by the linear probe and by the kNN read-out. \texttt{\hjD{}} does so with half the parameters of \texttt{\hjW{}} (\cref{tab:cost,tab:jetclass}). The two encoders differ in width, depth and the details of the attention normalisation, so this single comparison shows that, at this budget, a deeper encoder outperformed a wider one, not a general scaling law. It also keeps particle detail in more of its blocks, while keeping less detail of single particles at its output. This is the division of labour by depth of \cref{sec:everydepth}, spread over more blocks (\cref{app:scaling-blocks}). \Cref{sec:benchmarks} compares all three encoders with published models.

\begin{table}[t]
\caption{\textbf{\hjD{} has half the parameters and operations of \hjW{}.} Encoder, tokeniser and ParT's head, on one GPU. JetClass jets with up to 128 particles, 36 on average. Throughput at batch size 512, all measured in one session. Forward FLOPs per jet from PyTorch's counter. Pretraining: eight H200 GPUs, 238k steps. ParT from \citet{qu2022part}.}
\label{tab:cost}
\small
\begin{ruledtabular}
\begin{tabular}{llccccc}
& & Param. & GFLOPs & Infer. & Train & Pretrain \\
& & (M) & / jet & (jets/s) & (jets/s) & (GPU-h) \\
\colrule
\multirow{3}{*}{Ours} & S & 2.4 & 0.50 & 9{,}500 & 2{,}900 & 154 \\
 & D & 14.7 & 2.76 & 3{,}900 & 1{,}300 & 160 \\
 & W & 32.1 & 5.12 & 4{,}100 & 1{,}300 & 199 \\
\cline{1-7}
 & ParT & 2.1 & 0.34 & & & \\
\end{tabular}
\end{ruledtabular}
\end{table}
\medskip

\noindent \textbf{Computational cost:} \Cref{tab:cost} gives the size and speed of the fine-tuned taggers. \texttt{\hjS{}} has the size of ParT, and \texttt{\hjD{}} has half the parameters and half the operations of \texttt{\hjW{}} at the same accuracy. Its depth makes it slower per operation, so on one GPU the two classify jets at about the same rate. Pretraining ran once per encoder and took 154 to 199 GPU-hours. After that, each downstream use needs one fine-tuning run, which takes minutes with 1M labels and about a day with 100M labeled jets.

\subsubsection{Scaled models as teachers}
\noindent \hjS{} is trained against a moving average of itself, so its targets can only be as good as what it has already learned. A frozen, stronger teacher removes this limit \citep{salt2025}. We therefore distill \hjW{} into an encoder of the shape of \hjS{}: the latent targets of every block, for the hidden and the visible particles, come from the frozen \hjW{} instead of a moving average of the encoder being trained. The rest of the objective is unchanged, except that we drop the codebook target, because the targets of a frozen teacher do not change during training. We call the distilled model \hjSd. It costs the same as \hjS{} at inference, but it can only be trained after \hjW{}. It recovers about a third of the gap between \hjS{} and \hjW{} with the linear probe and two thirds with the kNN read-out (\cref{tab:jetclass}). Much of the deficit of \hjS{} therefore comes from its targets rather than from its width (\cref{app:scaling-distill}). We evaluate \hjSd{} together with the other three encoders.

\section{Benchmarks}
\label{sec:benchmarks}

\noindent We now evaluate our four pretrained models,
\hjS{}, \hjW{}, \hjD{} and \hjSd{}, on downstream jet-tagging and anomaly-detection tasks using publicly available datasets (JetClass, quark/gluon tagging, top tagging and the LHC Olympics). Alongside the pooled linear and kNN read-outs of \cref{sec:jepa}, tagging benchmarks use two read-outs that access every particle embedding. The \emph{attentive probe} trains ParT's two-block class-attention head on the frozen embeddings \citep{qu2022part}, while fine-tuning trains that head together with all encoder weights using a layer-wise learning-rate decay (\cref{app:details-readouts}). Whereas the linear probe tests pooled jet features, the attentive probe measures how much information the frozen encoder already makes usable when a lightweight head can weight individual particles.

Published baseline numbers are taken from their original papers and come from different pipelines, so they are not controlled comparisons (\cref{app:baselines}). Within our own pipeline, we compare with the same architecture trained from scratch and with MPM-S (\cref{sec:recipe,app:mpm}) and MPM-W, our MPMv2 retrainings at the encoder sizes of \hjS{} and \hjW{} (\cref{tab:mpm-config-app}). Rows labelled MPMv2 report the published results.

\begin{table*}[t]
\caption{\textbf{On JetClass, \ours{} sets the strongest frozen and mass-free results and matches L-GATr, the best supervised tagger, with particle masses.} Accuracy in \%; AUC averaged over pairs of classes. Frozen encoder: linear probe and kNN read-out with 1M labeled jets, attentive probe with 10M, selected on the validation jets. All read-outs are evaluated on the 20M test jets. Fine-tuned: all weights trained on 100M labeled jets. Labels: pretraining that uses JetClass labels. Published results come from other pipelines and are not controlled comparisons. Ref.: ParT trained from scratch in our pipeline (\cref{app:masses}). Bold: the best of our encoders in each column.}
\label{tab:jetclass}
\begin{ruledtabular}
\begin{tabular}{llccccc}
& & \multicolumn{3}{c}{Frozen encoder} & \multicolumn{2}{c}{Fine-tuned} \\
\cline{3-5}\cline{6-7}
& Model & Linear & kNN & Attentive & Accuracy & AUC \\
\colrule
\multicolumn{7}{c}{\emph{Without particle masses}} \\
\colrule
Self-supervised & MPMv2, $k$-means \citep{leigh2024mpmv2} & & & 83.97\footnotemark[1] & 85.16 & \\
\cline{1-7}
Labels & OmniX \citep{hallin2026omnix} & & & & 85.14\footnotemark[2] & 0.9862 \\
\cline{1-7}
Ref. & ParT, our pipeline & & & & 84.99 & 0.9861 \\
\cline{1-7}
\multirow{4}{*}{Ours} & \hjS & 80.21 & 75.57 & 83.35 & 85.31 & 0.9865 \\
& \hjSd & 80.81 & 76.32 & 83.72 & 85.33 & 0.9865 \\
& \hjW & 81.84 & 76.68 & \textbf{84.02} & 85.61 & 0.9869 \\
& \hjD & \textbf{82.17} & \textbf{78.73} & 84.01 & \textbf{85.62} & \textbf{0.9870} \\
\colrule
\multicolumn{7}{c}{\emph{With particle masses}} \\
\colrule
\multirow{4}{*}{Supervised} & ParT \citep{qu2022part} & & & & 86.1 & 0.9877 \\
& MIParT-L \citep{wu2025mipart} & & & & 86.1 & 0.9878 \\
& LLoCa-Transformer \citep{spinner2025lloca} & & & & 86.4 & 0.9882 \\
& L-GATr \citep{brehmer2024lgatrlhc} & & & & 86.6\footnotemark[3] & 0.9885 \\
\cline{1-7}
\multirow{2}{*}{Self-supervised} & LeJEPA, L-GATr-slim \citep{hermansen2026lorentzssl} & 77.4\footnotemark[4] & & & & \\
& JetParticle-JEPA \citep{jetparticlejepa2026} & & & & 86.11 & 0.9876 \\
\cline{1-7}
Ref. & ParT, our pipeline & & & & 85.90 & 0.9875 \\
\cline{1-7}
\multirow{4}{*}{Ours} & \hjS & 80.45 & 75.75 & 83.69 & 86.17 & 0.9879 \\
& \hjSd & & & & 86.18\footnotemark[5] & 0.9879 \\
& \hjW & 82.25 & 76.85 & 84.66 & 86.51\footnotemark[5] & 0.9884 \\
& \hjD & \textbf{82.60} & \textbf{78.67} & \textbf{84.67} & \textbf{86.57}\footnotemark[5] & \textbf{0.9885} \\
\end{tabular}
\end{ruledtabular}
\footnotetext[1]{Frozen encoder with a class-attention head trained on $10^8$ jets ($83.95$ with $10^7$).}
\footnotetext[2]{Trained with JetClass labels during pretraining and evaluated without fine-tuning.}
\footnotetext[3]{$86.5$ in a five-seed retraining by \citet{favaro2025lloca}.}
\footnotetext[4]{Linear probe on pooled features, $10^6$ labeled jets; the same paper's MLP probe reaches $80.0\%$.}
\footnotetext[5]{Pretrained without masses and fine-tuned with them; pretraining with them changes the fine-tuned result of \hjS{} by $0.01$ points; this was tested for \hjS{} only.}
\end{table*}

\subsection{JetClass}
\label{sec:bench-jetclass}

\noindent On JetClass, \ours{} %
outperforms every published model that does not use particle masses, and with masses matches L-GATr, the best published tagger, while leading every self-supervised model (\cref{tab:jetclass,tab:partformat}). JetClass stores generated particle four-momenta, whose masses identify charged-hadron species that a general-purpose detector measures only in part \citep{cms2017pf} (\cref{app:masses}). Like MPMv2 and OmniX, our default encoders omit these masses, and we also evaluate encoders with masses against supervised taggers; the quark/gluon, top-tagging and anomaly-detection benchmarks below use the mass-free encoders. Full-label read-outs use all 20M test jets with probes selected on validation jets, while few-label curves use class-balanced subsets, three seeds up to 10k labels, and 500k test jets (\cref{app:details-readouts}).

\begin{figure*}[t]
\centering
\includegraphics[width=\linewidth]{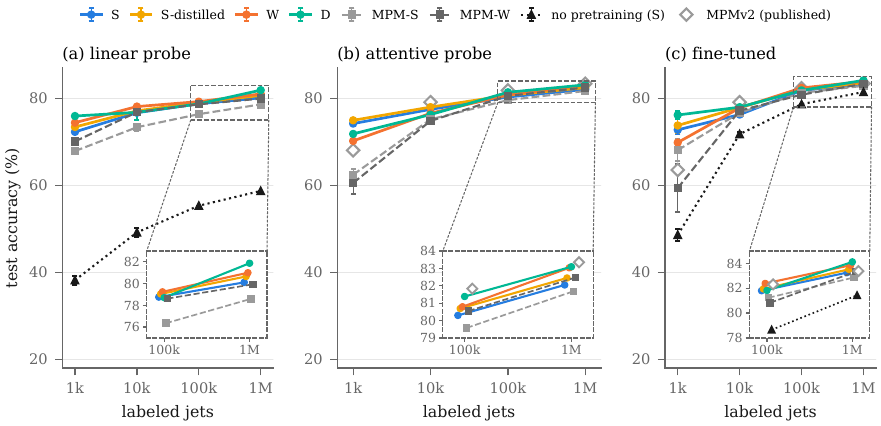}
\caption{\textbf{Pretraining saves more than an order of magnitude of labels.} JetClass test accuracy against the number of labeled jets (500k test jets; mean and standard deviation over three seeds up to 10k labels), for the linear probe (a), the attentive probe (b) and fine-tuning (c). MPM-S and MPM-W: MPMv2 retrained in our pipeline. No pretraining (S): linear probe on the random encoder, and the architecture of \hjS{} fine-tuned from scratch. MPMv2 (published): its CNF backbone, the best one with 10k labels; in (b) with its class-attention head. Insets: the dashed regions at 100k and 1M labels, enlarged, with the series spread slightly along the horizontal axis; the linear probe on the random encoder lies below the enlarged region. \Cref{app:details-readouts} and \cref{app:labels} give the protocol details and numerical summary.}
\label{fig:labels}
\end{figure*}

\paragraph{Frozen features.}
When evaluated with a frozen encoder, \ours{} provides the best frozen representation on JetClass (\cref{tab:jetclass}). With particle masses, the linear probe on \hjD{} reaches $82.6\%$ ($82.2\%$ without masses). Even without particle masses, every \ours{} encoder exceeds the MLP probe ($80.0\%$) of LeJEPA on a Lorentz-equivariant backbone on the same 1M-label budget \citep{hermansen2026lorentzssl}. \hjD{}'s lead is largest on the kNN read-out, which trains no parameters and tests whether jets of each class lie close together; here \hjD{} reaches $78.7\%$. With an attentive probe on 10M jets without masses, \hjW{} and \hjD{} equal the frozen class-attention head of published MPMv2 trained on ten times more labels (\cref{app:baselines}).

\paragraph{Few labels.} Pretraining saves more than an order of magnitude in labels at both ends of the few-label range (\cref{fig:labels}): linear probes on frozen encoders at 1k labels beat training from scratch at 10k, and fine-tuning at 100k beats scratch at 1M. At 1k labels, a linear probe on frozen \hjD{} reaches $75.9\%$, nearly eight points above the class-attention head of published MPMv2 ($68.1\%$, its strongest read-out there), and fine-tuning gives about the same; only for \hjW{} does the large head overfit 1k jets (\cref{app:labels}). With frozen features, \hjS{} and \hjW{} stay ahead of MPM-S and MPM-W at every budget; after fine-tuning on 10k labels or more, our encoders and MPM-S and MPM-W differ by at most 1.6 points. In its own pipeline, published MPMv2 leads at 10k labels; from 100k labels on, our fine-tuned encoders are within a point of it (with \hjW{} and \hjD{} above it at 1M), while its frozen head stays slightly above our attentive probe (\cref{app:baselines}). MPM-W, read out with our heads, trails \hjW{} at every budget and with every read-out (\cref{app:labels}), pointing to the downstream pipeline rather than the pretraining recipe (\cref{app:details-readouts}).

Overall accuracy averages over ten classes, so to see where these few-label gains come from we also inspect the QCD rejection of each class, $\mathrm{Rej}_X = 1/\varepsilon_B$, the inverse background efficiency at signal efficiency $X\%$. Pretraining helps most on classes that rely on displaced tracks, secondary vertices and multi-prong substructure: relative to training from scratch at 1k labels, fine-tuned \hjS{} raises QCD rejection by about $16\times$ on \Tbqq{}, $13\times$ on \Hbb{} and $7\times$ on \Hcc{}, whereas mass- and multiplicity-dominated classes (\Hgg{}, \Wqq{}, \Zqq{}) gain at most a factor of two. Against MPM-W, frozen \hjW{} shows a similar pattern, with its largest gains on \Tbqq{}, \Hlnu{}, and (with few labels) \Hbb{} and \Hcc{}; the full per-class breakdown across label budgets appears in \cref{fig:classwise} (\cref{app:labels}).

\paragraph{All labels.} Fine-tuned on all 100M labeled jets without masses, every \ours{} encoder beats every published model that does not use particle masses, with \hjD{} reaching $85.6\%$ against $85.2\%$ for MPMv2 and $85.1\%$ for label-pretrained OmniX (\cref{tab:jetclass}). With particle masses, \hjD{} reaches $86.57\%$, matching L-GATr ($86.6\%$), the best published tagger, without Lorentz equivariance and leading every self-supervised model ($86.11\%$ for JetParticle-JEPA). In per-class QCD rejection (\cref{tab:partformat}), \hjD{} beats ParT, MIParT-L and JetParticle-JEPA in all nine classes and LLoCa-Transformer in eight of nine. Against another retrained version of L-GATr \citep{favaro2025lloca}, our single \hjD{} run is higher in seven of nine classes within the spread between seeds (\cref{app:baselines}), so the two are level; the single published L-GATr run sits 10 to $21\%$ above that mean in \Hbb{}, \Tbqq{} and \Tbl{}, which shows how far single runs scatter in these rejections; we therefore compare with the five-seed mean. Because \hjD{} has about seven times ParT's parameters and we did not train a \hjD{}-sized encoder from scratch, full-label accuracy mixes pretraining with size; \hjS{}, the size of ParT (\cref{tab:cost}), is %
similar to ParT ($+0.3\%$) when trained in our pipeline, without and with masses (\cref{tab:jetclass,app:masses}).

\begin{table*}[t]
\caption{\textbf{\hjD{} beats ParT, MIParT-L and JetParticle-JEPA in every signal class and matches retrained L-GATr.} JetClass test set in ParT's format \citep{qu2022part}, with particle masses and 100M labeled jets: accuracy, AUC and QCD rejection Rej$_X$ at the stated signal efficiency $X$ (\%). Published rows from the original papers; L-GATr retrained: mean of five seeds \citep{favaro2025lloca}.}
\label{tab:partformat}
\begin{ruledtabular}
\begin{tabular}{lccccccccccc}
& & & \Hbb & \Hcc & \Hgg & \Hfq & \Hlnu & \Tbqq & \Tbl & \Wqq & \Zqq \\
Model & Acc. & AUC & Rej$_{50}$ & Rej$_{50}$ & Rej$_{50}$ & Rej$_{50}$ & Rej$_{99}$ & Rej$_{50}$ & Rej$_{99.5}$ & Rej$_{50}$ & Rej$_{50}$ \\
\colrule
ParT \citep{qu2022part} & 86.1 & 0.9877 & 10638 & 4149 & 123 & 1864 & 5479 & 32787 & 15873 & 543 & 402 \\
MIParT-L \citep{wu2025mipart} & 86.1 & 0.9878 & 10753 & 4202 & 123 & 1927 & 5450 & 31250 & 16807 & 542 & 402 \\
LLoCa-Transformer \citep{spinner2025lloca} & 86.4 & 0.9882 & 11628 & 4651 & 125 & 2037 & 5618 & 39216 & 17241 & 548 & 410 \\
L-GATr \citep{brehmer2024lgatrlhc} & 86.6 & 0.9885 & 12987 & 4819 & 128 & 2311 & 6116 & 47619 & 20408 & 588 & 432 \\
L-GATr, retrained \citep{favaro2025lloca} & 86.5 & 0.9884 & 11759 & 4741 & 128 & 2197 & 5861 & 39326 & 18610 & 574 & 427 \\
JetParticle-JEPA \citep{jetparticlejepa2026} & 86.11 & 0.9876 & 8511 & 3184 & 119 & 1688 & 4808 & 32258 & 13245 & 528 & 374 \\
\colrule
\hjS & 86.17 & 0.9879 & 10204 & 4320 & 124 & 1919 & 5540 & 30303 & 16667 & 546 & 400 \\
\hjSd & 86.18 & 0.9879 & 10256 & 4435 & 123 & 1940 & 5540 & 28986 & 16393 & 541 & 401 \\
\hjW & 86.51 & 0.9884 & 11173 & 4598 & 127 & 2188 & 6250 & 36364 & 18868 & 581 & 426 \\
\hjD & 86.57 & 0.9885 & 11494 & 4854 & 128 & 2230 & 6231 & 40816 & 19802 & 585 & 431 \\
\end{tabular}
\end{ruledtabular}
\end{table*}

\subsection{Quark/gluon tagging}
\label{sec:bench-qg}
\label{sec:bench-transfer}

\noindent We next test transfer to quark/gluon tagging. The dataset contains generator-level Pythia jets without detector simulation, clustered with radius $R=0.4$ and with $\pt$ between 500 and 550\,GeV \citep{komiske2019efn}. It differs from JetClass in jet radius, kinematics, simulation and task, since JetClass jets have $R=0.8$, detector simulation, $\pt$ from 500 to 1000\,GeV and ten classes. We map each particle's identity to charge and the five JetClass particle types, matching the experimentally realistic (``exp'') scenario of ParT \citep{qu2022part}; models that use truth-level hadron species ($\pi/K/p$) or omit their particle-ID setting are not directly comparable (\cref{app:baselines}). On this benchmark, every \ours{} encoder matches or exceeds the published taggers trained from scratch (PFN-Ex, ParticleNet, ParT and PET v2-s), and \hjD{} comes within $0.002$ in AUC and about $4\%$ in gluon rejection of models pretrained with labels on 100M to 1.06B jets (\cref{tab:qg}). Without updating the encoder, a linear probe on frozen \hjW{} reaches $0.900$ AUC (against $0.879$ for the random encoder), matching end-to-end PFN-Ex ($0.901$). Fine-tuned on all 1.6M jets, \hjD{} reaches $0.914$ AUC and gluon rejection $\mathrm{Rej}_{50} = 42.1$, ahead of ParT ($0.912$ and $41.3$) and level with PET v2-s. Relative to training the same architecture from scratch, fine-tuning brings only a small gain in AUC, because 1.6M labels already teach particle multiplicity, though a clearer gain in gluon rejection ($3.5\%$ for \hjS{} and $8\%$ for \hjW{}, \cref{app:labels}). Within our own pipeline, \hjS{} and \hjW{} stay ahead of MPM-S and MPM-W in frozen linear AUC (and frozen rejection, \cref{app:labels}) as well as fine-tuned AUC and gluon rejection.

To test robustness to the hadronisation model, we evaluate each fine-tuned tagger without retraining on Herwig quark/gluon jets \citep{bellm2017herwig71}. Across every model, with or without pretraining, AUC falls to a flat band around $0.81$, about $0.10$ below Pythia (\cref{tab:qg}). Pretraining on Pythia jets thus leaves the dependence on the generator, known for quark/gluon tagging \citep{gras2017qg}, as it is for taggers trained from scratch. The encoders transfer across jet radius and detector simulation, and pretraining on several generators or on collision data would test whether they can also transfer across generators (\cref{sec:conclusion}).

\begin{table}[t]
\caption{\textbf{On quark/gluon jets, every \ours{} encoder matches or exceeds the published taggers trained without label pretraining.} 1.6M Pythia training jets (PFN-Ex: 1.0M), 200k test jets; Rej$_{50}$: gluon rejection at $50\%$ quark efficiency. Herwig: fine-tuned Pythia taggers evaluated without retraining. No pretraining (S): linear probe on the randomly initialized encoder, and the architecture of \hjS{} trained from scratch. Label-pretrained rows use 100M JetClass jets, except OmniLearned-m (1.06B jets across six datasets). Our and MPM-S/MPM-W rows are single runs; published rows are means or medians over several runs in ``exp'' PID unless noted. PET v2-s and OmniLearned-m are each the better of two sizes. Bold: best in each Pythia column without label pretraining (Herwig AUC is unbolded).}
\label{tab:qg}
\small
\begin{ruledtabular}
\begin{tabular}{lccccc}
& Frozen & \multicolumn{4}{c}{Fine-tuned} \\
\cmidrule(lr){2-2}\cmidrule(lr){3-6}
Model & Linear & \multicolumn{3}{c}{Pythia} & Herwig \\
\cmidrule(lr){3-5}\cmidrule(lr){6-6}
& AUC & Acc. & AUC & Rej$_{50}$ & AUC \\
\colrule
\multicolumn{6}{l}{\emph{Trained from scratch}} \\
\colrule
PFN-Ex \citep{komiske2019efn} & & & 0.901 & 34.7 & \\
ParticleNet \citep{qu2020particlenet} & & 84.0 & 0.912 & 39.8 & \\
ParT \citep{qu2022part} & & 84.0 & 0.912 & 41.3 & \\
PET v2-s \citep{bhimji2025omnilearned}\footnotemark[1] & & \textbf{84.2} & \textbf{0.914} & 41.7 & \\
No pretraining (S) & 0.879 & 83.8 & 0.911 & 40.0 & 0.811 \\
\colrule
\multicolumn{6}{l}{\emph{Pretrained with labels}} \\
\colrule
ParT-f.t.\ \citep{qu2022part} & & 84.3 & 0.915 & 42.4 & \\
OmniLearn \citep{mikuni2025omnilearnprd}\footnotemark[1] & & 84.4 & 0.916 & 43.7 & \\
OmniLearned-m \citep{bhimji2025omnilearned}\footnotemark[1] & & 84.5 & 0.916 & 43.2 & \\
\colrule
\multicolumn{6}{l}{\emph{Self-supervised, our pipeline}} \\
\colrule
MPM-S & 0.892 & 84.0 & 0.913 & 40.8 & 0.809 \\
MPM-W & 0.896 & 84.1 & 0.913 & 40.7 & 0.808 \\
\colrule
\multicolumn{6}{l}{\textbf{Ours}} \\
\colrule
\hjS & 0.898 & 84.1 & \textbf{0.914} & 41.4 & 0.810 \\
\hjSd & 0.898 & \textbf{84.2} & \textbf{0.914} & 41.6 & 0.810 \\
\hjW & \textbf{0.900} & 84.1 & \textbf{0.914} & 41.9 & 0.809 \\
\hjD & 0.899 & \textbf{84.2} & \textbf{0.914} & \textbf{42.1} & 0.809 \\
\end{tabular}
\end{ruledtabular}
\footnotetext[1]{Particle-ID mapping not stated explicitly; benchmarked beside ParT ``exp'' (\cref{app:baselines}).}
\end{table}

\subsection{Top tagging}
\label{sec:bench-top}

\noindent \textbf{Top quark tagging reference dataset:} We next test transfer across detector simulation and input modality on the binary top-tagging reference dataset, which separates hadronic top-quark decays from QCD jets (anti-$k_{\mathrm{T}}$ $R=0.8$, $\pt$ between 550 and 650\,GeV, simulated with Delphes using the ATLAS rather than CMS detector card) \citep{kasieczka2019toptagging}. The dataset provides only massless particle four-momenta, dropping the charge, particle identity and track displacement read by our 17-feature JetClass encoders. We therefore distill a \emph{kinematics-only encoder} from each encoder on unlabelled JetClass jets, initialised from the encoder's weights and trained to reproduce the frozen encoder's embeddings after every block using kinematics alone (\cref{app:details-extra}), with no top-tagging jets and no labels. Fine-tuned on all 1.2M jets without built-in Lorentz symmetry, \hjW{} and \hjD{} surpass every tagger without label pretraining in AUC ($0.9873$ for \hjD{}) and $\mathrm{Rej}_{50}$ ($574$ for \hjW{}, beyond the seed spread of L-GATr and L-GATr-slim), and match the best Lorentz-equivariant networks (PELICAN, L-GATr and L-GATr-slim) in accuracy and $\mathrm{Rej}_{30}$ ($2368$ for \hjD{}, within seed spread; \cref{tab:top}). At matched architecture, \hjS{} raises QCD rejection by $1.5$ to $1.7\times$ over training from scratch and beats kinematics-only MPM-S by $17\%$ in $\mathrm{Rej}_{50}$ and $29\%$ in $\mathrm{Rej}_{30}$. Every \ours{} encoder also rejects $1.7$ to $1.8\times$ more background than JetParticle-JEPA in $\mathrm{Rej}_{30}$. Models pretrained with JetClass or multi-dataset labels reach higher $\mathrm{Rej}_{30}$ (\cref{tab:top,app:baselines}), while \hjW{} matches label-pretrained OmniLearn in AUC and both OmniLearn and OmniLearned-s in $\mathrm{Rej}_{50}$.

With few labels, the frozen kinematics-only representation offers an even larger advantage (\cref{tab:top-labels-app}). On 1k labelled jets, a linear probe on the frozen kinematics-only \hjD{} reaches $\mathrm{Rej}_{30} = 857$, nearly $30\times$ above training the \hjS{} architecture from scratch ($30$). At matched architecture, a linear probe on \hjS{} reaches $340$ against $308$ for MPM-S, and the student of \hjSd{}, the same architecture distilled from \hjW{}, reaches $481$. Trained on four-momenta alone, the students therefore keep a representation that transfers to a dataset without particle identification or track information. We call them the kinematics-only encoders, as distinct from \hjSd{}, which is distilled from \hjW{} with all 17 features (\cref{sec:scaling}).
\medskip

\noindent \textbf{ATLAS top tagging:}
To test transfer from fast CMS simulation to full Geant4 detector simulation, we fine-tune the kinematics-only \hjS{} and \hjD{} encoders on the ATLAS top-tagging open dataset (anti-$k_{\mathrm{T}}$ $R=1.0$ jets, $\pt$ from 350 to 3150\,GeV) and evaluate the official ATLAS systematic uncertainties \citep{atlas2024top} (\cref{tab:atlas-top,tab:atlas-top-app}). Across 100k to 9M training jets, \hjD{} raises QCD rejection at $50\%$ top efficiency by $15$ to $34\%$ over its architecture trained from scratch, and \hjS{} by $8$ to $15\%$. At 9M jets, \hjD{} reaches $\mathrm{Rej}_{50} = 201.9 \pm 3.5$, ahead of its from-scratch counterpart ($174.9$), ParT ($172.1$) and ATLAS ParticleNet ($155.8$), surpassing ParticleNet in every $\pt$ bin. Only taggers trained on much larger labelled sets reach higher rejection \citep{mikuni2024omnilearn,favaro2026virtues}. At 9M jets, the total uncertainty of \hjD{} ($44.2\%$) matches or slightly undercuts our from-scratch transformers ($45.3$ to $46.5\%$). Pretraining on fast CMS simulation therefore transfers well to full ATLAS detector simulation, improving rejection without inflating systematic uncertainty at 9M jets.

\begin{table}[t]
\caption{\textbf{From four-momenta alone, the kinematics-only encoders of \hjW{} and \hjD{} lead every tagger without label pretraining in Rej$_{50}$ and AUC, and match the best Lorentz-equivariant networks in Rej$_{30}$.} All 1.2M training jets, 404k test jets; Rej$_{50}$ and Rej$_{30}$: QCD rejection at $50\%$ and $30\%$ top efficiency. Pretrained with labels: 100M JetClass jets, except OmniLearned-s, -m and -l (1.06B jets across six datasets). Our encoders and MPM-S are kinematics-only models distilled on unlabelled JetClass jets, then fine-tuned; ours and From scratch (S) are three-seed means (spread about $0.01\%$ in accuracy for our encoders and $0.06\%$ from scratch, $1\%$ in Rej$_{50}$, and $3$ to $8\%$ in Rej$_{30}$), while MPM-S is a single run. Bold: highest value among models without label pretraining.}
\label{tab:top}
\small
\begin{ruledtabular}
\begin{tabular}{lcccc}
Model & Acc. & AUC & Rej$_{50}$ & Rej$_{30}$ \\
\colrule
\multicolumn{5}{l}{\emph{Trained from scratch}} \\
\colrule
ParT \citep{qu2022part} & 94.0 & 0.9858 & 413 & 1602 \\
LorentzNet \citep{gong2022lorentznet} & 94.2 & 0.9868 & 498 & 2195 \\
PELICAN \citep{bogatskiy2024pelican} & \textbf{94.3} & 0.9870 & & 2250 \\
L-GATr \citep{spinner2024lgatr} & 94.2 & 0.9870 & 540 & 2240 \\
L-GATr-slim \citep{petitjean2025slim} & 94.2 & 0.9869 & 546 & 2264 \\
From scratch (S) & 93.8 & 0.9848 & 334 & 1368 \\
\colrule
\multicolumn{5}{l}{\emph{Pretrained with labels}} \\
\colrule
ParT-f.t.\ \citep{qu2022part} & 94.4 & 0.9877 & 691 & 2766 \\
L-GATr-f.t.\ \citep{brehmer2024lgatrlhc} & 94.5 & 0.9879 & 651 & 2894 \\
OmniLearn \citep{mikuni2025omnilearnprd} & 94.2 & 0.9872 & 568 & 2647 \\
OmniLearned-s \citep{bhimji2025omnilearned} & 94.4 & 0.9875 & 565 & 2637 \\
OmniLearned-m \citep{bhimji2025omnilearned} & 94.4 & 0.9880 & 656 & 3208 \\
OmniLearned-l \citep{bhimji2025omnilearned} & 94.4 & 0.9880 & 688 & 3486 \\
\colrule
\multicolumn{5}{l}{\emph{Self-supervised, published}} \\
\colrule
JetParticle-JEPA \citep{jetparticlejepa2026} & 93.9 & 0.9852 & 369 & 1294 \\
\colrule
\multicolumn{5}{l}{\emph{Self-supervised, our pipeline}} \\
\colrule
MPM-S & 94.0 & 0.9860 & 439 & 1787 \\
\colrule
\multicolumn{5}{l}{\textbf{Ours}} \\
\colrule
\hjS & 94.2 & 0.9869 & 514 & 2305 \\
\hjSd & 94.2 & 0.9870 & 527 & 2252 \\
\hjW & 94.2 & 0.9872 & \textbf{574} & 2214 \\
\hjD & \textbf{94.3} & \textbf{0.9873} & 550 & \textbf{2368} \\
\end{tabular}
\end{ruledtabular}
\end{table}

\begin{table}[t]
\caption{\textbf{Transferred from fast CMS simulation to full-simulation ATLAS top tagging, kinematics-only \hjD{} leads all 9M-jet models at comparable systematic uncertainty.} Inclusive QCD rejection Rej$_{50}$ at the re-derived $50\%$ top-efficiency working point on the 10.3M unweighted nominal test jets and total relative systematic uncertainty (\%) under the official ATLAS procedure \citep{atlas2024top}. Our pipeline trains all five models on up to 128 unified flow object constituents on the same fixed schedule (three-seed means $\pm$ standard deviation; 100k budgets and component breakdown in \cref{tab:atlas-top-app}). Bold: highest Rej$_{50}$ at 9M training jets.}
\label{tab:atlas-top}
\small
\begin{ruledtabular}
\begin{tabular}{lccc}
Model & Train & Rej$_{50}$ & Unc.\ (\%) \\
\colrule
\multicolumn{4}{l}{\emph{Trained from scratch, ATLAS references} \citep{atlas2024top}} \\
\colrule
hlDNN & 9M & 48.2 & 31.3 \\
DNN & 9M & 73.0 & 32.0 \\
PFN & 9M & 85.3 & 36.4 \\
ParticleNet & 9M & 155.8 & 42.0 \\
\colrule
\multicolumn{4}{l}{\emph{Trained from scratch, our pipeline}} \\
\colrule
ParT & 9M & $172.1 \pm 4.1$ & $46.5 \pm 1.3$ \\
From scratch (S) & 9M & $174.1 \pm 1.6$ & $45.6 \pm 0.9$ \\
From scratch (D) & 9M & $174.9 \pm 1.1$ & $45.3 \pm 0.5$ \\
\colrule
\multicolumn{4}{l}{\emph{Trained from scratch, full 92M set} \citep{favaro2026virtues}\footnotemark[1]} \\
\colrule
Transformer & 92M & $212.4 \pm 1.5$ & $45.5 \pm 0.7$ \\
ParT & 92M & $250.3 \pm 2.6$ & $47.6 \pm 0.3$ \\
L-GATr-slim & 92M & $274.7 \pm 0.7$ & $49.1 \pm 0.1$ \\
\colrule
\multicolumn{4}{l}{\emph{Pretrained with labels, 2022 release}\footnotemark[2]} \\
\colrule
OmniLearn \citep{mikuni2024omnilearn} & 4M & 172.1 & -- \\
OmniLearn \citep{mikuni2024omnilearn} & 40M & 207.3 & -- \\
\colrule
\multicolumn{4}{l}{\textbf{Ours}} \\
\colrule
\hjS & 1M & $143.5 \pm 3.9$ & $45.5 \pm 0.5$ \\
\hjD & 1M & $151.0 \pm 2.6$ & $44.3 \pm 1.1$ \\
\hjS & 9M & $187.9 \pm 1.9$ & $45.3 \pm 1.0$ \\
\hjD & 9M & $\mathbf{201.9 \pm 3.5}$ & $44.2 \pm 0.2$ \\
\end{tabular}
\end{ruledtabular}
\footnotetext[1]{Default size ($\approx 1.4$M parameters), trained on the full 91.8M-jet training set of the 2024 release (1M iterations, batch size 512, three runs); values from \url{https://github.com/heidelberg-hepml/tagging-guide} (\texttt{paper/atlastop5ep\_final.json}).}
\footnotetext[2]{Evaluated on the earlier 40M nominal ATLAS release (ParticleNet: $153.7$), without systematic uncertainties.}
\end{table}

\subsection{Anomaly detection}
\label{sec:bench-anomaly}
\noindent
Searches for new physics that do not assume what the signal looks like often use weak supervision \citep{metodiev2017cwola,collins2018cwola,collins2019cwola} paired with data-driven background estimates \citep{nachman2020anode,andreassen2020salad,hallin2022cathode,golling2023feta,raine2023curtains}. A classifier separates two samples that differ only in their unknown signal content, such as a signal region and a background estimate. Its output then highlights the signal, although it never sees a label. Moving beyond small sets of hand-designed observables to larger feature sets \citep{finke2024trees} or full particle clouds \citep{buhmann2024fullphase} improves sensitivity. A pretrained encoder combines the two approaches. Its frozen features form a fixed-length vector, like a set of observables, but an encoder trained on many unlabelled jets computes them from the whole particle cloud. A small classifier on these features can therefore use information that hand-designed observables leave out, without having to learn the particle cloud from the limited number of events in the signal region. Fine-tuning goes one step further and adapts the whole encoder, starting from a representation of jet structure rather than from random weights. We test this in two settings, measuring performance by the maximal significance improvement $\max\,\varepsilon_S/\sqrt{\varepsilon_B}$ over classifier thresholds. On JetClass, we train a logistic regression on frozen jet features; each signal class makes up a tenth of the pretraining jets, so the test asks whether a linear read-out finds a class that the encoder has seen without labels. On the LHC Olympics, the signal was never seen in pretraining, and we compare both frozen features with boosted trees and end-to-end fine-tuning.

\begin{figure*}[t]
\centering
\includegraphics[width=\linewidth]{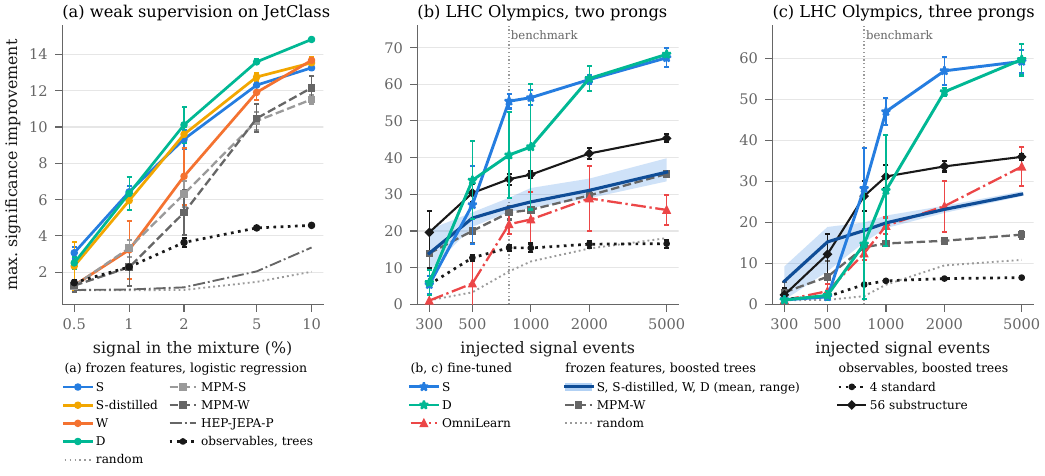}
\caption{\textbf{On JetClass, a linear read-out on frozen features finds smaller signals than boosted trees on standard observables; on the LHC Olympics, a fine-tuned encoder reaches the highest significance from about the benchmark injection upward, while frozen features with boosted trees are more robust below.} (a) JetClass: logistic regression on frozen jet features; maximal significance improvement $\varepsilon_S/\sqrt{\varepsilon_B}$ on truth-labelled test events; mean and standard deviation over three seeds for 50k QCD jets against 50k jets with a small signal fraction, averaged over four signals. Observables: gradient-boosted trees on soft-drop mass, $N$-subjettiness ratios, multiplicity, jet momentum, and pseudorapidity. Encoders in (a): all jet features; \hjP{} and random are the references of \cref{sec:physics}. (b, c) LHC Olympics R\&D dataset with the idealised anomaly detector in the standard split \citep{hallin2022cathode,finke2024trees}: 121k signal-region background events plus injected signal against a 272k background template, tested on 340k background and 20k signal events. The vertical line marks the benchmark injection of 1000 signal events (772 in the signal region). Maximal significance improvement at background efficiencies known to $20\%$ \citep{finke2024trees}; mean and standard deviation over three seeds. Fine-tuned: stars show kinematics-only \hjS{} and \hjD{} under OmniLearn's published recipe (Lion, 10 epochs, batch size 128, max/mean pooling with a residual head, last-epoch weights), and triangles show OmniLearn \citep{mikuni2025omnilearnprd} under its published recipe with last-epoch weights. Frozen features, boosted trees (10-tree ensemble on 32 principal components fitted without labels on each split's training events): the shaded band and solid line show the range and mean across \hjS{}, \hjSd{}, \hjW{}, and \hjD{}, alongside MPM-W (dashed, squares) and a randomly initialised encoder (dotted). Observables, boosted trees (10-tree ensemble): the four standard observables ($m_{J_1}$, $m_{J_2}-m_{J_1}$, and $\tau_{21}$ of both jets) and the 56 substructure observables of \citet{finke2024trees}.}
\label{fig:anomaly}
\end{figure*}

\paragraph{Weak supervision on JetClass.} We separate 50k QCD jets from 50k jets of which $0.5$ to $10\%$ are signal, for four signals (\Hbb, \Tbqq, \Hfq{} and \Wqq). We compare with gradient-boosted trees on the observables that such searches use: the soft-drop mass, $N$-subjettiness ratios, the multiplicity, the jet momentum and the jet pseudorapidity. \Cref{fig:anomaly}a shows that \hjS{} and \hjD{} are the best representations at small signal fractions. With $0.5\%$ of \Hbb{} jets in the mixture, the classifier on the features of \hjS{} improves the significance by a factor of about eight. The observables, which do not contain displaced tracks, give no improvement (\cref{app:anomaly-jetclass}). From $1\%$ signal on, \hjS{} is as good as or better than the observables for every signal except $W$ bosons, which the jet mass alone describes well. \hjW{} needs more signal, because its 4096 jet features overfit a few hundred signal jets. A single deep block removes most of this deficit, and a 32-dimensional projection about half of it (\cref{app:anomaly-density}). Rerunning the same mixtures changes the averaged significance improvement by up to $0.8$, so the differences between our encoders in \cref{fig:anomaly}a are within this noise.

\paragraph{LHC Olympics.} The R\&D dataset of the LHC Olympics \citep{kasieczka2021lhco} poses the same problem for whole events: QCD dijets with a small admixture of an unseen $W'\to XY$ resonance, with $X,Y\to qq$ (two-prong) or $qqq$ (three-prong), given only as particle four-momenta. We follow the standard idealised anomaly detector split \citep{hallin2022cathode,finke2024trees,buhmann2024fullphase}, separating 121k signal-region background events plus injected signal from a 272k background template and testing on 340k background and 20k signal events. As in \citet{finke2024trees}, we read off the maximal significance improvement only at thresholds that keep at least 25 background events of the test set. At tighter thresholds only a handful of background events pass, and a chance fluctuation could set the maximum. We evaluate the kinematics-only encoders of the top-tagging test (\cref{sec:bench-top}) in two complementary ways (\cref{fig:anomaly}b, c; \cref{tab:lhco-app}): frozen features reduced to 32 principal components fitted without labels on each split's training events and classified by a 10-tree boosted ensemble (matching the observable baselines), and end-to-end fine-tuning of \hjS{} and \hjD{} under OmniLearn's published recipe (Lion, 10 epochs, batch size 128, max/mean pooling with a residual head, and last-epoch weights; \cref{app:anomaly-lhco}). OmniLearn's own study of this benchmark \citep{mikuni2025omnilearnprd} differs from ours in two ways. Its classifier separates the data from background events that OmniLearn generates, not from simulated background, and it shows only the two-prong signal. To compare like with like, we fine-tune OmniLearn's released pretrained model with its own recipe in our set-up.

The two read-outs serve complementary signal regimes. Above about 1000 injected signal events, fine-tuning gives the best curve in our comparison by a wide margin. From 772 two-prong events and 1000 three-prong events upward, fine-tuned \hjS{} reaches $55.4\pm 2.0$ and $47.0\pm 3.2$, exceeding the 56 substructure observables of \citet{finke2024trees} ($34.1$ and $31.2$) by 15 to 25 points across the upper range; at 5000 events both \hjS{} and \hjD{} reach 67 to 68 on two prongs and 59 to 60 on three prongs, two and a half times OmniLearn under its published recipe on two prongs ($25.7$) and nearly twice on three ($33.6$, last-epoch weights). Between 500 and 1000 injected events, however, fine-tuning is seed-dependent, more strongly for \hjD{} than for \hjS{}. Below this range, fine-tuning fails at 300 events and at 500 three-prong events, and boosted trees on frozen features remain robust, consistent with the greater stability of tree ensembles at small signal fractions \citep{finke2024trees}. For the two-prong signal, boosted trees on frozen \ours{} features beat those on the four standard observables at every injection, and with \hjW{} they match the 56 substructure observables at 300 events ($20.4$ against $19.6$). For the three-prong signal, the frozen features of \hjD{} and \hjW{} beat the 56 observables at 300 and 500 events ($8.7$ to $9.2$ against $2.3$ at 300). From 772 events upward the 56 observables lead every frozen read-out (\cref{tab:lhco-app}). Scanning 8 to 56 principal components shows a broad optimum around 16 to 32 components that contains our fixed choice of 32, and the frozen-tree plateau at larger injections is consistent mainly with a weak-supervision read-out bottleneck. With truth labels, 56 components reach the supervised ceiling of the 56 observables on two prongs and approach it on three, yet under weak supervision they do not improve on 32 (\cref{app:anomaly-lhco}). Fine-tuning, which also adapts the representation, is not limited in the same way once enough signal events are present.

\subsection{Fine-tuned taggers beyond accuracy}
\label{sec:phys-robust}
\noindent
Accuracy on test jets from the same distribution as the training jets does not show how a tagger behaves on jets that differ from them. We test how fine-tuned taggers respond to symmetry transformations, to jets above their training momentum and to detector and radiation shifts, each time against the same architecture trained from scratch.

Every tagger respects the physical symmetries of reconstructed jets, namely reflection in azimuth combined with charge conjugation, the beam mirror $z\to-z$, and a $180^\circ$ rotation combined with charge conjugation, changing accuracy by at most $0.3$ points (\cref{tab:sys-app}). Under azimuthal reflection alone, or charge conjugation alone, taggers fine-tuned on 1M labels from \ours{} and MPM-W drop by $3.0$ to $5.3$ points, whereas 1M scratch taggers drop by only $0.5$ to $1.2$ points.\footnote{These are drops in accuracy under the transformation. Taggers trained from scratch on 1M jets start from a lower accuracy than the fine-tuned ones.} Rotating a jet by $90^\circ$ in the $(\dEta,\dPhi)$ plane costs \ours{} taggers $4.9$ to $9.4$ points and MPM taggers $7.7$ to $10.9$ points, against $0.25$ points for 1M scratch taggers. This sensitivity reflects real detector physics rather than a pretraining artefact. In a solenoidal magnetic field, opposite charges bend in opposite azimuthal directions, correlating electric charge with $\dPhi$ and the sign of the transverse impact parameter; reflecting $\phi$ alone bends tracks the wrong way, and rotating by $90^\circ$ swaps pseudorapidity with azimuth. Training from scratch on all 100M labels learns the same dependence, with an \hjS{}-shaped encoder losing $2.3$ points under azimuthal reflection and $9.2$ points under a $90^\circ$ rotation, and ParT \citep{qu2022part} losing $5.0$ and $4.5$ points (\cref{tab:sys-app}). Pretraining thus extracts track bending from unlabelled jets that supervised training picks up only with two orders of magnitude more labels, so accurate tracker modelling matters unless symmetry is enforced during training.

Analyses often apply taggers above the momentum range of their labelled training sample. Fine-tuned on 100k labelled jets with $\pt<700$\,GeV and evaluated at $800\le\pt<1000$\,GeV, taggers trained from scratch lose $3.4$ to $3.6$ points relative to all-momentum training, whereas \ours{} taggers lose only $0.3$ to $0.5$ points because their encoders saw unlabelled jets across the full momentum range (\cref{app:phys-pt}). Under detector perturbations rebuilt from particle four-vectors, accuracy drops are comparable across taggers, with $\pm 3\%$ energy scales, energy smearing, and track-parameter smearing each costing less than $0.8$ points, a $+10\%$ neutral energy scale costing $0.8$ to $1.6$ points, and $10\%$ track loss costing $5.0$ to $5.6$ points (\cref{tab:sys-app}). Where background efficiency at a fixed $1\%$ QCD cut shifts appreciably, pretrained taggers of both kinds shift less than scratch taggers by $4$ to $19$ points under impact-parameter smearing, soft radiation, and boosts (\cref{tab:sys-eb-app}), though boosts along the jet axis cost pretrained taggers more accuracy. None of these particle transformers is infrared- and collinear-safe by construction. Splitting the hardest neutral particle flips about $2\%$ of class decisions, adding one soft photon flips about $4\%$, and adding ten soft photons flips about a tenth and shifts fixed-cut QCD efficiency by more than $60\%$, with slightly fewer flips for pretrained taggers (\cref{tab:irc-app}).

Finally, pretraining does not change how much a tagger sculpts the QCD mass spectrum. Cut at $1\%$ QCD efficiency, every trained tagger enriches QCD jets inside the signal mass window by about the same factor, while pretrained taggers keep more signal, so a bump hunt still needs explicit mass decorrelation \citep{dolen2016ddt,louppe2017pivot,kasieczka2020disco} (\cref{app:phys-sculpt}).

\subsection{Saturation and shared errors}
\label{sec:bench-errors}
\begin{figure}[t]
\centering
\includegraphics[width=\linewidth]{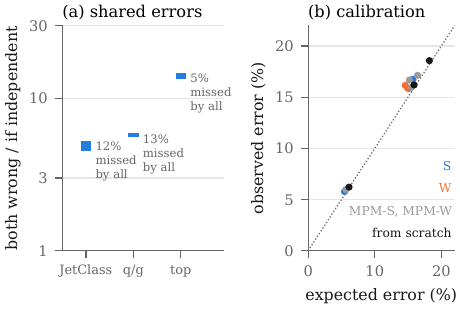}
\caption{\textbf{Different models misclassify largely the same jets.} Models fine-tuned on 1M labeled JetClass jets, and on all quark/gluon and top-quark training jets. (a) For every pair of models: how often both are wrong on the same jet, relative to independent errors. The bar shows the range over pairs. Also shown: the share of jets that all models miss. (b) Each model's expected error, from its own predicted probabilities, against its observed error. Every model is calibrated.}
\label{fig:errors}
\end{figure}

\noindent
As the number of labels grows, the differences between pretrained encoders and encoders trained from scratch become small. They are a few tenths of a point on quark/gluon jets and half a point of accuracy on top-quark jets, although the rejection there still differs by a factor of 1.5 to 1.7. On JetClass they are about two points with 1M labels and a few tenths with 100M. The strongest taggers also end close to each other on every benchmark, as earlier comparisons found for top taggers with very different architectures \citep{kasieczka2019toptagging} and for recent JetClass taggers \citep{favaro2026virtues}, consistent with neural scaling studies \citep{vigl2026scaling,foundationscaling2026} and likelihood-based analyses suggesting that modern taggers approach the statistical limit of their inputs \citep{surf2025}. We ask whether better models or more labels could remove the remaining errors, by comparing the fine-tuned models jet by jet on all three benchmarks (\cref{fig:errors}; \cref{app:ceiling}).

\paragraph{JetClass.} With all labels, every recent tagger reaches between $86.1$ and $86.6\%$, and the training seed alone changes a result by about $0.1$ points (\cref{app:ceiling}). We compare five models fine-tuned on 1M labels: \hjS{}, \hjW{}, MPM-S, MPM-W and an encoder trained from scratch. Any two of them are wrong on the same jet about five times as often as independent errors would be, and about one jet in eight is misclassified by all of them (\cref{fig:errors}a). Every model is calibrated, so the jets that a model gets wrong are jets that it rates as uncertain (\cref{fig:errors}b). The most frequent confusions are between physically similar classes: $W$ and $Z$ bosons, whose masses differ by about the jet-mass resolution, Higgs decays to gluons and to four quarks, and QCD jets and Higgs decays to gluons. These three account for more than a third of the errors. For most errors the true class is the second choice, and combining our taggers improves on the best single tagger by at most $0.02$ points (\cref{app:ceiling}). A hundred times more labels change little: \hjS{} fine-tuned on all 100M jets classifies correctly only a tenth of the jets that all 1M-label models miss. Pretraining reaches this level with fewer labels, but we see no sign that it raises the level. With all labels, the models therefore end close to a common accuracy on JetClass, and the rejections and the regime with few labels separate them more.

\paragraph{Quark/gluon and top-quark tagging.} On the two transfer datasets every training jet is used. Any two fine-tuned taggers are wrong on the same jet about six times as often as independent errors would be on quark/gluon jets, and about fourteen times as often on top-quark jets. The jets that all taggers miss, 13\% and 5\% of the test jets, make up most of each tagger's errors. On quark/gluon jets, they are quark jets with as many particles as a typical gluon jet and gluon jets with as few as a typical quark jet. Particle multiplicity is one of the main differences between quark and gluon jets, so these jets look like the other class, and no tagger can label them from the final state alone. Averaging the taggers' predicted probabilities improves on the best single tagger by at most two hundredths of a point, and the last order of magnitude of labels adds less than a point. The published taggers, with different architectures and pretraining, also end within less than a point of each other (\cref{tab:qg,tab:top}). In accuracy, current models are therefore close to a common limit on both benchmarks. The rejection at low background efficiency is not saturated: on top-quark jets, pretraining still raises it by a factor of 1.5 to 1.7 over the same architecture trained from scratch in our pipeline (\cref{tab:top}). The shared errors also need not be irreducible. On top-quark and QCD jets generated by a model whose likelihood ratio is known, the best taggers reject about six times fewer QCD jets at $50\%$ top efficiency than the optimal classifier. More training data does not close this gap \citep{geuskens2024limit}.

\section{What the frozen representation encodes}
\label{sec:physics}

\noindent The benchmarks of \cref{sec:benchmarks} establish that frozen \ours{} features perform strongly on jet classification and weakly supervised anomaly detection, and \cref{sec:everydepth} showed that pairing multi-depth latent supervision with context self-distillation raises final-layer accuracy without inspecting the internal layers. Here we probe the frozen representation directly to answer three linked questions, namely what jet physics is captured without labels, how the pretraining targets organise that information from shallow to deep layers, and what the resulting geometry of the classes means for which block an analysis should read. Both \ours{} and MPM build similar kinematic features in their early blocks. Combining multi-depth latent supervision with context self-distillation reorganises the deeper blocks of \ours{} around decay structure while reducing sensitivity to jet orientation and between-class energy-flow distance. Throughout, we compare \ours{} against standard physics observables and a randomly initialised encoder to isolate what pretraining adds beyond inputs and architecture, alongside MPM-S and MPM-W as representative masked-reconstruction baselines predicting fixed low-level particle tokens on the same data and schedule (\cref{sec:recipe,app:mpm}), and \hjP{} as single-block latent prediction (\cref{sec:building}). We use the encoders pretrained without particle masses so that probes cannot read generator hadron species directly (\cref{app:masses}).

\subsection{Physics encoded in the frozen features}
\label{sec:phys-content}
\noindent
We first examine what physical structure \ours{} encodes at its output across three scales, moving from jet-level substructure to prongs and finally to single particles.

\begin{figure}[t]
\centering
\includegraphics[width=\linewidth]{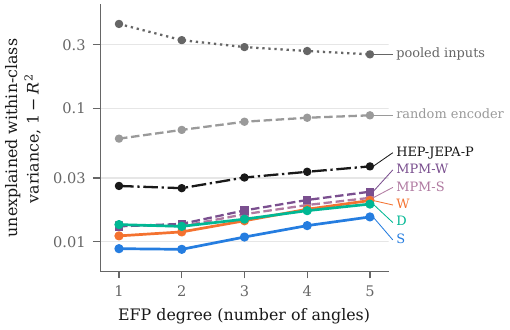}
\caption{\textbf{The logarithms of all energy flow polynomials up to degree five are linearly decodable within each class.} Unexplained within-class variance, $1-R^2$, of linear regressions of the logarithms of all 101 energy flow polynomials (EFPs) up to degree five from frozen jet features, averaged by polynomial degree (number of pairwise angles); lower is better. Curves compare \ours{} (S, W, D), MPM-S and MPM-W, \hjP{}, a randomly initialised encoder, and pooled particle inputs.}
\label{fig:efp}
\end{figure}

\paragraph{Substructure within a class.} Jet substructure observables describe how a jet's energy is shared among its particles. The soft-drop mass is the mass of the groomed jet, $N$-subjettiness ratios measure how well the jet matches a given number of hard prongs, and energy flow polynomials (EFPs) form a linear basis for all infrared- and collinear-safe observables, the ones that can be calculated in perturbative QCD \citep{komiske2018efp}. If a linear map recovers these observables from the frozen features, the representation contains the information that analyses already rely on, in an explicit form that a simple read-out can use. The jet class already fixes much of each observable, so a regression over all ten classes would mostly measure how well the class is known. We therefore fit and score each regression within a single class. What remains there is the substructure that varies from jet to jet, such as how far a $W$ jet's mass lies from the $W$ mass or how clearly a top-quark jet shows three prongs. Linear probes on frozen \ours{} features recover the logarithms of all 101 EFPs up to degree five with at most about $2\%$ of the within-class variance unexplained, ahead of MPM, roughly twice as sharp as \hjP{}, and well ahead of a random encoder or pooled inputs (\cref{fig:efp}). On low-level summaries such as soft-drop mass ($R^2\approx 0.80$) and particle multiplicity ($0.99$), \ours{} and masked token reconstruction (MPM) perform equally well (\cref{app:phys-substructure}). On multi-prong substructure, \ours{} separates from the baselines: for the three-to-two-prong $N$-subjettiness ratio $\tau_{32}$, \ours{} reaches $R^2=0.71$ to $0.73$, compared with $0.60$ to $0.61$ for MPM, $0.39$ for \hjP{}, and $0.26$ for random weights. Both masked objectives therefore capture single-scale observables such as mass and multiplicity equally well. The advantage of \ours{} appears in multi-prong substructure such as $\tau_{32}$, which depends on correlations across the whole jet.

\begin{figure*}[t]
\centering
\includegraphics[width=\linewidth]{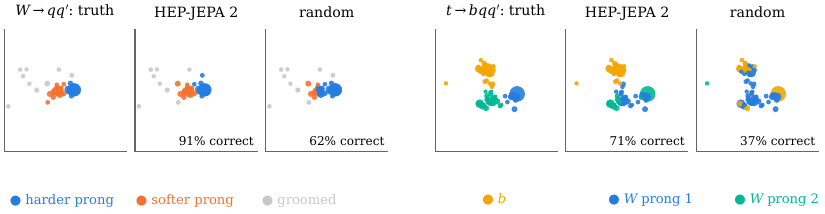}
\caption{\textbf{Frozen particle embeddings resolve jet prongs and top-quark decay roles on unseen test jets.} Linear per-particle read-outs from the last four blocks (trained on 2k jets per class), with marker area proportional to $\pt$, shown for a $W$-boson jet (left, soft-drop prongs and groomed radiation) and a top-quark jet (right, $b$ prong and two $W$ prongs). Each jet is chosen to lie closest to the test-set median accuracy of \hjW{}; Random denotes the random encoder matching W.}
\label{fig:seg}
\end{figure*}

\paragraph{Prong segmentation, cross-resonance matching, and $Z$ flavour.} Jet-level classification never asks which particle belongs to which prong, yet substructure analyses rely on assigning particles to prongs and prongs to decay products. Because JetClass stores no per-particle truth, we label particles with standard clustering algorithms (\cref{app:phys-seg}): soft-drop prongs and groomed radiation in two-prong jets (\Hbb, \Hcc, \Hgg, \Wqq, \Zqq), three exclusive-$k_{\mathrm{T}}$ subjets in three- and four-quark jets (\Tbqq, \Hfq), and top-quark decay roles in reconstructed \Tbqq{} jets, where the pair of subjets with mass closest to the $W$ mass gives the two $W$ prongs and the third subjet the $b$ prong. A linear classifier assigns each particle to a prong from its frozen \ours{} embedding. In two-prong jets, the predicted and true particle sets of a prong overlap by about $75\%$ (intersection over union, averaged over prongs), and the errors lie mainly along prong boundaries, where the clustering assignment is a convention (\cref{fig:seg,tab:seg}). While MPM is close on two-prong splits ($72$ to $74\%$), \ours{} leads by about five points on top-quark decay roles, which require identifying which pair of subjets reconstructs the $W$ boson ($52$ to $54\%$ against $47$ to $49\%$ for MPM and $29\%$ for random weights).

\begin{table*}[t]
\caption{\textbf{Frozen particle embeddings segment jets into prongs, match prongs of the same origin across different decays, and recover the flavour of $Z$ decays, which no training label separates.} Segmentation reports instance mean intersection over union (\%) of a linear read-out per particle (2k training and 1k test jets per class) for soft-drop prongs, three exclusive-$k_{\mathrm{T}}$ subjets, and top-quark roles. Prong correspondence embeds each prong as the mean of its particle embeddings and gives the share (\%) of nearest neighbours in a mixed collection of \Hbb, \Hcc, \Hgg, and \Wqq{} prongs (chance $25\%$) belonging to the target class, either inside the full jet or embedded alone. The truth column gives the balanced accuracy (\%) of $Z\to q\bar q$ flavour ($b$, $c$, or light; chance $33\%$) from jet features.}
\label{tab:seg}
\begin{ruledtabular}
\begin{tabular}{llccccccc}
& & \multicolumn{3}{c}{Segmentation} & \multicolumn{3}{c}{Prong correspondence} & \multicolumn{1}{c}{Truth} \\
\cmidrule(lr){3-5}\cmidrule(lr){6-8}\cmidrule(lr){9-9}
& & 2-prong & 3-subjet & roles & $Z_{b\bar b}\to H_{b\bar b}$ & $Z_{q\bar q}\to W$ & $Z_{b\bar b}$, alone & $Z$ \\
\colrule
\multirow{4}{*}{\ours} & S & 74.4 & 57.6 & 52.1 & 68 & 74 & 59 & 84.9 \\
 & S-distilled & 74.7 & 57.4 & 52.6 & 76 & 73 & 66 & 85.9 \\
 & W & \textbf{76.5} & \textbf{60.1} & \textbf{54.4} & \textbf{79} & \textbf{75} & \textbf{69} & \textbf{89.4} \\
 & D & 73.7 & 58.4 & 54.0 & 76 & 71 & 68 & 89.0 \\
\cline{1-9}
\multirow{3}{*}{\shortstack[l]{Other self-\\supervised}} & \hjP{} & 64.1 & 43.1 & 33.0 & 27 & 38 & 25 & 62.5 \\
 & MPM-S & 72.2 & 53.6 & 46.8 & 61 & 65 & 42 & 83.1 \\
 & MPM-W & 73.9 & 55.8 & 49.2 & 45 & 62 & 40 & 86.8 \\
\cline{1-9}
\multirow{3}{*}{References} & Random encoder (S) & 56.1 & 37.9 & 28.6 & 23 & 41 & 23 & 51.5 \\
 & Random encoder (W) & 57.2 & 37.4 & 29.0 & -- & -- & -- & 56.2 \\
 & Particle inputs & 49.5 & 31.5 & 25.4 & 22 & 34 & 22 & 48.2 \\
\end{tabular}
\end{ruledtabular}
\end{table*}

The same particle embeddings align physically equivalent prongs between $Z$ decays and Higgs- or $W$-boson decays (\cref{tab:seg}). Representing each prong by the mean of its particle embeddings, nearest neighbours of $Z\to b\bar b$ prongs in a mixed pool of \Hbb, \Hcc, \Hgg, and \Wqq{} prongs come most often from \Hbb{} (up to $79\%$ for \hjW{} against $45$ to $61\%$ for MPM and $25\%$ chance), and most of this correspondence remains when the prong is embedded without the rest of the jet ($69\%$ in \hjW{} against $40$ to $42\%$ for MPM). Light-quark $Z$ prongs likewise match $W$-boson prongs, and at the jet level frozen \ours{} features recover the unseen $Z\to q\bar q$ decay flavour at up to $89\%$ balanced accuracy (\cref{tab:seg}). Prongs with the same decay products therefore map to similar regions between $Z$ decays and Higgs- or $W$-boson decays, which ten jet-class templates could not do once a prong is isolated, except for charm, which stays near chance for every encoder.

\paragraph{Decay roles in particle context.} A particle's role inside a top-quark jet cannot be read from its own kinematics alone, because identifying the $b$ prong depends on which other two subjets form the $W$ boson. Averaging particle embeddings per exclusive-$k_{\mathrm{T}}$ subjet, a linear classifier identifies the $b$ subjet in roughly $70\%$ of top-quark jets for both \ours{} ($68$ to $70\%$) and MPM-W ($69\%$), above gradient-boosted trees on the subjet's own observables ($64\%$; \cref{app:phys-context}).

\begin{figure*}[t]
\centering
\includegraphics[width=\linewidth]{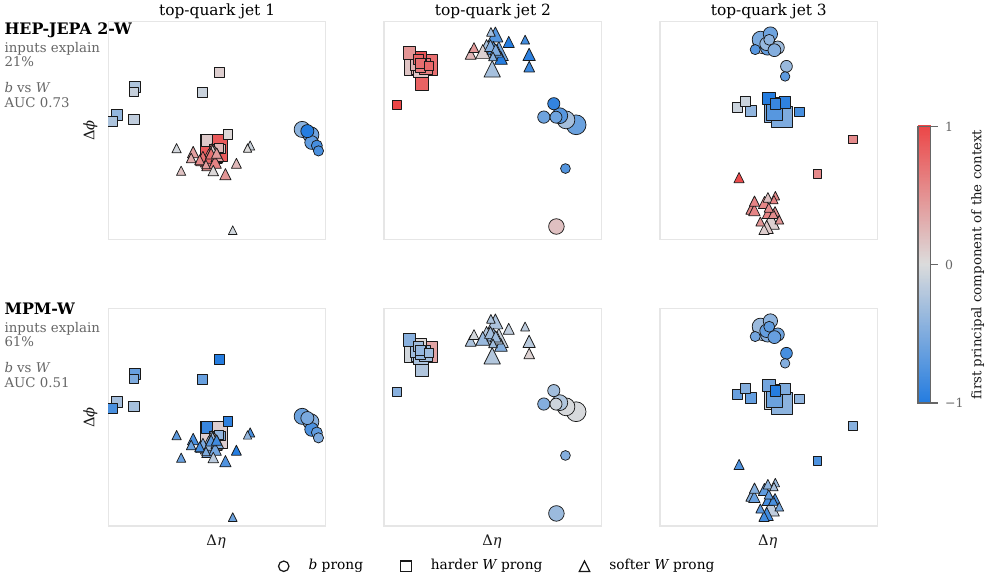}
\caption{\textbf{The unsupervised context direction in \hjW{} separates $b$-prong from $W$-prong particles in top-quark jets.} Shown are the first three held-out \Tbqq{} jets with 20 to 60 particles and a reconstructed $W$ boson, with marker area proportional to $\sqrt{\pt}$. After predicting each particle's final embedding from its own inputs using a multilayer perceptron, colour encodes the first principal component of the remainder across 1.5k held-out top-quark jets. Own inputs account for $21\%$ of the embedding variance in \hjW{} (top) against $61\%$ in MPM-W (bottom), and the quoted AUC measures how well this unsupervised direction separates $b$-prong from $W$-prong particles.}
\label{fig:resid}
\end{figure*}

To inspect what context the encoder encodes into each particle without supervision, we train a small multilayer perceptron to predict each particle's final embedding from its own inputs and take a principal component analysis of the remainder over held-out top-quark jets (\cref{fig:resid,app:phys-context}). In \hjW{}, a particle's own inputs account for only $21\%$ of the variance of its final embedding (against $61\%$ in MPM-W and $49$ to $50\%$ in randomly initialised encoders), and the first principal component of the remainder separates $b$-prong from $W$-prong particles with an AUC of $0.73$, well above a supervised classifier trained directly on each particle's own inputs ($0.59$). \hjS{} and \hjSd{} show the same separation in their top two remainder components, whereas in MPM-W and randomly initialised encoders the leading output remainder direction gives a role AUC of $0.52$ and $0.51$ (per-block peaks, including \hjD{} at block 14, and 32-component linear read-outs are given in \cref{app:phys-context}). This clarifies what the single-particle context measured in \cref{sec:queries} contains. Unlike a random encoder, which repeats a jet-wide mass summary across particles, the leading contextual components beyond a particle's own inputs separate the $b$ prong from the $W$ prongs in \ours{}.

Thus, masked token reconstruction matches \ours{} when local kinematics, angular clustering, or a trained read-out over whole subjets are sufficient. \ours{} improves on it when a single particle's or prong's own embedding must encode its relation to the rest of the decay.

\subsection{How the pretraining targets organise information across depth}
\label{sec:organized}
\noindent
To see what changes inside the layers behind the final-layer gains of \cref{sec:everydepth}, we probe the network block by block, comparing pretraining objectives (\ours{} against MPM) and the four runs of \cref{sec:everydepth} that add context self-distillation and multi-depth latent supervision separately and together.

\begin{figure*}[t]
\centering
\includegraphics[width=\linewidth]{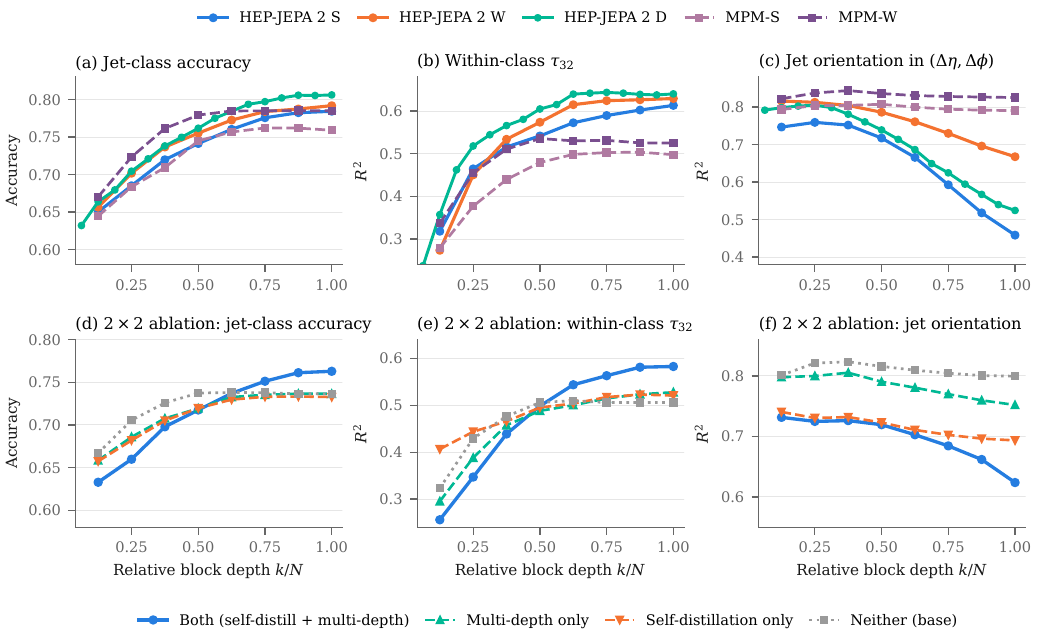}
\caption{\textbf{Pairing context self-distillation with multi-depth latent supervision drives deep-block refinement of class and multi-prong substructure while reducing raw jet-orientation dependence.} Per-block linear read-outs plotted against relative block depth ($k/N$ for block $k$ of $N$), showing ten-class JetClass accuracy (left), within-class $\tau_{32}$ $R^2$ (centre), and jet principal-axis orientation $R^2$ (right). Top row (a--c) compares \ours{} (S, W, D) with MPM-S and MPM-W; bottom row (d--f; $2\times 2$ ablation) shows the four runs of \cref{sec:everydepth} (neither addition, context self-distillation alone, multi-depth supervision alone, and both combined). Complete 19-model values, including all design-ladder variants and nonlinear MLP orientation probes, are given in \cref{tab:ladder-depth-app}.}
\label{fig:depth-org}
\end{figure*}

\Cref{fig:depth-org} follows three quantities from block to block (all values in \cref{tab:ladder-depth-app}). Ten-class accuracy measures how much of the jet class a block holds, and within-class $\tau_{32}$ how much of the three-prong structure that the class does not fix. The third is the orientation of the jet's principal energy-flow axis in the $(\dEta,\dPhi)$ plane, which changes when the jet is rotated. Up to mid-depth, \ours{} and MPM reach similar class accuracy and $\tau_{32}$. Two further quantities, the soft-drop mass and the two-prong segmentation, on which \ours{} and MPM tie at the output (\cref{sec:phys-content}), are listed per block in \cref{tab:profile-app}. In \ours{} they peak at mid-depth (within-class $R^2$ of $0.77$ to $0.78$ and $73$ to $75\%$ overlap) and decline slightly towards the output. Beyond mid-depth, the two objectives diverge (\cref{fig:depth-org}, top row). In MPM-S and MPM-W, class accuracy and within-class $\tau_{32}$ largely level off after block 4 while jet orientation stays flat to the output ($R^2=0.79$ to $0.83$). In \ours{}, class accuracy and $\tau_{32}$ continue rising through the deep blocks (reaching $80.6\%$ and $0.64$ in \hjD{}), over the same blocks where the $R^2$ of a linear probe for the orientation drops to $0.46$ in \hjS{} (the lowest among the encoders) and $0.52$ in \hjD{}. Replacing the linear probe with a nonlinear multilayer perceptron shows the same drop ($0.86$ to $0.49$ in \hjS{} and $0.90$ to $0.51$ in \hjD{}, against $0.88$ to $0.91$ at the output of MPM and $0.74$ directly from the raw particle list), indicating that much of the orientation dependence is lost even to a nonlinear probe in the deep layers (\cref{tab:ladder-depth-app}).

Repeating these probes along the design ladder and for the four runs of \cref{sec:everydepth}, which add context self-distillation and multi-depth latent supervision separately and together, shows which ingredients produce this progression (\cref{fig:depth-org}, bottom row; \cref{tab:ladder-depth-app}). Earlier stages of the design ladder and the runs with either term alone level off after the middle blocks and keep the orientation $R^2$ high ($0.69$ to $0.81$ linearly and $0.78$ to $0.89$ with a multilayer perceptron). Only combining both additions together produces the full deep-block rise in class accuracy ($71.8$ to $76.3\%$) and within-class $\tau_{32}$ ($0.50$ to $0.58$) alongside the drop in orientation ($0.73$ to $0.62$ linearly and $0.83$ to $0.68$ nonlinearly), matching the combined gain seen in \cref{sec:everydepth}. The unsupervised top-quark decay role of \cref{sec:phys-content} follows the same split, rising to the last block only when both additions are active, whereas in earlier ladder variants it peaks near block 4 and decreases towards the output (\cref{app:phys-context}). Rotating a jet in the $(\dEta,\dPhi)$ plane changes every particle's coordinates while leaving the decay approximately unchanged, so the orientation measures how much of the raw coordinate frame a block still carries. MPM, whose targets encode each hidden particle's inputs, coordinates included, keeps the orientation to its last block. In \ours{} it falls in the deep blocks, and only when context self-distillation and multi-depth latent supervision act together. This describes what a single block retains. A fine-tuned tagger reads every block, and its response to rotated jets is tested separately in \cref{sec:phys-robust}. The fall parallels the depth split of \cref{sec:everydepth}, where the same combination keeps particle-level detail in the shallow blocks and removes it from the deep ones. The orientation, which is carried by the particle coordinates, seems to move with that detail.

\begin{figure*}[t]
\centering
\includegraphics[width=\linewidth]{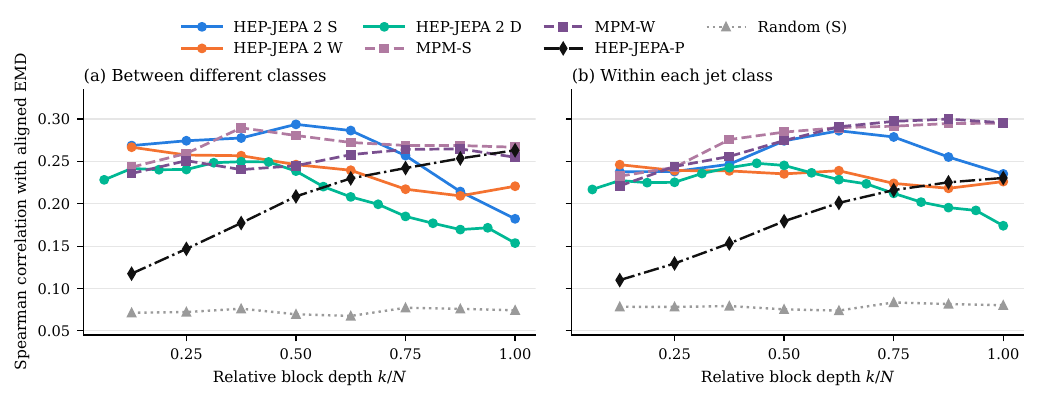}
\caption{\textbf{In \ours{}, between-class alignment with the energy mover's distance drops in the deeper blocks while MPM and \hjP{} remain flat or rise.} Spearman correlation between Euclidean distances of each block's pooled features and the aligned EMD over 10k test jets (1k per class), plotted against relative depth $k/N$. Panel (a) shows the mean correlation over all 45 distinct class pairs, removing average offsets between classes; panel (b) shows the mean correlation over pairs within the same class. Per-block values appear in \cref{app:phys-metric}, and overall correlations against EMD, LOT, and spectral EMD in \cref{tab:metric}.}
\label{fig:metric}
\end{figure*}

\paragraph{Energy-flow distances across depth.} Collider physics also defines intrinsic distances between jets, including the energy mover's distance (EMD), linearised optimal transport (LOT), and the orientation-free spectral EMD \citep{komiske2019emd,cai2020lot,larkoski2023spectral,gambhir2024specter}. Comparing Euclidean distances in standardised jet-feature space against these metrics over all 50M pairs of 10k test jets shows that every encoder agrees much more closely with orientation-free distances than with EMD computed on the jets as they are (unaligned EMD), a preference already shared by pooled inputs and random weights and therefore driven mainly by pooling particles into jet features; raw particle lists ($0.42$) and EFPs ($0.41$) agree with EMD computed after rotating each jet's principal $\pt$-flow axis to a common direction (aligned EMD) better than every encoder's jet features ($0.15$ to $0.31$; \cref{tab:metric,app:phys-metric}). Tracking aligned EMD block by block reveals the same shallow-to-deep transition in global geometry (\cref{fig:metric,app:phys-metric}). Evaluated separately per pair of classes so that average class offsets are removed, between-class agreement with aligned EMD falls in the deeper blocks of \ours{} (from peaks of $0.25$ to $0.29$ down to $0.15$ to $0.22$), whereas it stays flat in MPM ($0.25$ to $0.27$) and rises in \hjP{} ($0.12$ to $0.26$). Within each class, agreement remains moderate in \hjS{} and \hjW{} and eases in the deepest blocks of \hjD{}, while rising to $0.30$ in MPM. Agreement with aligned EMD between classes falls in the same deep blocks where class accuracy rises, which is consistent with a reorganisation around decay type. This agrees with the depth split seen in the teacher in \cref{sec:everydepth}, where shallow blocks remain close to particle inputs and deeper blocks encode the jet.

\subsection{Class geometry and the choice of block}
\label{sec:phys-consequences}

\begin{figure*}[t]
\centering
\includegraphics[width=\linewidth]{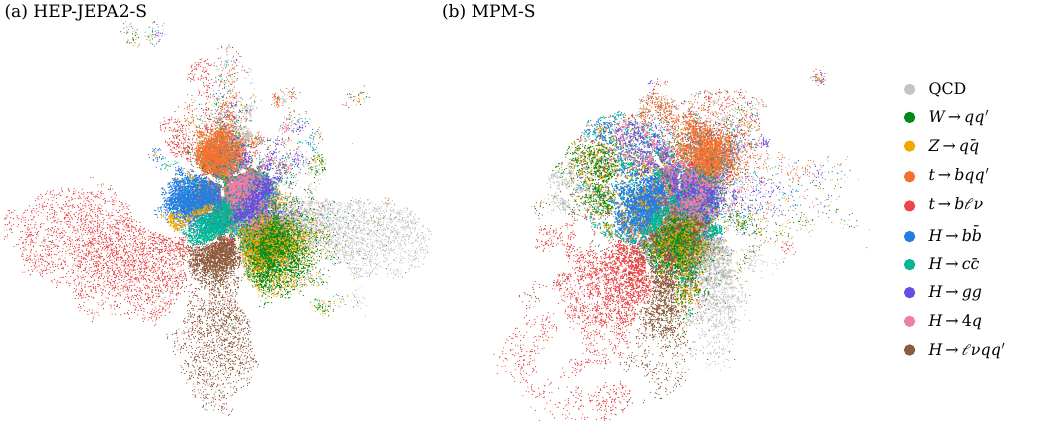}
\caption{\textbf{Frozen \hjS{} jet features group jets by decay more cleanly than MPM-S.} Two-dimensional MERIDIAN map \citep{tarashansky2026meridian} of the pooled jet features read by the linear probe, for (a)~\hjS{} and (b)~MPM-S, built from the full features of the same 30k validation jets (3k per class) and rotated to a common orientation. In \hjS{}, most classes have a region of their own, \Hcc{}, \Hgg{}, \Hfq{}, and QCD jets share their borders, and \Wqq{} and \Zqq{} jets mix. In MPM-S, the classes overlap more. \Hlnu{} jets, for example, keep $52\%$ of their 15 nearest neighbours in their own class, against $78\%$ in \hjS{}. The map keeps large-scale distances better than t-SNE \citep{vandermaaten2008tsne} at similar local fidelity, but the position of a class relative to distant classes carries no meaning.}
\label{fig:classmap}
\end{figure*}

\paragraph{Decay clusters.} We first ask whether jets of one class lie close together in the frozen features. A two-dimensional map of the frozen jet features of \hjS{} shows this grouping, with $W$ and $Z$ jets sharing one region, whereas MPM-S mixes most hadronic classes (\cref{fig:classmap}). Across the \ours{} family, about $60\%$ of a jet's 15 nearest neighbours in the full feature space belong to its own class, against about half for MPM. A simple test of the same property needs no trained classifier. For each class we average the frozen jet features of a few labelled jets, ten or 1000 per class, and call this average the class prototype. Each test jet is then assigned to the class whose prototype lies closest. This reaches $65$ to $66\%$ accuracy with \ours{} from ten labelled jets per class and $71$ to $73\%$ from 1000, ahead of MPM ($46$ to $50\%$ and $61$ to $62\%$) and \hjP{} ($28\%$ and $43\%$; \cref{app:phys-cf}).

\begin{figure}[t]
\centering
\includegraphics[width=\linewidth]{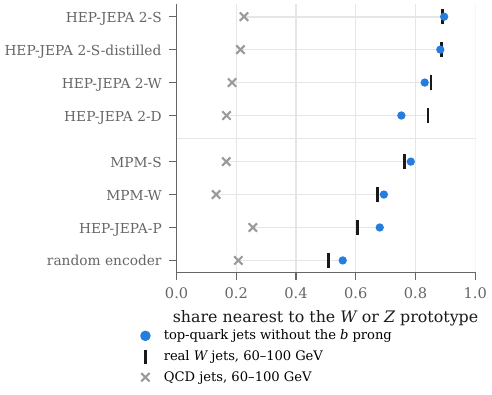}
\caption{\textbf{With its $b$ prong removed and boosted back to the top-quark momentum, a top-quark jet in \hjS{} lands nearest to the $W$ or $Z$ prototype as often as a real $W$-boson jet of the same mass.} Share of jets nearest to the $W$ or $Z$ class prototype in frozen jet-feature space for 15k \Tbqq{} test jets with their $b$ prong removed, re-centred, and boosted back to the original top-quark momentum at fixed mass, alongside real $W$-boson and QCD jets in the 60 to 100\,GeV mass window. Prototypes are means of unmodified jets with no training (\cref{app:phys-cf}).}
\label{fig:counterfactual}
\end{figure}

\paragraph{Counterfactual test.} Class prototypes also allow a test of what the $W$ region contains. Here each prototype is the average over all unmodified test jets of its class, and a jet is assigned to the class whose prototype points in the most similar direction in feature space (largest cosine similarity; \cref{app:phys-cf}). We take a \Tbqq{} jet, remove its $b$ prong, re-centre the remaining particles, and boost them back to the original top-quark momentum at fixed mass. What remains is a two-prong decay like that of a $W$ boson, with a mass in the 60 to 100\,GeV window (\cref{fig:counterfactual,app:phys-cf}). If the features place jets by their decay, these edited jets should land near the $W$ and $Z$ prototypes as often as real $W$-boson jets of the same mass, and far more often than QCD jets of that mass. Because hadronic $W$ and $Z$ decays look alike and share one region of the map, a jet counts as matched when it lands nearest to either prototype. Without any training, $89\%$ of the edited jets in \hjS{} land nearest to the $W$ or $Z$ prototype, the same share as real $W$-boson jets in the same mass window ($89\%$), against $23\%$ of mass-matched QCD jets. \hjSd{} and \hjW{} ($88\%$ and $83\%$), MPM-S ($78\%$), and MPM-W ($69\%$) match their own real-$W$ rates within three points, \hjD{} falls short ($75\%$ against $84\%$), and \hjP{} ($68\%$ against $61\%$ for its real $W$ jets) and the randomly initialised encoder ($56\%$ against $51\%$) show the same pattern (\cref{app:phys-cf}). In every one of these feature spaces, the edited jets therefore land where real $W$ jets land, near the $W$ and $Z$ prototypes. The test shows what this region contains, but it does not separate pretrained from random features. Jet momentum still affects the assignment, since omitting the boost lowers the match rate for every encoder.

In practice, the choice of frozen \ours{} block depends on the analysis task. Deep blocks are best suited to jet classification, prong roles, and weak supervision, while shallow blocks are better suited to energy-flow distances.

\section{Conclusion}
\label{sec:conclusion}

\noindent We introduced \ours{}, a joint-embedding predictive architecture for jets at particle colliders, and studied what it takes for such a model to learn a strong frozen representation. Starting from the prediction task of HEP-JEPA applied to single particles, we changed one design choice at a time. The predictor's queries, its depth and C/A subtree masking set what it must infer. Grounding the predictions in a frozen codebook of each particle's input features, together with multi-depth latent supervision and context self-distillation, sets what the representation retains. Together these raise the frozen linear probe on JetClass from $66.3\%$ to $80.2\%$, and at our budget a deeper encoder outperformed a wider one with half its parameters. The frozen features save more than an order of magnitude of labels on JetClass, and the pretrained encoders transfer to quark/gluon and top tagging with a different jet radius and detector simulation, including full ATLAS simulation, where they improve rejection without larger systematic uncertainties at the largest training set. Fine-tuned with all labels and the generator-level particle masses, \hjD{} matches the best supervised tagger on JetClass. On the LHC Olympics, a fine-tuned encoder gives the strongest signal enhancement in our comparison once enough signal is present, while boosted trees on frozen features remain usable below that. Block-by-block probes show that shallow blocks keep particle-level detail, while deep blocks encode prong roles and jet class.

Masked particle modelling, which reconstructs a token of each hidden particle's input features, shows what the latent targets add. Trained with the codebook target alone, a variant of our model matches MPM-S on the linear probe. \ours{} and MPM also perform alike where the information sits in each particle's own features, as for the jet mass, the multiplicity and the split into two prongs. The latent targets help where an embedding must relate a particle to the rest of the decay, as for three-prong structure, the decay roles in top-quark jets and the correspondence between prongs of different resonances, and they place jets of the same class closer together. Latent prediction alone does not give these gains, since \hjP{}, which predicts only the teacher's last block, falls behind MPM on three-prong structure. For jets, the targets therefore need both each particle's own features and the teacher's view of the whole jet.

These results bear on how foundation models for jets are built and compared. With all labels, the strongest taggers end close to each other in accuracy on every classification benchmark we studied, as earlier comparisons also found \citep{kasieczka2019toptagging,favaro2026virtues}, so full-label accuracy separates pretraining methods poorly. The differences between them appear with few labels, in background rejection, in transfer to other datasets and in the representation itself. Probes of what each block encodes showed why a design step helped and also what it removed. With the codebook target alone, for example, each deeper teacher block encoded a particle's charge sign less well, and multi-depth latent supervision kept it in every block. Such probes should therefore accompany downstream benchmarks when pretraining objectives are compared. They also show that one pooled embedding per jet is not enough. Earlier blocks agree more closely with energy-flow distances, while deep blocks encode prong roles and the jet class. Language and vision models also often give their most useful features in intermediate layers rather than in the last one \citep{skean2025layer,bolya2025perception}. We therefore suggest that pretrained jet encoders be released and evaluated with features from several blocks. Finally, a foundation model inherits its simulation. Pretraining on Pythia jets did not reduce the drop in performance on Herwig jets, a dependence on the generator that is known for quark/gluon tagging \citep{gras2017qg}, and the \ours{} encoders learned from unlabelled simulation how tracks bend in the magnetic field. Robustness to the generator and to the detector therefore does not come with pretraining. It has to be built in, for example through resimulation \citep{harris2025resim}, or may come from pretraining on collision data. Evaluating foundation models should therefore include tests across generators and of detector systematics, such as those of the ATLAS open data \citep{atlas2024top}.

Three directions follow from these results. First, pretraining on collision data has begun: OmniLearned uses CMS open data \citep{bhimji2025omnilearned}, and OmniJet-$\alpha$ has been pretrained on the Aspen Open Jets dataset built from it \citep{amram2025aspen}. A label-free objective such as ours needs neither labels nor paired simulation, so it can use such data directly. Pretraining on several generators would show how much of the drop on Herwig jets comes from training on one generator, and pretraining on collision data whether the encoder then learns the track bending of the real detector rather than that of the simulation. Second, large taggers are already distilled into networks small enough for the hardware trigger \citep{bal2024distillnet,benyas2026fpga,rozanov2026trigger}, with tools such as hls4ml \citep{duarte2018hls4ml}, using labels or a teacher fine-tuned for one task. Our kinematics-only encoders were distilled block by block, without labels and without a downstream task, and the same encoders served top tagging in fast and in full detector simulation and the LHC Olympics. Distillation of this kind could give one compact encoder for each set of detector inputs, such as those available in the trigger, although our smallest students are the size of ParT and smaller ones are untested. Third, since the targets decide what the representation keeps, they can be chosen for the physics an analysis needs. The ATLAS flavour tagger already trains with auxiliary targets for the origin of each track and for shared vertices \citep{atlas2026gn2}. Targets for secondary vertices could keep vertex structure in the same way for heavy flavour or long-lived particles. Where an analysis must not depend on how the tracker is simulated, the exact detector symmetries (azimuthal reflection with charge conjugation, the beam mirror, and a rotation by $180^\circ$ with charge conjugation) could also be built into pretraining, which we have not tested, either through augmentations as for other symmetries in contrastive pretraining \citep{dillon2022jetclr} or through the architecture as for Lorentz symmetry \citep{hermansen2026lorentzssl}.
\medskip

\noindent \emph{Limitations:} We list the limitations below. First, all results are on simulation, from one generator and one parametrised detector, and pretraining on Pythia jets does not reduce the taggers' loss of accuracy on Herwig jets. Second, the pretrained encoders learn how tracks bend in the magnetic field, so their taggers depend on how well the tracker is simulated unless the exact symmetry is imposed, and fine-tuned taggers built on them depend more on the orientation of a jet than taggers trained from scratch. Third, every pretraining configuration was run once, and two identical runs differed by $0.28$ points in the linear probe, so single small differences between design steps are not resolved (\cref{app:details-readouts}). Fourth, the JetClass signals of the weak-supervision test are classes of the pretraining data, and the match with the best supervised tagger uses generator-level hadron masses, which a detector does not measure.

\section*{Data availability}

JetClass \citep{qu2022part}, the quark/gluon dataset \citep{komiske2019efn}, the top-tagging reference dataset \citep{kasieczka2019toptagging} and the R\&D dataset of the LHC Olympics \citep{kasieczka2021lhco} are publicly available. The code and configurations are available at \url{https://github.com/Jai2500/hep-jepa2}, and the model weights at \url{https://huggingface.co/jaibrdhn/hep-jepa2}.

\begin{acknowledgments}
\noindent We thank the Center for Quantum Science and Technology at the International Institute of Information Technology Hyderabad for providing computing resources.

\noindent \emph{Use of AI tools.} AI assistants (Claude, Antigravity) were used to write analysis and plotting code, to run and monitor experiments, and to draft and edit the text and figures.
The authors designed the study, checked the results and take full responsibility for the content of this article.

\end{acknowledgments}

\appendix
\crefalias{section}{appendix}\crefalias{subsection}{subappendix}\crefalias{subsubsection}{subsubappendix}
\crefname{subappendix}{Appendix}{Appendices}
\Crefname{subappendix}{Appendix}{Appendices}
\makeatletter\def\p@subsection{\thesection, Section~}\makeatother
\section{Training, architecture, and evaluation details}
\label{app:details}

\subsection{Inputs, architecture, and codebook}
\label{app:details-arch}
\label{app:details-training}

\paragraph{Inputs and preprocessing.} JetClass \citep{qu2022part} jets are generated with MadGraph5\_aMC@NLO \citep{madgraph2014} and Pythia~8 \citep{sjostrand2015pythia}, passed through Delphes \citep{delphes2014}, and clustered with anti-$k_\mathrm{T}$ $R=0.8$ \citep{cacciari2008antikt} across ten processes (QCD, hadronic and semileptonic top-quark decays, hadronic $W$ and $Z$ decays, and \Hbb, \Hcc, \Hgg, \Hfq{} and \Hlnu). We keep the 80 highest-$\pt$ particles per jet (all particles in $99.1\%$ of jets), each with 17 features computed from the sum of kept particle four-momenta before masking: $\dEta=\eta-\eta_J$ and $\dPhi=\phi-\phi_J$ clipped to $[-0.8,0.8]$; $\log\pt$ and $\log E$ (with $E=\pt\cosh\eta$, massless); $\log(\pt/p_{\mathrm T,J})$ and $\log(E/E_J)$; $\dR=(\dEta^2+\dPhi^2)^{1/2}$ before clipping; electric charge ($-1$, $0$, $+1$) and five particle-type flags (electron, muon, photon, charged or neutral hadron); and $\tanh d_0$, $\tanh d_z$, $\sigma_{d_0}$, and $\sigma_{d_z}$. No feature is standardised (batch normalisation in the tokeniser sets the scale), logarithms clip inputs below at $10^{-6}$, and padded slots are zero. Because jet-relative features are computed before hiding particles, the visible particles fix the total momentum of the hidden set, while the predictor must still infer how that momentum is distributed among hidden particles; this holds for every model including MPM-S and MPM-W.

\paragraph{Architecture.} The tokeniser embeds each particle on its own with four pointwise linear layers, of output widths 128, 256, 512 and $d$. The first and the third layer are each followed by a batch normalisation and a SiLU activation. Before the third layer, the 256 features of the second layer are concatenated with themselves, which is what a PointNet block reduces to when each group contains a single particle. The encoder consists of pre-norm transformer blocks with an MLP ratio of four. In every block, a small network maps four features of each pair of particles to one additive bias per attention head \citep{qu2022part}. These features are $\ln k_{\mathrm{T}}$, $\ln z$, $\ln\dR$ and the logarithm of the pair's invariant mass, computed without particle masses except in the models pretrained with them (\cref{sec:bench-jetclass}). They are standardised with fixed constants and clipped at five, and the last layer of the network starts at zero. To stabilise attention when scaling width or depth, \hjW{} and \hjD{} apply query--key layer normalisation before the attention dot product (with key bias in \hjW{} and without key bias in \hjD{}). The teacher is a moving average of the encoder's transformer blocks and shares the encoder's tokeniser. In each step, the tokeniser embeds every particle of the jet once, the teacher receives all of these embeddings, and the encoder receives those of the visible particles. The teacher's blocks run without dropout and drop path.

The predictor receives, for every visible particle, the encoder's embeddings after all target blocks, concatenated and mapped to width $d$ by a Linear--GELU--Linear network. The last block enters after the encoder's final layer normalisation. A linear map takes this input to the predictor's own width, and 22 pre-norm blocks process the visible particles together with the queries of one hidden region. The predictor has no pairwise bias. Each query is one of 80 learned vectors, selected by the rank of the hidden particle's $\pt$ among all hidden particles of the jet. The hidden regions of a jet are predicted in separate passes that share the visible particles, so a query attends to the visible particles and to the other queries of its own region. A final linear map produces one chunk of width $d$ per target block, and the codebook head $W_c$ reads the chunk that predicts the last block.

\paragraph{Codebook grounding loss.} The seven features $u_j$ of \cref{eq:code} are the hidden particle's $\dEta$, $\dPhi$, $\log\pt$, impact parameters $d_0$ and $d_z$, and their uncertainties, exactly as the encoder receives them. The impact parameters therefore enter through $\tanh d_0$ and $\tanh d_z$, and no further standardisation is applied. The $K=16384$ centroids come from a $k$-means clustering of these features, fitted once on JetClass training jets and then kept fixed. To set the temperature, we treat the codebook as a mixture of isotropic Gaussians with one shared variance $\sigma^2$. We estimate $\sigma^2$ on the 788k particles of 20k validation jets as the mean squared distance of a particle to its nearest centroid, divided by the seven dimensions. The posterior of this mixture is \cref{eq:code} with $T=2\sigma^2=0.0021$. At this temperature a soft assignment $\pi_j$ has a mean entropy of 1.82 nats, its effective number of centroids, the exponential of its entropy, is 9.5 on average, and its largest probability is 0.46 on average. The assignments are computed without gradients. \Cref{tab:hparams-app} lists all settings of the four final encoders, and \cref{alg:step-app} gives one training step.

\begin{table*}[t]
\caption{\textbf{The four final encoders share one recipe and differ in shape.} Pretraining settings of \hjS, \hjW, \hjD{} and \hjSd; an entry spanning several columns holds for all of them. $d$: encoder width; $s$ and $S$: training step and total number of steps; $n_i$: chain distance from visible particle $i$ to the nearest hidden particle of the region being predicted. Parameter counts are taken from the final checkpoints. The encoder count covers its transformer blocks and excludes the tokeniser, which embeds each particle before the first block. The predictor count excludes the input fusion and the codebook head, which are listed separately; all three are discarded after pretraining.}
\label{tab:hparams-app}
\begin{ruledtabular}
\begin{tabular}{llcccc}
& & S & W & D & S-distilled \\
\colrule
\multirow{4}{*}{Encoder} & width $d$, blocks, heads & 128, 8, 8 & 512, 8, 8 & 256, 16, 8 & 128, 8, 8 \\
& query--key normalisation & no & with key bias & without key bias & no \\
& MLP ratio, dropout & \multicolumn{4}{c}{4, 0.1 (0.05 in attention)} \\
& drop path & \multicolumn{4}{c}{0 to 0.25, rising linearly with depth} \\
\cline{1-6}
\multirow{6}{*}{Predictor} & width, blocks, heads & 96, 22, 4 & 384, 22, 6 & 192, 22, 6 & 96, 22, 4 \\
& MLP ratio, dropout & \multicolumn{4}{c}{3, 0.1 (0.05 in attention)} \\
& drop path & \multicolumn{4}{c}{0 to 0.15, rising linearly with depth} \\
& input & \multicolumn{4}{c}{embeddings of every encoder block, fused to width $d$} \\
& queries & \multicolumn{4}{c}{80 learned vectors, one per rank among the hidden particles} \\
& outputs per particle & $8\times128$ & $8\times512$ & $16\times256$ & $8\times512$ \\
\cline{1-6}
\multirow{3}{*}{Masking} & hidden particles & \multicolumn{4}{c}{C/A subtree masking: up to 8 subtrees, 30--50\% of the particles} \\
& limits per subtree & \multicolumn{4}{c}{at most 40\% of the jet's $\pt$, at most 60\% of either leading prong} \\
& visible particles & \multicolumn{4}{c}{contiguous window of the $k_{\mathrm{T}}$ chain, 50--100\% of the rest} \\
\cline{1-6}
\multirow{7}{*}{Objective} & target source & teacher & teacher & teacher & frozen W \\
& target blocks & all 8 & all 8 & all 16 & all 8 \\
& teacher momentum $m$ & \multicolumn{3}{c}{$0.9997\to0.9999$, linear in $s$} & -- \\
& distance $d(\cdot,\cdot)$ & \multicolumn{4}{c}{smooth $L_1$ with $\beta=2$, mean over channels} \\
& averaging & \multicolumn{4}{c}{per region and jet, then over regions and jets} \\
& context self-distillation & \multicolumn{4}{c}{weight $\tfrac12$, particle weight $1/\sqrt{n_i}$} \\
& codebook grounding loss & \multicolumn{3}{c}{$K=16384$, $T=0.0021$, $\lambda(s)=1-0.9\,s/S$} & -- \\
\cline{1-6}
\multirow{4}{*}{Optimisation} & optimiser & \multicolumn{4}{c}{AdamW \citep{loshchilov2019adamw}, $\beta=(0.9,0.999)$, weight decay 0.05 on all parameters} \\
& learning rate & \multicolumn{4}{c}{warm-up to $10^{-3}$ in 18k steps, cosine decay to $10^{-6}$} \\
& steps, batch & \multicolumn{4}{c}{238k steps (four passes over 100M jets), 1680 jets} \\
& particles per jet & \multicolumn{4}{c}{up to 80} \\
\cline{1-6}
\multirow{5}{*}{Parameters (M)} & encoder & 1.59 & 25.23 & 12.65 & 1.59 \\
& tokeniser & 0.36 & 0.56 & 0.43 & 0.36 \\
& predictor & 2.19 & 34.37 & 9.03 & 2.48 \\
& input fusion & 0.15 & 2.36 & 1.11 & 0.15 \\
& codebook head $W_c$ & 2.11 & 8.40 & 4.21 & -- \\
\end{tabular}
\end{ruledtabular}
\end{table*}

\begin{algorithm}[t]
\caption{One training step of \hjS. $q_j$: rank query, the learned vector $e_r$ of the rank $r_j$ of hidden particle $j$; $\tilde h_i$: fused input of visible particle $i$, with $h^{(L)}_i$ taken after the encoder's final layer normalisation; $\hat y^{(L)}_j$: the part of $\hat y_j$ that predicts the last block; $n_i$: number of chain steps from visible particle $i$ to the nearest particle of $\Hid_m$; $\lambda(s)=1-0.9\,s/S$. The regions $m$ are processed in one batched pass. For \hjSd, the frozen \hjW, with its own tokeniser, replaces the teacher in line~\ref{alg:teacher}, the codebook grounding loss of line~\ref{alg:code} is dropped, and lines~\ref{alg:ema} and~\ref{alg:ema2} are skipped. The design steps of \cref{sec:building} build up to this recipe (\cref{fig:ladder}).}
\label{alg:step-app}
\begin{algorithmic}[1]
\Require jets $x$; step $s$ of $S$; target blocks $\ell_1<\dots<\ell_D=L$; centroids $\mu_k$; temperature $T$
\State order each jet's particles along the $k_{\mathrm{T}}$ chain
\State sample hidden regions $\Hid_1,\dots,\Hid_M$, $M\le8$, by C/A subtree masking; $\Hid\gets\bigcup_m\Hid_m$
\State $\Ctx\gets$ chain window of 50--100\% of the particles not in $\Hid$
\State $q_j\gets e_{r_j}$, $r_j$: rank of $p_{\mathrm{T},j}$ within $\Hid$
\State $\{h^{(\ell)}_i\}_{i\in\Ctx}\gets\enc(x_\Ctx)$ \Comment{visible particles}
\State $\{\bar h^{(\ell)}_i\}\gets\tea(x)$ \label{alg:teacher} \Comment{whole jet}
\State $y_i\gets\sg\bigl[\LN(\bar h^{(\ell_1)}_i);\dots;\LN(\bar h^{(\ell_D)}_i)\bigr]$
\State $\tilde h_i\gets\mathrm{MLP}\bigl([h^{(\ell_1)}_i;\dots;h^{(\ell_D)}_i]\bigr)$, $i\in\Ctx$
\For{$m=1,\dots,M$}
  \State $\hat y_{\Hid_m},\,\hat y^{\,\mathrm{ctx}}_{\Ctx}\gets\pred\bigl(\tilde h_{\Ctx},\,q_{\Hid_m}\bigr)$
  \State $\mathcal{L}^{m}_{\mathrm{lat}}\gets\operatorname{mean}_{j\in\Hid_m}d(\hat y_j,y_j)$
  \State $\mathcal{L}^{m}_{\mathrm{ctx}}\gets\operatorname{mean}_{i\in\Ctx}\,n_i^{-1/2}\,d(\hat y^{\,\mathrm{ctx}}_i,y_i)$
  \State $\pi_{jk}\gets\operatorname{softmax}_k\bigl(-\lVert u_j-\mu_k\rVert^2/T\bigr)$
  \State $\mathcal{L}^{m}_{\mathrm{code}}\gets\operatorname{mean}_{j\in\Hid_m}\KL\bigl(\pi_j\,\Vert\,\operatorname{softmax}(W_c\hat y^{(L)}_j+b_c)\bigr)/\log K$ \label{alg:code}
\EndFor
\State $\mathcal{L}\gets\operatorname{mean}_{m,\,\mathrm{jets}}\bigl[\mathcal{L}^{m}_{\mathrm{lat}}+\tfrac12\mathcal{L}^{m}_{\mathrm{ctx}}+\lambda(s)\,\mathcal{L}^{m}_{\mathrm{code}}\bigr]$
\State AdamW step on $\theta$, $\phi$ and $W_c$
\State $m(s)\gets0.9997+0.0002\,s/S$ \label{alg:ema}
\State $\bar\theta\gets m(s)\,\bar\theta+\bigl(1-m(s)\bigr)\,\theta$ \label{alg:ema2}
\end{algorithmic}
\end{algorithm}

\subsection{Read-out and fine-tuning protocols}
\label{app:details-readouts}

\paragraph{Frozen probes.} Every frozen probe reads the encoder rather than the teacher, using the concatenated maximum and mean over particles of each of the last four blocks before the final layer normalisation ($8d$ jet features). The \emph{linear probe} applies batch normalisation and a single linear layer, training two heads in parallel (AdamW, no weight decay, learning rates $10^{-3}$ and $10^{-2}$, 50 passes over 1M labelled jets in batches of 4096, 1.5k-step linear warm-up and cosine decay to $10^{-6}$) and selecting the higher-accuracy head on the 5M validation jets (reported in \cref{sec:building}; the same head is evaluated on the 20M test jets in \cref{sec:benchmarks}). Two identical runs of a preliminary configuration differed by $0.28$ points in the linear probe, so we base design choices on trends that agree across the linear probe, the kNN read-out and the diagnostics rather than on single small differences. The \emph{kNN read-out} centres and unit-normalises the same jet features on the 1M labelled jets and assigns each query jet by a similarity-weighted vote $\sum e^{c/0.07}$ over its 50 nearest neighbours \citep{caron2021dino} (using 20 or 100 neighbours shifts accuracy by at most $0.24$ points). The \emph{attentive probe} attaches ParT's two-block CaiT class-attention head \citep{qu2022part,touvron2021cait} (encoder head count, MLP ratio 4, LayerScale $10^{-5}$) to the frozen particle embeddings, training four heads (last block or last four blocks, learning rates $10^{-3}$ and $3\times10^{-4}$) without weight decay for five passes over 10M labelled jets with the linear-probe batch and schedule, and evaluating the best validation head on the 20M test jets.

\paragraph{Full and few-label fine-tuning.} Full fine-tuning attaches the same class-attention head to the encoder and tokeniser and trains all weights on 100M jets (up to 128 particles, five passes, batch 512, 976{,}560 steps, AdamW, weight decay $0.05$ on matrices, drop path $0.1$, gradient clipping at $1$). Peak learning rates for the head and top encoder block are $10^{-3}/5\times10^{-4}$ (\hjS, \hjSd), $5\times10^{-4}/2\times10^{-4}$ (\hjW), and $7\times10^{-4}/3\times10^{-4}$ (\hjD), decaying by $0.75$ per block ($0.874$ for \hjD{} to match total decay over 16 blocks). The encoder stays frozen for 33k steps before a 59k-step warm-up (head warms up over the first 59k steps), followed by cosine decay to $10^{-6}$; we report final-checkpoint weights on the 20M test jets (an exponential moving average with momentum $0.9999$ agrees within $0.13$ points). Few-label curves (\cref{fig:labels}) draw class-balanced subsets of 1M training jets (up to 128 particles), select checkpoints by lowest validation loss across ten evaluations on 100k jets, and test on 500k jets, running 100 passes (at least 500 steps) at 1k labels, 40 at 10k, 15 at 100k, and five above (batch 256 up to 10k, 512 above). Few-label fine-tuning uses head learning rate $10^{-3}$ (10\% warm-up, encoder frozen during that tenth then warmed up over the next, cosine decay to zero), from-scratch training uses a single $10^{-3}$ learning rate without freezing or layer decay, the few-label attentive probe freezes the encoder, and the few-label linear probe fits a standardised linear layer (AdamW, learning rate $10^{-3}$, weight decay $10^{-3}$, 200 passes, best validation loss). At 1M labels, this standardised 128-particle linear probe sits $0.1$ to $0.3$ points below \cref{tab:jetclass} for \hjS, \hjSd{} and \hjD, and $0.8$ points below for \hjW.

\subsection{Additional pretraining baselines and \hjP{}}
\label{app:details-extra}
\label{app:start}

\paragraph{Kinematics-only encoders.} A kinematics-only encoder starts as a copy of the frozen encoder and its tokeniser, with the tokeniser's first layer restricted to the seven kinematic inputs. It is trained on the same 1M training jets, without their labels, to reproduce the frozen encoder's embeddings of the full-feature jet. The loss is the squared difference between layer-normalised embeddings, averaged over the particles of each jet and over the outputs of all blocks and of the final layer normalisation. Training takes four passes in batches of 512 with AdamW, a peak learning rate of $3\times10^{-4}$ after a warm-up over 5\% of the steps, a weight decay of 0.01 and gradient clipping at one. On 20k validation jets, the final embeddings of the kinematics-only encoders reproduce those of the frozen encoders with $R^2=0.82$ for \hjS, 0.77 for \hjSd, 0.72 for \hjW{} and 0.80 for \hjD.

\paragraph{Retrainings of MPMv2.} \Cref{tab:mpm-config-app} lists the configurations of MPM-S and MPM-W. Both use the codebook and the inputs of \ours{}, our data and our training schedule, and each was run once. Two choices were made from comparisons: the decoder of MPM-S was deepened from three to 22 blocks to match the predictor of steps 2 to 5, which raised its linear probe from $75.3$ to $78.8\%$, and MPM-W averages its loss over all hidden particles of a batch, which was better than the per-jet average with the three-block decoder. No other setting was tuned.

\begin{table}[t]
\caption{\textbf{MPM-S and MPM-W retrain MPMv2 in our pipeline.} Both use the codebook of \ours{} with hard nearest-centroid targets and a cross-entropy loss, our inputs, data and schedule (warm-up over 18k steps, then a cosine to $10^{-6}$), and one run each. Particles that are not hidden are visible.}
\label{tab:mpm-config-app}
\footnotesize
\begin{ruledtabular}
\begin{tabular}{lcc}
& MPM-S & MPM-W \\
\colrule
Encoder ($d$, blks, heads) & 128, 8, 8 & 512, 8, 8 \\
Pairwise attention bias & no & no \\
Decoder ($d$, blks, heads) & 48, 22, 4 & 128, 4, 4 \\
Hidden particles & \multicolumn{2}{c}{each with probability 0.4} \\
Queries & \multicolumn{2}{c}{one learned vector per hidden rank} \\
Target & \multicolumn{2}{c}{nearest of 16384 centroids} \\
Loss averaging & per jet & per hidden particle \\
Optimiser & \multicolumn{2}{c}{AdamW, lr $10^{-3}$, wd 0.05} \\
Schedule & \multicolumn{2}{c}{238k steps of 1680 jets, cosine} \\
Linear probe (\%) & 78.8 & 80.9 \\
\end{tabular}
\end{ruledtabular}
\end{table}

\paragraph{\hjP{}.} \hjP{} applies the prediction task of HEP-JEPA \citep{bardhan2025hepjepa} to individual particles using the encoder, data and training schedule shared by all later steps. It keeps the nearest-neighbour $(\dEta,\dPhi)$ chain, four contiguous 15--20\% hidden windows, 40--75\% visible window, position-embedded hidden queries, last-block layer-normalised teacher targets, smooth $L_1$ loss ($\beta=2$), AdamW cosine schedule and four passes over the 100M JetClass jets (up to 80 particles) of HEP-JEPA. It differs in two groups of settings: working at the particle level replaces eight-particle patches, seven kinematic inputs and the learned patch-centre position embedding added before every encoder block with single particles, 17 input features, a width-128 eight-block encoder, a width-64 six-block predictor (four heads, MLP ratio 3, drop path 0.15) and a per-block learned pairwise attention bias on the four standardised massless ParT pair features; and adopting the common pipeline sets teacher momentum to $0.9997\to 0.9999$, removes the eight register tokens, averages the loss per region and jet, and uses 238k steps of 1680 jets (18k warm-up) instead of 187k steps of 512 jets per GPU (15k warm-up).

\section{Design-study ablations and diagnostics}
\label{app:design}

\subsection{Codebook and latent supervision}
\label{app:mpm}

\noindent Since \ours{} combines codebook supervision (\cref{eq:code}) with multi-depth latent supervision (\cref{eq:dense}), \cref{tab:mpm} separates codebook supervision, which depends only on each particle's input features, from latent supervision, which uses the teacher's jet-contextual embeddings. As a controlled masked-particle-modelling baseline, we include \emph{MPM-S}, a retraining of MPMv2 \citep{leigh2024mpmv2} in our pipeline at the encoder size of \hjS{} with a 22-block, width-48 decoder (\cref{tab:mpm-config-app}). We reuse this baseline in \cref{sec:benchmarks,sec:physics}.

\begin{table}[t]
\caption{\textbf{Combining codebook and latent supervision gives the strongest representation} (128 dimensions, linear probe on the 5M validation jets, \%). Codebook: determined by each particle's input features alone (\cref{eq:code}); MPM-S predicts the nearest centroid with independent masking, hard targets and no pairwise bias (\cref{tab:mpm-config-app}). Teacher: teacher embeddings that depend on the full jet. MPM-S, codebook only and the middle pair all use a 22-block, width-48 predictor or decoder; the bottom pair uses width 96. In ``Codebook, hidden + context'', every teacher target is removed from the four-block model while keeping its four-block encoder input fusion, and the context codebook weight decays with the hidden codebook weight ($0.5 \to 0.05$).}
\label{tab:mpm}
\begin{ruledtabular}
\begin{tabular}{lccc}
Supervision & Codebook & Teacher & Probe \\
\colrule
MPM-S & \checkmark & -- & 78.8 \\
Codebook only & \checkmark & -- & 79.1 \\
\colrule
Codebook, hidden + context & \checkmark & -- & 78.9 \\
Teacher\,+\,codebook, 4 depths & \checkmark & \checkmark & 79.5 \\
\colrule
Teacher, every block & -- & \checkmark & 79.8 \\
\textbf{\ours} & \checkmark & \checkmark & \textbf{80.2} \\
\end{tabular}
\end{ruledtabular}
\end{table}

In \cref{tab:mpm}, codebook supervision alone reaches roughly the same probe accuracy as MPM-S at matched predictor width (79.1\% against 78.8\%), even with our masking, rank queries and pairwise bias. Replacing teacher supervision with codebook supervision on both hidden and context particles while keeping four-block encoder input fusion drops accuracy back to that same level (78.9\%); for context particles, a codebook loss asks the predictor to reproduce features the encoder already sees. Single-block teacher supervision does not help in these runs: at width 48, adding only the teacher's last block to the codebook model lowers probe accuracy from 79.1\% to 78.6\% (\cref{fig:ladder}), whereas four-block latent supervision with context self-distillation raises it to 79.5\%, above every codebook-only run (\cref{app:twobytwo} separates the two terms without the codebook). With a wider predictor and supervision at every block, latent supervision alone reaches 79.8\%, nearly the full accuracy of \ours{}, though widening the predictor accounts for part of the jump over the width-48 runs (\cref{fig:ladder}). Finally, retaining the decaying codebook loss adds a further 0.4 points on the linear probe (79.8\% to 80.2\%) and improves single-particle momentum recovery and recall on boosted decays (\cref{app:grounding}).

\subsection{Representation diagnostics}
\label{app:diagnostics}

\noindent All diagnostics in \cref{sec:building} read frozen full-jet embeddings on held-out validation jets, fitted and evaluated on disjoint jet splits (80\%/20\%): \emph{one-particle class accuracy} fits a ridge classifier (regularisation 10, up to $3\times10^5$ training particles per $\pt$-rank group on 20k jets) on one pre-LN last-block particle embedding (raw 17 inputs reach $0.22$, $0.18$ and $0.18$ for the three hardest particles, next seven, and rest); \emph{particle-property read-outs} fit ridge probes on all post-LN last embeddings of 10k jets and score the three $\pt$-rank groups ($R^2$ for $\dEta,\dPhi,\log\pt$; balanced accuracy for charged-track displacement $|d_0/\sigma_{d_0}|>3$; three-class charge accuracy; five-type macro recall; lepton recall); \emph{teacher audits} train a two-layer 256-unit GELU network (AdamW lr $10^{-3}$, wd $0.01$, three epochs, batch 4096 on 20k jets) per teacher block for charge sign, particle type and displacement, plus ridge $R^2$ for hard-particle $\dEta$, evaluated at steps 5k, 10k, 15k, 20k, 30k, 60k, 120k and end of training; \emph{per-block read-outs} (\cref{fig:depth}c) score [max, mean] block features on 16k/4k validation jets with ridge and 20-neighbour cosine kNN; and \emph{same-class nearest jet} measures the fraction of 21k jets (grouped into 210-jet batches) whose cosine nearest neighbour in unit-normalised mean last embeddings shares the same class (chance $0.10$).

\begin{table}[t]
\caption{\textbf{From \hjP{} to \hjS{}, each particle's embedding describes more of its jet, and jets of the same class become nearest neighbours.} Step~5 is listed by its three stages (\cref{fig:ladder}). Diagnostics of the frozen encoder at the end of training on $10^4$ validation jets (\cref{app:grounding} uses $2\times10^4$, so equal quantities can differ by $0.02$); \hjP{} and step 1 are shown in \cref{fig:queries}. 1-p.\ cls: one-particle ten-class accuracy for the three hardest particles (chance $0.10$; next 7 and rest follow the same trend from $0.47/0.41$ in \hjP{} to $0.72/0.66$ in \hjS{}). Near.: same-class nearest jet among 210 jets (chance $0.10$). Hard-particle properties: linear read-outs from the last embedding of the three hardest particles ($R^2$ for $\dEta$ and $\log\pt$; balanced accuracy for displacement; accuracy for charge; macro recall for type; recall for leptons).}
\label{tab:diag-ladder-app}
\footnotesize
\setlength{\tabcolsep}{2.2pt}
\begin{ruledtabular}
\begin{tabular}{lcccccccc}
& 1-p. & & \multicolumn{6}{c}{Hard-particle properties} \\
\cline{4-9}
Step & cls & Near. & $\dEta$ & $\log\pt$ & disp. & chg. & type & lep. \\
\colrule
Inputs & 0.22 & & & & & & & \\
0 & 0.49 & 0.17 & 0.90 & 0.81 & 0.71 & 0.65 & 0.56 & 0.14 \\
1 & 0.63 & 0.33 & 0.81 & 0.89 & 0.94 & 0.97 & 0.85 & 0.66 \\
2 & 0.63 & 0.33 & 0.87 & 0.91 & 0.95 & 0.70 & 0.83 & 0.65 \\
3 & 0.67 & 0.40 & 0.74 & 0.89 & 0.95 & 0.99 & 0.92 & 0.83 \\
4 & 0.70 & 0.43 & 0.86 & 0.93 & 0.93 & 0.74 & 0.73 & 0.64 \\
5, 4 blocks & 0.71 & 0.55 & 0.51 & 0.86 & 0.90 & 0.95 & 0.71 & 0.58 \\
5, width 96 & 0.71 & 0.56 & 0.71 & 0.83 & 0.92 & 0.95 & 0.72 & 0.52 \\
5, every block (S) & 0.73 & 0.60 & 0.69 & 0.75 & 0.95 & 0.92 & 0.72 & 0.62 \\
\end{tabular}
\end{ruledtabular}
\end{table}

\Cref{tab:diag-ladder-app} lists these diagnostics across every step of \cref{sec:building}. Extending targets from four blocks to every block (the last stage of step 5) raises the one-particle class accuracy of the three hardest particles from $0.71$ to $0.73$ and the same-class nearest-jet fraction from $0.56$ to $0.60$.

\subsection{Predictor depth}
\label{app:depth}

\paragraph{The preliminary configuration.} Before the five design changes of \cref{sec:building}, we trained several ablations on an earlier \emph{preliminary configuration} sharing the encoder, 17 inputs, training budget, teacher momentum and per-jet loss of all steps with a 22-block, width-48 predictor. It differs from step 2 in four ways: particles are ordered by $k_\mathrm{T}$ distance $\min(p_{\mathrm{T},i},p_{\mathrm{T},j})\,\dR_{ij}$ rather than $\dR_{ij}$ (\cref{app:masking-strategies}); the four hidden windows each contain $7.5$ to $17.5\%$ of particles and the visible window $50$ to $100\%$ of the rest; the encoder has no pairwise attention bias; and queries use the global $\pt$ rank among all particles. This configuration reaches $75.52\%$ on the linear probe, rising to $75.98\%$ with the hidden-only rank query of \cref{sec:queries} (used in \cref{app:twobytwo}).

In both controlled depth pairs, a deeper predictor strengthens global jet representations. In \cref{sec:building}, moving from step 1 ($6\times64$ predictor) to step 2 ($22\times48$, identical masking and queries) raises the linear probe from $74.60\%$ to $75.84\%$ ($+1.2$ points), the 1M-label kNN read-out from $65.45\%$ to $65.94\%$ (20k-jet kNN $58.5\%$ to $58.7\%$), and one-particle class accuracy from $0.626/0.628/0.554$ to $0.634/0.633/0.564$ across the three hardest, next seven, and remaining particles. On the preliminary configuration (15--20\% hidden windows, 85--100\% visible window, teacher momentum from $0.9995$), changing only predictor depth from $3\times64$ to $12\times64$ raises the linear probe from $71.87\%$ to $74.49\%$ ($+2.6$ points), 20k-jet kNN from $52.6\%$ to $56.6\%$, and one-particle class accuracy from $0.590/0.584/0.549$ to $0.642/0.636/0.554$. Intuitively, a three-block predictor cannot infer hidden particles from a global jet summary, pushing the encoder toward local features instead.

\subsection{C/A subtree masking and statistics}
\label{app:masking-strategies}
\label{app:masking-stats}
\label{app:masking-improvement}

\paragraph{Samplers.} Both masking schemes arrange particles on a greedy nearest-neighbour chain starting from $\arg\min_i(\dEta_i+\dPhi_i)$, using angular distance $\dR_{ij}$ up to step 2 (which keeps hard particles together) and $k_\mathrm{T}$ distance $\min(p_{\mathrm{T},i},p_{\mathrm{T},j})\,\dR_{ij}$ from step 3 on (where hard and soft particles alternate). \emph{Chain masking} (up to step 2) hides four possibly overlapping contiguous chain windows of equal length drawn from 15--20\% of the particles (7.5--17.5\% in the preliminary configuration) and selects one contiguous window of 40--75\% (50--100\% preliminary) of the remaining particles as visible context. \emph{C/A subtree masking} (steps 3 to 5) clusters each jet once with Cambridge/Aachen ($R=0.8$) in FastJet \citep{dokshitzer1997ca,wobisch1998ca,cacciari2012fastjet} using massless $(\dEta,\dPhi,\pt)$ four-momenta, so every internal node defines a contiguous subtree in depth-first order, and identifies the two leading prongs as the two hardest C/A ($R=0.2$) subjets. At each step, a target hidden fraction $b\sim U(0.30,0.50)$ ($B=\max(1,bN)$) is drawn once per batch; visiting internal subtrees in random order, a subtree $E_r$ is accepted as a hidden region if it is disjoint from already hidden particles, carries at most $40\%$ of the jet's $\pt$ and at most $60\%$ of the $\pt$ of either leading prong, and keeps total hidden particles $\le 1.3B$, stopping once $|\Hid|\ge B$ or $M=8$ regions are chosen (falling back to the smallest subtree with $z_r\le 0.4$ if none passes). The visible context $\Ctx$ is a contiguous $k_\mathrm{T}$-chain window containing $v\sim U(0.5,1.0)$ of the unhidden particles.

\paragraph{Masking statistics and controlled gain.} Applied to the same 20k validation jets (in 210-jet batches), C/A subtree masking (steps 3 to 5) hides $43\%$ of particles and $39\%$ of jet $\pt$ across $5.5$ regions on average while keeping $71\%$ of unhidden particles visible, compared with $49\%$ of particles, $51\%$ of $\pt$, $4.0$ regions and $53\%$ visible for step-2 $\dR$-chain masking (and $37\%$, $37\%$, $4.0$ regions and $71\%$ visible for the preliminary $k_\mathrm{T}$ chain). Crucially, C/A subtree masking hides over half the jet's $\pt$ in $26.7\%$ of jets (against $53.9\%$ in step 2; $24.6\%$ preliminary), all five hardest particles in $2.0\%$ ($9.0\%$; $1.5\%$), at least $80\%$ of a leading $R=0.2$ subjet in $10.0\%$ ($46.0\%$; $17.4\%$), and at least $90\%$ of a soft-drop prong in $10.3\%$ ($27.4\%$; $10.4\%$). Because step 3 also switches the visible context to the wider $k_\mathrm{T}$-chain window, a control run keeps step 2's $\dR$ chain and 40--75\% visible window while changing only the hidden mask to C/A subtrees: it reaches $76.52\%$ linear probe and $69.33\%$ kNN (between step 2's $75.84\%/65.94\%$ and step 3's $77.29\%/71.23\%$), attributing $+0.7$ of $+1.5$ linear points and $+3.4$ of $+5.3$ kNN points to C/A subtree masking alone. On the preliminary configuration, replacing $k_\mathrm{T}$-chain hidden windows with C/A subtrees alone raises the linear probe from $75.52\%$ to $76.83\%$ ($+1.3$ points).

\subsection{Effect of the codebook grounding loss}
\label{app:grounding}

\noindent To measure how the codebook grounding loss affects predictions and single-particle features (\cref{sec:grounding}), we compare two matched 128-dimensional pairs differing only in $\mathcal{L}_{\mathrm{code}}$: steps 3 and 4, and \ours{} without and with the codebook loss. On $10^4$ validation jets, we compute the ratio of each model's predictor loss to a neighbour-average baseline that knows each hidden particle's position and averages the teacher's last-block embeddings of its three nearest visible neighbours in $(\dEta,\dPhi)$ (ratio $1$ means no better than local interpolation). On $2\times10^4$ validation jets (80\%/20\% split), linear read-outs from the last-block embedding of the three hardest particles score own $\log\pt$ ($R^2$), ten-class jet accuracy, jet log mass ($R^2$, all particles) and three-class charge accuracy, alongside the same-class nearest-jet fraction among 210 jets.

Adding $\mathcal{L}_{\mathrm{code}}$ improves every geometric and kinematic metric in both pairs while reducing charge decodability (since the codebook omits charge). From step 3 to step 4, the linear probe rises from $77.3\%$ to $78.6\%$, predictor-to-baseline loss drops from $0.69$ to $0.59$, own $\log\pt$ $R^2$ rises from $0.88$ to $0.93$, one-particle jet class rises from $0.67$ to $0.70$, one-particle jet mass $R^2$ rises from $0.92$ to $0.94$, and same-class nearest jet rises from $0.40$ to $0.45$, while charge accuracy drops from $0.98$ to $0.73$. In the final \ours{} architecture (without to with $\mathcal{L}_{\mathrm{code}}$), the linear probe rises from $79.8\%$ to $80.2\%$, predictor-to-baseline loss drops from $0.82$ to $0.72$, own $\log\pt$ $R^2$ rises from $0.67$ to $0.75$, one-particle jet class rises from $0.71$ to $0.73$, jet mass $R^2$ rises from $0.89$ to $0.90$, and same-class nearest jet rises from $0.59$ to $0.61$, while charge shifts from $0.98$ to $0.92$. Linear-probe recall improves most on boosted hadronic decays: \Wqq{} ($+6.6$ and $+2.9$ points in the two pairs), \Hfq{} ($+3.9$ and $+1.6$) and \Hcc{} ($+3.5$ and $+1.1$).

\subsection{Context self-distillation and multi-depth targets}
\label{app:twobytwo}

\noindent The four runs of \cref{sec:everydepth} use the preliminary configuration of \cref{app:depth} with the rank query (no pairwise bias, no C/A subtree masking, no codebook loss), varying only context self-distillation (weight $0.5$, particle weight $1/\sqrt{n_i}$ of \cref{eq:dense}) and four-block multi-depth supervision (blocks 2, 4, 6 and 8, with matched encoder input fusion). \Cref{tab:twobytwo-app} shows that either term alone shifts the linear probe by only $+0.16$ and $+0.20$ points, whereas both together gain $+2.41$ points and achieve the highest kNN ($65.8\%$) and one-particle class accuracy ($0.702$); context self-distillation alone instead lowers kNN by $3.2$ points ($63.1\%$ to $59.9\%$).

\begin{table}[t]
\caption{\textbf{Context self-distillation and multi-depth targets raise the linear probe only together.} Preliminary configuration with the rank query (\cref{app:depth}), a simpler model than the steps. Linear: linear probe (\%). kNN: accuracy (\%) of a vote among the 20 nearest of 16k labelled validation jets, on 4k other validation jets. One part.: one-particle class accuracy of the three hardest particles. Sign and IP: the teacher's last block, read out at the end of training (charge sign of charged particles, balanced accuracy with chance 0.5; mean $R^2$ of a linear read-out of the impact parameters and their uncertainties). Two identical runs of a preliminary configuration differed by $0.28$ points in the linear probe.}
\label{tab:twobytwo-app}
\begin{ruledtabular}
\begin{tabular}{lccccc}
 & Linear & kNN & One part. & Sign & IP \\
\colrule
Neither & 75.98 & 63.1 & 0.646 & 0.54 & 0.25 \\
Context self-distillation & 76.14 & 59.9 & 0.665 & 1.00 & 0.70 \\
Multi-depth targets & 76.18 & 64.5 & 0.659 & 0.54 & 0.19 \\
Both & \textbf{78.39} & \textbf{65.8} & \textbf{0.702} & 1.00 & 0.45 \\
\end{tabular}
\end{ruledtabular}
\end{table}

Auditing every teacher block (1 to 8 on 20k validation jets) reveals the mechanism. With neither term, charge-sign balanced accuracy decays from $0.73$ at block 1 to $0.54$ at block 8 and impact-parameter mean $R^2$ drops from $0.74$ to $0.25$; multi-depth supervision alone behaves identically ($0.71$ to $0.54$ for charge sign; $0.79$ to $0.19$ for impact parameters), because self-defined targets receive no anchor for unpredicted properties. Context self-distillation alone keeps charge sign at $1.00$ across all eight blocks and pins impact-parameter $R^2$ high all the way to the output ($0.84$ at block 1 to $0.70$ at block 8), restricting global abstraction and lowering kNN. Combining both terms keeps charge sign at $1.00$ across every block, raises block-1 impact-parameter $R^2$ to the highest value of all four runs ($0.88$), and allows deeper blocks to shed local track coordinates smoothly ($0.66$ at block 4 down to $0.45$ at block 8), establishing the shallow-to-deep division of labour of \cref{sec:everydepth}.

\section{Published baselines and particle-mass conventions}
\label{app:baselines-masses}

\subsection{Published baselines}
\label{app:baselines}

\noindent Every published result in \cref{sec:benchmarks} is taken directly from the latest arXiv version of the original paper (or the journal version of \citet{leigh2024mpmv2}, Tabs.~4 and 9, where per-budget MPMv2 accuracies appear). Five pipeline details affect cross-paper comparisons. First, \emph{particle masses and seeds}: ParT, MIParT-L, LLoCa, L-GATr, JetParticle-JEPA and LeJEPA read generated particle masses through four-vectors or energies, whereas MPMv2 and OmniX do not, so \cref{tab:jetclass} groups models accordingly; five-seed retrainings of ParT, MIParT-L and L-GATr agree with single published runs within $0.1$ points of accuracy \citep{favaro2025lloca}. Second, \emph{MPMv2 read-outs}: MPMv2's frozen score uses a two-block class-attention head on up to $10^8$ jets ($83.97\%$; $83.95\%$ at $10^7$), matching our attentive probe; its weak-supervision metric fixes $\varepsilon_B=1\%$ (capped at 10) rather than maximal significance improvement, and among self-supervised JetClass papers only MPMv2 tabulates $10^3$--$10^6$ labels (others \citep{golling2024mpm,hermansen2026lorentzssl,birk2025omnijetntp,zhao2024largescale} show curves only in figures). Third, \emph{quark/gluon PID}: \cref{tab:qg} restricts to the experimentally realistic (``exp'') five-type mapping, since full $\pi/K/p$ species identification raises ParT from $84.0\%/0.912$ to $84.9\%/0.920$ \citep{qu2022part}; PET~v2-s, OmniLearn and OmniLearned-m are included because they benchmark against ParT's exp numbers with a five-class PID embedding, though none states its mapping explicitly, and PFN-Ex trains on 1.0M rather than 1.6M jets. Fourth, \emph{top tagging}: published from-scratch taggers span $\mathrm{Rej}_{30}=888$ to $2264$ (PFN $888$, PET $1318$, ParticleNet $1615$, MIParT $2010$, LLoCa $2150$), whereas all published values above $2400$ use label pretraining (up to $3486$); among other self-supervised models, \citet{objectives2026} (Tab.~16) report an MPM transformer reaching $\mathrm{Rej}_{30}=2399$ at $10^6$ jets ($12$ at 1k, $24$ at 10k), while J-JEPA filters to $>10$-subjet jets ($785{,}767$ of 1.2M) and is not comparable \citep{jjepa2024}. Fifth, \emph{LHC Olympics}: at the benchmark 1000-event injection ($772$ in the signal region), published four-observable classifiers reach $14$--$15$ \citep{hallin2022cathode,finke2024trees} and extended or particle-cloud classifiers reach $40$--$50$ \citep{finke2024trees,buhmann2024fullphase}; because architectures and ensemble sizes differ (our 10-tree ensemble on 56 observables gives $34.1$ vs.\ $\approx 40$ for 50 trees), all models in \cref{fig:anomaly}b, c and \cref{tab:lhco-app} are evaluated in one pipeline (\cref{app:anomaly-lhco}).

\subsection{Particle masses}
\label{app:masses}

\noindent JetClass stores generated four-momenta, so charged hadrons carry true pion, kaon or proton masses while photons and neutral hadrons are massless. Although the particle-type flags do not separate $\pi/K/p$, the particle energies and pairwise invariant masses (especially self-pairs) do, whereas general-purpose LHC particle-flow reconstruction does not identify charged-hadron species \citep{cms2017pf}. Pretraining \hjS{} with particle masses raises the 5M validation linear probe slightly from $80.21\%$ to $80.44\%$ and kNN from $75.57\%$ to $75.76\%$.

\paragraph{ParT in our pipeline.} Trained from scratch in our pipeline using its published recipe (Lookahead with RAdam, learning rate $10^{-3}$ flat for $70\%$ of 976k steps then exponential decay to $1\%$, batch 512, 128 particles), ParT reaches $84.99\%$ on the 20M test jets without particle masses and $85.90\%$ when particle masses enter through $E=\sqrt{(\pt\cosh\eta)^2+m^2}$ and the diagonal pairwise-mass bias $\ln(4m_i^2)$ (within $0.2$ points of the published $86.1\%$). Evaluating the released ParT weights on 200k test jets confirms that removing particle masses accounts for the gap ($86.00\%$ with masses against $84.33\%$ without). Fine-tuned with masses in the same pipeline, \hjS{} reaches $86.17\%$ when pretrained with masses and $86.16\%$ when pretrained without them.

\paragraph{Pion-mass test.} Evaluating mass-trained taggers on the first 5M test jets after setting every charged hadron to the pion mass ($0.13957$\,GeV, keeping lepton masses and recomputing energies) removes nearly the entire mass gain (\cref{tab:masses-app}): \hjS{} drops from $86.17\%$ to $84.72\%$ (removing $1.45$ of the $1.84$ points lost when zeroing all masses) and ParT drops from $85.90\%$ to $84.55\%$ ($1.35$ of $1.46$ points), both below the same architectures trained without masses ($85.30\%$ and $84.98\%$ on these jets). \hjS{} pretrained without masses behaves identically ($86.15\%$, $84.72\%$, $84.34\%$). Losses concentrate in classes separated by kaons and baryons: \Hgg{} ($-6.1$ to $-6.2$ points), \Zqq{} ($-4.0$ to $-4.5$), \Hcc{} and QCD, while \Wqq{} and \Hfq{} shift by $+1$ point or less.

\begin{table}[tbp]
\caption{\textbf{With the pion mass for every charged hadron, the taggers lose most of what the masses add.} Taggers fine-tuned on all JetClass labels with the true masses, evaluated on the first 5M test jets. True: accuracy and recall per class (\%) with the true masses. Pion, none: change in points when every charged hadron gets the pion mass, and when all masses are zero. \hjS{}: pretrained and fine-tuned with masses. ParT: trained from scratch in our pipeline.}
\label{tab:masses-app}
\begin{ruledtabular}
\begin{tabular}{lcccccc}
& \multicolumn{3}{c}{\hjS} & \multicolumn{3}{c}{ParT} \\
\cline{2-4}\cline{5-7}
& True & Pion & None & True & Pion & None \\
\colrule
Accuracy & 86.17 & $-1.45$ & $-1.84$ & 85.90 & $-1.35$ & $-1.46$ \\
\colrule
QCD & 77.8 & $-1.5$ & $-2.3$ & 78.1 & $-1.6$ & $-1.5$ \\
\Hbb & 92.9 & $-0.7$ & $-1.7$ & 92.2 & $-0.3$ & $-0.2$ \\
\Hcc & 84.9 & $-2.3$ & $-1.4$ & 82.7 & $-2.6$ & $-3.3$ \\
\Hgg & 80.0 & $-6.1$ & $-10.0$ & 81.2 & $-6.2$ & $-4.6$ \\
\Hfq & 84.7 & $+0.6$ & $+2.3$ & 84.3 & $+1.1$ & $+0.4$ \\
\Hlnu & 98.0 & $-0.1$ & $+0.0$ & 97.9 & $-0.2$ & $-0.3$ \\
\Tbqq & 95.7 & $-0.5$ & $-0.7$ & 95.3 & $-0.4$ & $-0.3$ \\
\Tbl & 98.7 & $-0.4$ & $-0.8$ & 98.7 & $-0.4$ & $-0.4$ \\
\Wqq & 80.0 & $+1.0$ & $+1.3$ & 79.3 & $+1.2$ & $-0.6$ \\
\Zqq & 69.0 & $-4.5$ & $-5.1$ & 69.2 & $-4.0$ & $-3.8$ \\
\end{tabular}
\end{ruledtabular}
\end{table}

\section{Downstream benchmarks, robustness, and accuracy saturation}
\label{app:downstream}

\subsection{Few-label benchmarks and transfer details}
\label{app:labels}

\paragraph{JetClass few-label summary and small-budget heads.} Behind \cref{fig:labels} (500k test jets, three-seed mean up to 10k labels, max seed standard deviation $5.6$ points), linear probes on frozen \ours{} encoders span $72.3\%$ (\hjS) to $75.9\%$ (\hjD) at 1k labels, $76.7\%$ to $78.1\%$ at 10k, $78.7\%$ to $79.2\%$ at 100k, and $80.1\%$ to $81.9\%$ at 1M (versus $67.9\%/70.1\%$ to $78.6\%/79.9\%$ for MPM-S/MPM-W and $38.2\%$ to $58.7\%$ for random weights). Fine-tuning spans $72.7\%$ (\hjS), $73.8\%$ (\hjSd), $69.8\%$ (\hjW) and $76.2\%$ (\hjD) at 1k, $76.3\%$ to $78.0\%$ at 10k, $81.8\%$ to $82.4\%$ at 100k, and $83.3\%$ to $84.1\%$ at 1M (versus $48.6\%$, $71.8\%$, $78.7\%$, $81.4\%$ from scratch, and published MPMv2 $k$-means/CNF at $47.7\%/63.5\%$ [1k], $76.1\%/79.1\%$ [10k], $82.6\%/82.3\%$ [100k], $83.7\%/83.4\%$ [1M], with frozen class-attention heads at $43.8\%/68.1\%$, $76.1\%/79.1\%$, $81.5\%/81.8\%$, $83.3\%/83.4\%$). At 1k labels, fine-tuned \hjW{} ($69.8\%$) trails its own linear probe ($74.4\%$) because its 512-wide ParT head ($\approx 6$M parameters) already drops to $70.2\%$ as an attentive probe, whereas at 128 dimensions the smaller head beats the linear probe by $1.5$ to $1.9$ points ($74.2\%/74.9\%$ for \hjS/\hjSd). At 10k labels the attentive probe leads frozen \hjS{} ($77.5\%$), and at 1M labels fine-tuning beats the attentive probe by $0.8$ to $1.2$ points for every \ours{} encoder.

\paragraph{Top tagging across budgets and width-matched scratch control.} \Cref{tab:top-labels-app} lists Delphes top-tagging $\mathrm{Rej}_{30}$ across label budgets, and \cref{tab:atlas-top-app} lists full-simulation ATLAS top-tagging results and systematic components. Training the wider \hjW{} architecture from scratch on all 1.2M Delphes top jets (single run) reaches $93.5\%$ accuracy, $0.9834$ AUC, $\mathrm{Rej}_{50}=271$ and $\mathrm{Rej}_{30}=1147$, below From scratch (S) ($334$ and $1368$), indicating under-training without pretraining.

\begin{table}[t]
\caption{\textbf{Top tagging across label budgets} (kinematics-only encoders; QCD rejection Rej$_{30}$ at $30\%$ top efficiency on the 404k test jets; mean over three seeds at 1k and 10k labels, single run at 100k and 1.2M linear; full 1.2M fine-tuned values are in \cref{tab:top}). No pretraining (S): linear probe on the randomly initialised encoder, and the architecture of \hjS{} trained from scratch. Reference: a transformer pretrained with JetClass labels and fine-tuned on 1k jets reaches $662$, whereas MPM pretraining reaches $12$ \citep{objectives2026}.}
\label{tab:top-labels-app}
\footnotesize
\setlength{\tabcolsep}{2.5pt}
\begin{ruledtabular}
\begin{tabular}{lccccccc}
& \multicolumn{4}{c}{Linear probe} & \multicolumn{3}{c}{Fine-tuned} \\
\cline{2-5}\cline{6-8}
Model & 1k & 10k & 100k & 1.2M & 1k & 10k & 100k \\
\colrule
\multicolumn{8}{l}{\emph{\textbf{Ours}}} \\
\colrule
\hjS & 340 & 616 & 777 & 845 & 450 & 549 & 1041 \\
\hjSd & 481 & 844 & 1057 & 1103 & 487 & 764 & 1097 \\
\hjW & 733 & 1074 & 1080 & 1507 & 422 & 836 & 1239 \\
\hjD & 857 & 1140 & 1209 & 1463 & 289 & 628 & 1355 \\
\colrule
\multicolumn{8}{l}{\emph{Other self-supervised and reference}} \\
\colrule
MPM-S & 308 & 570 & 795 & 834 & 71 & 406 & 841 \\
No pretraining (S) & 25 & 43 & 114 & 190 & 30 & 436 & 834 \\
\end{tabular}
\end{ruledtabular}
\end{table}

\begin{table*}[tbp]
\caption{\textbf{Full-simulation ATLAS top tagging and official systematic uncertainties} \citep{atlas2024top}. All five models in our pipeline take up to 128 unified flow object constituents (truncated from 200) and train with the ATLAS $\pt$-reweighting weights on the same fixed schedule (15 passes at 100k jets, 5 passes at 1M and 9M jets). Rej$_{50}$ is the inclusive QCD rejection at the re-derived $50\%$ top-efficiency working point on the 10.3M unweighted nominal test jets; relative uncertainties (\%) follow the official ATLAS combination of cluster, track, modelling ($t\bar{t}$ Herwig against Pythia, dipole against angular parton shower, cluster against string hadronisation) and Pythia shower-scale (ISR/FSR) variations in quadrature. Values are three-seed means ($\pm$ standard deviation over seeds for Rej$_{50}$ and Total). Detector-variation samples hold 3M jets each; repeating the detector comparisons on paired nominal twins shifts the total uncertainty by at most $0.8\%$ (giving $43.8\%$ for 9M \hjD{} against $45.1$ to $45.8\%$ for the from-scratch transformers). Published ATLAS references are trained in the ATLAS pipeline on about 9M jets \citep{atlas2024top}.}
\label{tab:atlas-top-app}
\small
\begin{ruledtabular}
\begin{tabular}{llcccccc}
Model & Train jets & Rej$_{50}$ & Cluster (\%) & Track (\%) & Modelling (\%) & Scale (\%) & Total (\%) \\
\colrule
\multicolumn{8}{l}{\emph{\textbf{Ours} (kinematics-only distilled, fine-tuned)}} \\
\colrule
\multirow{3}{*}{\hjD} & 100k & $98.1 \pm 4.8$ & 11.7 & 5.8 & 35.5 & 21.9 & $43.7 \pm 0.6$ \\
 & 1M & $151.0 \pm 2.6$ & 14.7 & 6.7 & 34.8 & 22.1 & $44.3 \pm 1.1$ \\
 & 9M & $\mathbf{201.9 \pm 3.5}$ & 16.9 & 7.3 & 33.8 & 21.6 & $44.2 \pm 0.2$ \\
\cline{1-8}
\multirow{3}{*}{\hjS} & 100k & $110.7 \pm 1.5$ & 10.5 & 7.2 & 33.4 & 20.0 & $41.0 \pm 2.7$ \\
 & 1M & $143.5 \pm 3.9$ & 15.7 & 7.2 & 35.5 & 22.6 & $45.5 \pm 0.5$ \\
 & 9M & $187.9 \pm 1.9$ & 17.1 & 8.2 & 34.3 & 22.7 & $45.3 \pm 1.0$ \\
\colrule
\multicolumn{8}{l}{\emph{Trained from scratch (our pipeline)}} \\
\colrule
\multirow{3}{*}{From scratch (D)} & 100k & $73.3 \pm 3.3$ & 12.6 & 5.5 & 27.3 & 17.3 & $35.4 \pm 2.4$ \\
 & 1M & $113.6 \pm 3.0$ & 13.8 & 5.5 & 33.3 & 20.0 & $41.6 \pm 0.5$ \\
 & 9M & $174.9 \pm 1.1$ & 17.8 & 6.8 & 35.0 & 21.5 & $45.3 \pm 0.5$ \\
\cline{1-8}
\multirow{3}{*}{From scratch (S)} & 100k & $95.9 \pm 3.8$ & 12.8 & 5.4 & 32.5 & 19.9 & $40.6 \pm 1.2$ \\
 & 1M & $124.4 \pm 3.5$ & 15.2 & 6.0 & 35.7 & 21.0 & $44.6 \pm 1.0$ \\
 & 9M & $174.1 \pm 1.6$ & 16.8 & 7.1 & 35.4 & 22.1 & $45.6 \pm 0.9$ \\
\cline{1-8}
\multirow{3}{*}{ParT} & 100k & $94.6 \pm 2.1$ & 10.9 & 6.0 & 30.1 & 19.2 & $37.9 \pm 1.3$ \\
 & 1M & $126.6 \pm 4.0$ & 16.7 & 5.2 & 35.5 & 20.5 & $44.6 \pm 0.2$ \\
 & 9M & $172.1 \pm 4.1$ & 18.4 & 6.0 & 36.4 & 21.3 & $46.5 \pm 1.3$ \\
\colrule
\multicolumn{8}{l}{\emph{Published ATLAS references} \citep{atlas2024top}} \\
\colrule
ParticleNet & $\approx 9$M & 155.8 & -- & -- & -- & -- & 42.0 \\
PFN & $\approx 9$M & 85.3 & -- & -- & -- & -- & 36.4 \\
DNN & $\approx 9$M & 73.0 & -- & -- & -- & -- & 32.0 \\
hlDNN & $\approx 9$M & 48.2 & -- & -- & -- & -- & 31.3 \\
EFN & $\approx 9$M & 23.8 & -- & -- & -- & -- & 26.2 \\
ResNet50 & $\approx 9$M & 18.4 & -- & -- & -- & -- & 37.7 \\
\end{tabular}
\end{ruledtabular}
\end{table*}

\paragraph{Quark/gluon frozen rejection, scratch baseline, and calibration.} On Pythia quark/gluon jets, a linear probe on frozen features reaches gluon rejection Rej$_{50} = 33.4$ for \hjS{} against $28.9$ for MPM-S ($+15\%$), and $34.5$ for \hjW{} against $31.7$ for MPM-W ($+9\%$, single runs). Fine-tuning the \hjW{} architecture from scratch on all 1.6M Pythia jets reaches $83.7\%$ accuracy, $0.909$ AUC and $38.8$ Rej$_{50}$ (single run), so pretraining raises gluon rejection by $8\%$ for \hjW{} ($41.9$ against $38.8$), compared with $3.5\%$ for \hjS{} ($41.4$ against $40.0$). Across all fine-tuned taggers (\hjS{}, \hjSd{}, \hjW{}, \hjD{}, MPM-S, and From scratch (S)), calibration on Pythia is close (expected error, mean $1-\max_c p_c$, of $0.149$ to $0.159$ against $0.158$ to $0.162$ observed), whereas evaluated without retraining on Herwig every tagger is similarly over-confident ($0.187$ to $0.194$ expected against $0.284$ to $0.287$ observed).

\begin{figure*}[t]
\centering
\includegraphics[width=\linewidth]{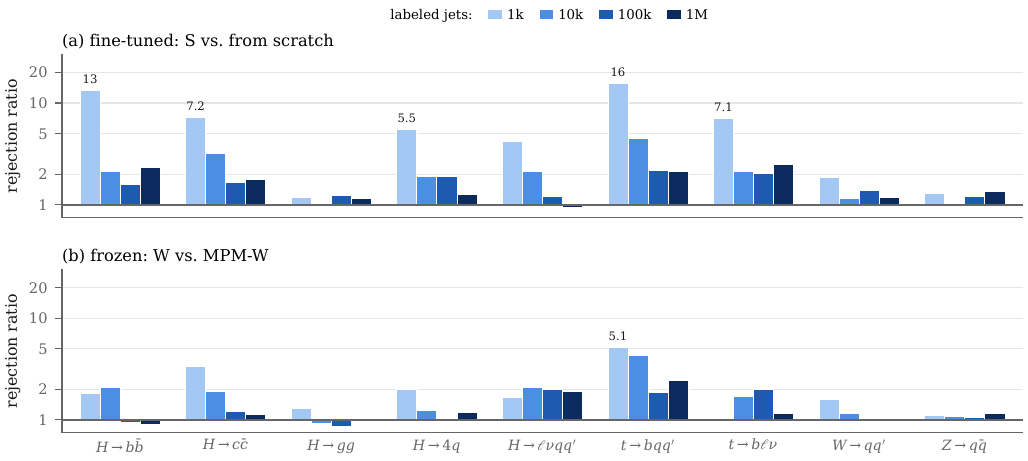}
\caption{\textbf{Pretraining helps most for $b$ and $c$ flavour and for top-quark decays.} Ratio of the QCD rejections of two models at fixed signal efficiency, per signal class and number of labelled jets. The working points are ParT's; up to 10k labels, the geometric mean over three seeds. Above one, the first model rejects more QCD jets; bars from light to dark within a group: 1k, 10k, 100k, and 1M labelled jets. (a) \hjS{} fine-tuned, against the same architecture trained from scratch. (b) Frozen \hjW{} with a linear probe, against MPM-W.}
\label{fig:classwise}
\end{figure*}

\paragraph{Per-class rejection.} Fine-tuned on 1k labels, \hjS{} rejects 13 times more QCD jets than the same architecture trained from scratch at $50\%$ \Hbb{} efficiency, 16 times more for \Tbqq{}, and 7 times more for \Hcc{} and \Tbl{} (\cref{fig:classwise}a). For \Hgg{}, \Wqq{}, and \Zqq{}, the ratio stays between 1.0 and 1.9 at every label budget. With 1M labels, the ratio is still about two for \Hbb{}, \Tbqq{}, and \Tbl{}, where the highest rejections rest on ten or fewer passing QCD test jets out of 50k. With frozen features, \hjW{} rejects more QCD jets than MPM-W for \Tbqq{} at every budget (by a factor of 1.9 to 5.1) and for \Hlnu{} (1.7 to 2.1), while its gain on \Hbb{} and \Hcc{} is concentrated at 1k and 10k labels (\cref{fig:classwise}b).

\subsection{Detector variations, rotations, and reflections}
\label{app:phys-sys}

\noindent These tests evaluate the first 20k test jets per class (200k jets) without retraining, modifying four-momenta or track parameters and recomputing all input features identically to training. \emph{Detector and radiation shifts}: global energy scale $\times 1.03$ or $\times 0.97$; neutral energy scale $\times 1.10$ (photons and neutral hadrons); random energy smearing with mean $1$ and standard deviation $0.10$ (neutral) or $0.01$ (charged); random charged-track loss of $5\%$ or $10\%$; ten soft photons added uniformly within $\dR<0.8$ ($\pt=0.5$\,GeV plus exponential mean $1$\,GeV); Gaussian impact-parameter smearing ($0.5\sigma_{d_0}, 0.5\sigma_{d_z}$); and three infrared/collinear perturbations, namely splitting the hardest neutral particle into fractions $f, 1-f$ ($f\sim U(0.3,0.7)$) separated by $10^{-3}$ in $(\eta,\phi)$, or adding one photon at distance $0.05$ from a particle of $\pt$ rank $\ge 11$ with $1.05\times$ the 15th-hardest $\pt$ (soft) or $0.99\times$ the softest $\pt$ (infrared; $\approx 3\%$ of jets without neutrals or $<16$ particles unchanged). \emph{Lorentz boosts and discrete transformations}: beam boost by $\Delta y=\pm 0.5$ (exact symmetry); jet-axis boost to $1.25\times$ or $0.8\times$ momentum at fixed mass; azimuthal reflection $\phi\to 2\phi_\mathrm{J}-\phi$ ($d_0\to-d_0$); charge conjugation C (reversing all charges; reflection with C is an exact detector symmetry); longitudinal mirror $z\to-z$ ($p_z,d_z$ reversed); and $(\dEta,\dPhi)$ rotations by $90^\circ$ (impact parameters unchanged) and $180^\circ$ ($d_0,d_z$ reversed, exact symmetry with C).

The 1M-label taggers use one seed; the 100M-label taggers are mass-free fine-tuned \hjS{} and \hjD{} (\cref{sec:bench-jetclass}), an \hjS{}-shaped encoder without pairwise bias trained from scratch for five passes on 80 particles, and mass-free ParT trained in our pipeline (\cref{app:masses}). Uncertainties come from 1000 class-stratified paired bootstrap replicas (standard deviation $0.02$ to $0.11$ points for accuracy changes; median $95\%$ half-width $\approx 3$ points for fixed-cut QCD-efficiency changes averaged over the seven hadronic signals at the $1\%$ unmodified QCD cut on $p_S/(p_S+p_{\mathrm{QCD}})$). \Cref{tab:sys-app,tab:sys-eb-app,tab:irc-app} give the accuracy shifts, fixed-cut QCD-efficiency shifts, and infrared/collinear decision flip rates. Notably, while 1M pretrained taggers drop far more than 1M scratch taggers under azimuthal reflection, C, and $90^\circ$ rotation, 100M from-scratch taggers show the same sensitivity ($-2.3$ and $-5.0$ points under reflection; $-9.2$ and $-4.5$ under $90^\circ$ rotation), whereas exact symmetries change accuracy by at most $0.3$ points across every model.

\begin{table*}[t]
\caption{\textbf{Detector variations cost all taggers similar accuracy, while reflections, C, and $90^\circ$ rotations affect 1M pretrained taggers and 100M from-scratch taggers alike.} Change of accuracy in points on 200k test jets evaluated without retraining (\cref{app:phys-sys}); first row: unmodified accuracy (\%). Bootstrap standard deviation: $0.02$ to $0.11$ points. Left: taggers trained on 1M labelled jets. Right: taggers trained on all 100M labelled jets without masses (\hjS{} and \hjD{} fine-tuned, an \hjS{}-shaped encoder from scratch, and ParT from scratch). C: charge conjugation.}
\label{tab:sys-app}
\footnotesize
\setlength{\tabcolsep}{2.5pt}
\begin{ruledtabular}
\begin{tabular}{llcccccccccccc}
& & \multicolumn{8}{c}{1M labels} & \multicolumn{4}{c}{100M labels} \\
\cline{3-10}\cline{11-14}
& & \multicolumn{4}{c}{\ours} & & & \multicolumn{2}{c}{Scratch} & \multicolumn{2}{c}{Fine-tuned} & \multicolumn{2}{c}{Scratch} \\
\cline{3-6}\cline{9-10}\cline{11-12}\cline{13-14}
& & S & S-dist. & W & D & MPM-S & MPM-W & S & W & S & D & S & ParT \\
\colrule
& Nominal accuracy (\%) & 83.12 & 83.42 & 83.77 & 84.00 & 82.77 & 83.26 & 81.26 & 81.15 & 85.26 & 85.52 & 84.91 & 84.89 \\
\cline{1-14}
\multirow{8}{*}{\shortstack[l]{Detector\\variations}} & Energy scale $+3\%$ & $-0.63$ & $-0.48$ & $-0.42$ & $-0.19$ & $-0.38$ & $-0.42$ & $-0.68$ & $-0.78$ & $-0.38$ & $-0.15$ & $-0.08$ & $-0.27$ \\
 & Energy scale $-3\%$ & $+0.03$ & $-0.08$ & $-0.14$ & $-0.26$ & $-0.21$ & $-0.07$ & $+0.04$ & $+0.07$ & $-0.21$ & $-0.32$ & $-0.36$ & $-0.28$ \\
 & Neutral energy scale $+10\%$ & $-1.60$ & $-1.30$ & $-1.16$ & $-0.79$ & $-1.02$ & $-1.15$ & $-1.45$ & $-1.53$ & $-1.22$ & $-0.78$ & $-0.70$ & $-0.96$ \\
 & Energy smearing & $-0.20$ & $-0.16$ & $-0.20$ & $-0.19$ & $-0.16$ & $-0.18$ & $-0.14$ & $-0.16$ & $-0.22$ & $-0.14$ & $-0.15$ & $-0.20$ \\
 & Track loss $5\%$ & $-2.29$ & $-2.41$ & $-2.33$ & $-2.50$ & $-2.54$ & $-2.26$ & $-2.29$ & $-2.23$ & $-2.58$ & $-2.70$ & $-2.78$ & $-2.68$ \\
 & Track loss $10\%$ & $-5.15$ & $-5.32$ & $-5.08$ & $-5.45$ & $-5.62$ & $-4.98$ & $-5.21$ & $-5.08$ & $-5.77$ & $-5.86$ & $-6.12$ & $-5.82$ \\
 & Ten soft photons & $-3.87$ & $-3.33$ & $-3.51$ & $-2.95$ & $-3.79$ & $-3.62$ & $-4.63$ & $-4.29$ & $-2.95$ & $-2.64$ & $-2.66$ & $-3.38$ \\
 & Impact-parameter smearing & $-0.23$ & $-0.27$ & $-0.30$ & $-0.23$ & $-0.24$ & $-0.26$ & $-0.30$ & $-0.32$ & $-0.24$ & $-0.21$ & $-0.24$ & $-0.21$ \\
\cline{1-14}
\multirow{3}{*}{\shortstack[l]{Infrared,\\collinear}} & Collinear split & $-0.08$ & $-0.11$ & $-0.21$ & $-0.18$ & $-0.02$ & $-0.07$ & $-0.10$ & $-0.30$ & $-0.16$ & $-0.20$ & $-0.11$ & $-0.31$ \\
 & One soft photon & $-1.02$ & $-0.92$ & $-0.86$ & $-0.67$ & $-0.76$ & $-0.91$ & $-1.01$ & $-1.12$ & $-0.85$ & $-0.70$ & $-0.55$ & $-0.80$ \\
 & One infrared photon & $-0.07$ & $-0.06$ & $-0.07$ & $-0.01$ & $-0.05$ & $-0.08$ & $-0.13$ & $-0.16$ & $-0.03$ & $-0.00$ & $-0.00$ & $-0.06$ \\
\cline{1-14}
\multirow{4}{*}{Boosts} & Beam boost, $\Delta y=+0.5$ & $-0.30$ & $-0.23$ & $-0.27$ & $-0.39$ & $-0.26$ & $-0.31$ & $-0.28$ & $-0.36$ & $-0.23$ & $-0.28$ & $-0.23$ & $-0.21$ \\
 & Beam boost, $\Delta y=-0.5$ & $-0.23$ & $-0.22$ & $-0.25$ & $-0.39$ & $-0.27$ & $-0.29$ & $-0.29$ & $-0.29$ & $-0.25$ & $-0.30$ & $-0.23$ & $-0.28$ \\
 & Axis boost, $\times1.25$ & $-0.68$ & $-0.90$ & $-1.14$ & $-1.42$ & $-0.96$ & $-1.41$ & $-0.51$ & $-0.48$ & $-1.28$ & $-1.60$ & $-1.67$ & $-1.07$ \\
 & Axis boost, $\times0.8$ & $-3.68$ & $-3.86$ & $-4.72$ & $-4.00$ & $-2.79$ & $-4.99$ & $-2.12$ & $-2.04$ & $-4.57$ & $-4.99$ & $-3.34$ & $-4.10$ \\
\cline{1-14}
\multirow{7}{*}{\shortstack[l]{Rotations,\\reflections}} & Reflection with C & $-0.24$ & $-0.26$ & $-0.22$ & $-0.25$ & $-0.11$ & $-0.20$ & $-0.06$ & $-0.15$ & $-0.29$ & $-0.22$ & $-0.18$ & $-0.25$ \\
 & Reflection & $-3.02$ & $-4.03$ & $-5.01$ & $-4.59$ & $-0.75$ & $-4.04$ & $-0.47$ & $-1.10$ & $-3.73$ & $-4.62$ & $-2.25$ & $-4.96$ \\
 & Charge conjugation C & $-3.14$ & $-4.29$ & $-5.28$ & $-4.73$ & $-0.94$ & $-4.27$ & $-0.58$ & $-1.22$ & $-3.92$ & $-4.88$ & $-2.45$ & $-5.22$ \\
 & Reflection in $\eta$ ($z\to-z$) & $-0.01$ & $+0.04$ & $+0.01$ & $+0.06$ & $-0.03$ & $+0.01$ & $+0.04$ & $+0.02$ & $+0.01$ & $-0.03$ & $-0.00$ & $+0.01$ \\
 & Rotation $180^\circ$ & $-3.00$ & $-4.03$ & $-4.97$ & $-4.57$ & $-0.78$ & $-4.06$ & $-0.49$ & $-1.14$ & $-3.69$ & $-4.61$ & $-2.25$ & $-4.96$ \\
 & Rotation $180^\circ$ with C & $-0.25$ & $-0.28$ & $-0.22$ & $-0.19$ & $-0.11$ & $-0.20$ & $-0.10$ & $-0.12$ & $-0.25$ & $-0.22$ & $-0.18$ & $-0.24$ \\
 & Rotation $90^\circ$ & $-4.93$ & $-5.48$ & $-8.78$ & $-9.41$ & $-7.74$ & $-10.85$ & $-0.25$ & $-0.25$ & $-7.44$ & $-9.44$ & $-9.18$ & $-4.54$ \\
\end{tabular}
\end{ruledtabular}
\end{table*}

\begin{table*}[t]
\caption{\textbf{Where the QCD efficiency at a fixed cut changes, it changes less for pretrained taggers.} Relative change of the QCD efficiency (\%) at the cut that keeps $1\%$ of the unmodified QCD jets, in absolute value and averaged over seven signals (\Wqq, \Zqq, \Tbqq, \Hbb, \Hcc, \Hfq, \Hgg); the quantity on which a systematic uncertainty is quoted. Same 1M-label taggers and jets as \cref{tab:sys-app}. The median half-width of the $95\%$ bootstrap interval is about three points, so values below about five are consistent with no change. The ten soft photons lower the QCD efficiency for every tagger and signal.}
\label{tab:sys-eb-app}
\begin{ruledtabular}
\begin{tabular}{llcccccccc}
& & \multicolumn{4}{c}{\ours} & & & \multicolumn{2}{c}{From scratch} \\
\cline{3-6}\cline{9-10}
& & S & S-distilled & W & D & MPM-S & MPM-W & S & W \\
\colrule
\multirow{8}{*}{\shortstack[l]{Detector\\variations}} & Energy scale $+3\%$ & 2.5 & 3.1 & 2.1 & 2.9 & 3.4 & 2.8 & 4.2 & 4.7 \\
 & Energy scale $-3\%$ & 3.2 & 3.8 & 2.3 & 2.9 & 3.1 & 1.4 & 3.9 & 3.6 \\
 & Neutral energy scale $+10\%$ & 4.6 & 5.6 & 4.6 & 4.7 & 4.6 & 4.8 & 3.4 & 7.1 \\
 & Energy smearing & 2.1 & 1.4 & 1.9 & 1.3 & 1.7 & 3.0 & 1.1 & 2.1 \\
 & Track loss $5\%$ & 4.9 & 3.6 & 5.1 & 4.9 & 6.0 & 5.6 & 5.4 & 5.5 \\
 & Track loss $10\%$ & 8.5 & 9.2 & 7.6 & 7.3 & 9.0 & 9.2 & 11.0 & 11.9 \\
 & Ten soft photons & 64.6 & 62.5 & 63.6 & 61.8 & 64.9 & 63.6 & 69.2 & 68.9 \\
 & Impact-parameter smearing & 6.1 & 7.6 & 8.0 & 8.4 & 6.2 & 6.7 & 11.2 & 13.6 \\
\cline{1-10}
\multirow{3}{*}{\shortstack[l]{Infrared and\\collinear}} & Collinear split & 2.8 & 3.4 & 6.0 & 3.5 & 4.6 & 3.9 & 3.6 & 3.4 \\
 & One soft photon & 6.9 & 7.0 & 6.6 & 6.6 & 6.4 & 8.4 & 6.7 & 7.7 \\
 & One infrared photon & 3.7 & 1.7 & 2.9 & 2.2 & 3.9 & 2.0 & 5.1 & 4.6 \\
\cline{1-10}
\multirow{4}{*}{\shortstack[l]{Boosts}} & Beam boost, $\Delta y=+0.5$ & 6.6 & 5.9 & 6.1 & 6.5 & 7.3 & 8.1 & 13.5 & 13.4 \\
 & Beam boost, $\Delta y=-0.5$ & 5.4 & 9.1 & 6.6 & 8.4 & 6.1 & 6.4 & 9.1 & 11.2 \\
 & Axis boost, $\times1.25$ & 16.9 & 20.1 & 17.3 & 18.5 & 18.9 & 17.0 & 36.1 & 35.6 \\
 & Axis boost, $\times0.8$ & 12.9 & 14.3 & 17.5 & 16.5 & 16.8 & 18.7 & 27.1 & 29.9 \\
\cline{1-10}
\multirow{7}{*}{\shortstack[l]{Rotations,\\reflections}} & Reflection with C & 2.4 & 2.4 & 2.1 & 4.6 & 1.4 & 2.3 & 1.6 & 2.8 \\
 & Reflection & 24.1 & 36.8 & 47.5 & 47.0 & 7.4 & 45.2 & 5.9 & 9.7 \\
 & Charge conjugation C & 23.7 & 37.2 & 48.0 & 46.3 & 6.7 & 44.7 & 6.5 & 11.0 \\
 & Reflection in $\eta$ ($z\to-z$) & 2.6 & 2.5 & 2.0 & 1.7 & 2.3 & 3.3 & 1.1 & 3.4 \\
 & Rotation $180^\circ$ & 24.4 & 37.4 & 47.3 & 44.9 & 8.5 & 44.4 & 5.1 & 12.0 \\
 & Rotation $180^\circ$ with C & 1.6 & 3.9 & 2.6 & 3.5 & 3.2 & 4.0 & 1.1 & 2.1 \\
 & Rotation $90^\circ$ & 28.8 & 31.8 & 41.1 & 38.1 & 33.9 & 37.9 & 3.7 & 3.5 \\
\end{tabular}
\end{ruledtabular}
\end{table*}

\begin{table*}[t]
\caption{\textbf{No tagger is infrared and collinear safe; pretraining changes slightly fewer decisions.} Share (\%) of the 200k test jets whose predicted class changes under the infrared and collinear variations of \cref{app:phys-sys}, with ten soft photons for comparison. Taggers fine-tuned on 1M labelled jets (left) and trained with all 100M labels (right).}
\label{tab:irc-app}
\begin{ruledtabular}
\begin{tabular}{lcccccccccccc}
& \multicolumn{8}{c}{1M labels} & \multicolumn{4}{c}{100M labels} \\
\cline{2-9}\cline{10-13}
& \multicolumn{4}{c}{\ours} & & & \multicolumn{2}{c}{From scratch} & \multicolumn{2}{c}{Fine-tuned} & \multicolumn{2}{c}{From scratch} \\
\cline{2-5}\cline{8-9}\cline{10-11}\cline{12-13}
& S & S-dist. & W & D & MPM-S & MPM-W & S & W & S & D & S & ParT \\
\colrule
Collinear split & 1.8 & 1.8 & 2.0 & 1.9 & 1.6 & 1.8 & 2.2 & 2.4 & 1.6 & 1.6 & 1.5 & 1.8 \\
One soft photon & 4.0 & 3.9 & 3.9 & 3.7 & 3.8 & 3.9 & 4.1 & 4.2 & 3.7 & 3.7 & 3.6 & 3.9 \\
One infrared photon & 0.9 & 0.9 & 0.9 & 0.9 & 0.9 & 0.9 & 1.2 & 1.2 & 0.8 & 0.8 & 0.7 & 0.9 \\
Ten soft photons & 11.0 & 10.2 & 10.2 & 9.7 & 11.6 & 10.6 & 13.0 & 12.6 & 9.0 & 8.7 & 9.1 & 9.8 \\
\end{tabular}
\end{ruledtabular}
\end{table*}

\subsection{Momentum extrapolation}
\label{app:phys-pt}

\noindent Each encoder is fine-tuned on 100k labelled jets drawn either from all momenta or only from $\pt<700$\,GeV (validation restricted identically) and evaluated on the same 500k test jets ($40{,}377$ with $800\le\pt<1000$\,GeV; one seed). \Cref{tab:pt-app} shows that from-scratch taggers lose $3.4$ to $3.6$ points at $800$--$1000$\,GeV, whereas fine-tuned \ours{} taggers lose only $0.3$ to $0.5$ points.

\begin{table}[t]
\caption{\textbf{Pretrained taggers extrapolate in momentum far better than taggers trained from scratch.} Fine-tuning and linear probe with 100k labelled jets from all momenta or only from $\pt<700$\,GeV; one seed. All: test accuracy (\%) at $800\le\pt<1000$\,GeV after training on all momenta. Cut: the same after training below 700\,GeV. $\Delta$: change (points) caused by the restriction, at 700--800 and 800--1000\,GeV.}
\label{tab:pt-app}
\footnotesize
\setlength{\tabcolsep}{2.5pt}
\begin{ruledtabular}
\begin{tabular}{lcccccc}
& \multicolumn{4}{c}{Fine-tuned} & \multicolumn{2}{c}{Linear} \\
\cline{2-5}\cline{6-7}
& All & Cut & $\Delta$ & $\Delta$ & $\Delta$ & $\Delta$ \\
Model & \multicolumn{2}{c}{0.8--1\,TeV} & 0.7--0.8 & 0.8--1 & 0.7--0.8 & 0.8--1 \\
\colrule
\multicolumn{7}{l}{\emph{\textbf{Ours}}} \\
\colrule
\hjS & 81.2 & 80.8 & $-0.22$ & $-0.42$ & $-0.11$ & $-0.40$ \\
\hjSd & 81.5 & 81.0 & $-0.03$ & $-0.47$ & $-0.01$ & $-0.24$ \\
\hjW & 81.9 & 81.5 & $-0.27$ & $-0.33$ & $-0.62$ & $-0.21$ \\
\hjD & 81.4 & 81.1 & $+0.07$ & $-0.30$ & $-1.27$ & $-1.39$ \\
\colrule
\multicolumn{7}{l}{\emph{Other self-supervised and from scratch}} \\
\colrule
MPM-S & 80.5 & 79.6 & $-0.03$ & $-0.85$ & $-0.12$ & $-0.88$ \\
MPM-W & 80.8 & 80.3 & $-0.46$ & $-0.48$ & $+0.31$ & $-0.41$ \\
Scratch (S) & 77.7 & 74.0 & $-0.66$ & $-3.64$ & & \\
Scratch (W) & 76.3 & 72.9 & $-0.23$ & $-3.37$ & & \\
\end{tabular}
\end{ruledtabular}
\end{table}

\subsection{Mass sculpting}
\label{app:phys-sculpt}

\noindent For \Wqq, \Zqq, \Tbqq{} and \Hbb, each tagger separates signal from QCD via $p_S/(p_S+p_{\mathrm{QCD}})$ on the 500k test jets (50k QCD) at a $1\%$ QCD efficiency cut (500 jets), reporting signal efficiency $\varepsilon_S$, inverse Jensen--Shannon divergence $1/\mathrm{JSD}$ (base 2, 10\,GeV bins on 0--400\,GeV plus overflow \citep{kasieczka2020disco}; random $1\%$ cut gives $79$), and enrichment of the central $68\%$ signal soft-drop mass window. Across architectures, pretraining methods, read-out modes and label budgets from 10k to 100M (\cref{tab:sculpt-app}), every trained tagger enriches the signal mass window by a similar factor ($4.9$--$5.4$ for $W$, $2.6$--$2.8$ for $Z$, $5.7$--$6.7$ for top quarks, $3.8$--$4.4$ for \Hbb, versus $7.2$, $3.8$, $11.9$ and $11.8$ for a pure mass window). Only a linear probe on a random encoder sculpts less ($2.8$, $1.0$, $2.5$, $1.0$), because it barely separates the classes ($\varepsilon_S=16$--$32\%$). A $\tau_{21}$ cut pushes passing QCD jets to high mass (median $187$\,GeV vs.\ $76$--$77$\,GeV for fine-tuned $W$ taggers and $23$\,GeV for all QCD), depleting the $W$ window, whereas $\tau_{32}$ sculpts less while still enriching the top window by $2.4\times$.

\begin{table*}[t]
\caption{\textbf{Every tagger with a trained encoder enriches QCD jets at the signal mass by a similar factor.} Cut at $1\%$ QCD efficiency on $p_S/(p_S+p_{\mathrm{QCD}})$; 500k test jets (50k QCD). $\varepsilon_S$: signal efficiency (\%). $1/\mathrm{JSD}$: inverse Jensen--Shannon divergence between soft-drop mass distributions of all and passing QCD jets (large: little sculpting). Enr.: enrichment of the central $68\%$ signal mass window. One seed per tagger. $N$-subjettiness ratio: $\tau_{21}$, and $\tau_{32}$ for \Tbqq.}
\label{tab:sculpt-app}
\begin{ruledtabular}
\begin{tabular}{llcccccccccccc}
& & \multicolumn{3}{c}{\Wqq} & \multicolumn{3}{c}{\Zqq} & \multicolumn{3}{c}{\Tbqq} & \multicolumn{3}{c}{\Hbb} \\
\cline{3-5}\cline{6-8}\cline{9-11}\cline{12-14}
& & $\varepsilon_S$ & $1/\mathrm{JSD}$ & Enr. & $\varepsilon_S$ & $1/\mathrm{JSD}$ & Enr. & $\varepsilon_S$ & $1/\mathrm{JSD}$ & Enr. & $\varepsilon_S$ & $1/\mathrm{JSD}$ & Enr. \\
\colrule
\multirow{4}{*}{\shortstack{Fine-tuned,\\1M labels}} & \hjS & 65 & 2.7 & 5.0 & 62 & 3.0 & 2.6 & 94 & 2.2 & 6.3 & 97 & 4.8 & 4.4 \\
 & \hjD & 66 & 2.9 & 4.9 & 63 & 3.0 & 2.6 & 96 & 2.1 & 6.7 & 97 & 5.7 & 4.2 \\
 & MPM-S & 64 & 2.6 & 5.2 & 61 & 2.8 & 2.6 & 94 & 2.2 & 6.3 & 97 & 4.9 & 4.3 \\
 & From scratch (S) & 61 & 2.4 & 5.4 & 60 & 2.6 & 2.8 & 92 & 2.1 & 6.6 & 96 & 4.7 & 4.3 \\
\cline{1-14}
\multirow{2}{*}{\shortstack{Fine-tuned,\\\hjS}} & 10k labels & 51 & 2.4 & 5.1 & 47 & 2.6 & 2.8 & 86 & 2.3 & 5.7 & 92 & 6.3 & 3.8 \\
 & 100M labels & 68 & 2.7 & 5.1 & 66 & 2.9 & 2.6 & 97 & 2.2 & 6.6 & 98 & 5.6 & 4.0 \\
\cline{1-14}
Linear, 1M & \hjS & 57 & 2.4 & 5.1 & 55 & 2.7 & 2.7 & 91 & 2.1 & 6.5 & 95 & 4.7 & 4.4 \\
\cline{1-14}
\multirow{2}{*}{Cuts} & Mass window & 15 & 1.2 & 7.2 & 14 & 1.1 & 3.8 & 14 & 1.1 & 11.9 & 12 & 1.1 & 11.8 \\
 & $N$-subjettiness ratio & 4 & 2.5 & 0.1 & 4 & 2.5 & 0.3 & 30 & 6.5 & 2.4 & 5 & 2.5 & 0.9 \\
\end{tabular}
\end{ruledtabular}
\end{table*}

\subsection{Saturation of tagging accuracy}
\label{app:ceiling}

\noindent Across all three tagging benchmarks (\cref{fig:errors}), distinct fine-tuned taggers misclassify largely the same jets and probability averaging yields no meaningful gain: on JetClass at 1M labels (\hjS, \hjW, MPM-S, MPM-W and scratch S on 500k test jets), the best single model reaches $83.85\%$ ($16.1\%$ errors, $+1.5$ points over 100k labels), the ensemble average reaches $83.68\%$, $11.9\%$ of jets are missed by all five models, and any pair errs jointly $4.5$--$5.3\times$ more often than independent errors; on quark/gluon jets at 1.6M labels (\hjS, \hjW, MPM-S, scratch), best is $84.14\%$, average $84.16\%$, $13.5\%$ missed by all, pairwise overlap $5.6$--$5.9\times$, and 100k-to-1.6M gain $+0.9$ points; on top tagging at 1.2M labels (kinematics-only \hjS, MPM-S, scratch), best is $94.22\%$, average $94.14\%$, $4.6\%$ missed by all, pairwise overlap $13.5$--$14.7\times$, and 100k-to-1.2M gain $+0.5$ points. At 100M JetClass labels, the $0.1$-point training-seed spread in \cref{sec:bench-errors} comes from five-seed retrainings of ParT, MIParT-L and L-GATr \citep{favaro2025lloca} (our two mass-fine-tuned \hjS{} runs reach $86.17\%$ and $86.16\%$).

\paragraph{Shared errors, top-$k$ accuracy, and ensembling.} On JetClass at 1M labels, the $11.9\%$ of jets missed by all five models ($11.4\%$ adding \hjD) concentrate in \Zqq{} ($26.8\%$ missed; $22.5\%$ of shared errors), QCD ($20.0\%$; $16.8\%$), \Wqq{} ($17.5\%$; $14.7\%$), \Hgg{} ($16.9\%$; $14.2\%$), and \Hcc{} ($14.6\%$; $12.2\%$), versus $1.3$--$3.3\%$ for \Tbl, \Hlnu{} and \Tbqq. Across every 1M model, the five largest off-diagonal confusions are identical ($Z$ to $W$, $W$ to $Z$, \Hgg{} to \Hfq{}, QCD to \Hgg{}, and \Hfq{} to \Hgg{}), accounting for $35\%$ of all-model shared errors at 1M and $37\%$ of all errors ($5.0\%$ of jets) of the 100M average (top ten account for $54\%$; $Z\leftrightarrow W$ alone for $20\%$). Across six 100M mass-fine-tuned taggers on the 20M test jets (\hjD, \hjW, \hjSd, \hjS{} with/without mass pretraining, and our ParT), the true class is the second choice for $65$--$66\%$ of errors (top-2 accuracy $95.20$--$95.49\%$ with masses, $94.78$--$95.06\%$ without) and in the top three for $86$--$87\%$ ($98.05$--$98.20\%$). The best pair average (\hjD{} with \hjW{}, $86.60\%$) beats \hjD{} ($86.57\%$) by only $0.02$ points ($86.598\%$ vs.\ $86.574\%$), while averaging all six ($86.46\%$) or fitting a logistic-regression combiner ($86.56\%$ vs.\ $86.58\%$ for \hjD) gives no gain; all six misclassify the same $11.0\%$ of test jets ($82\%$ of \hjD's errors; mean predicted probability $0.66$ vs.\ $0.16$ on the true class, compared with $0.90$ on correct jets). Scaling from 1M to 100M labels fixes only $10.8\%$ of the jets missed by all five 1M models ($8.8\%$ with \hjD), and $72\%$ of 100M \hjS's own errors lie inside that shared set.

\section{Anomaly detection: protocols and read-outs}
\label{app:anomaly}

\subsection{Weak supervision on JetClass}
\label{app:anomaly-jetclass}

\noindent \Cref{tab:cwola-app} gives the per-signal weak-supervision results behind \cref{fig:anomaly}a. Each run trains a logistic regression on standardised jet features (AdamW, lr $10^{-3}$, wd $10^{-2}$, batch 1024, $80\%/20\%$ split, early stopping patience 8, keeping lowest held-out loss) to separate 50k pure QCD jets from a 50k mixture containing $0.5\%$ to $10\%$ signal (\Hbb, \Tbqq, \Hfq{} or \Wqq; drawn from 100k training jets per class, up to 128 particles). Evaluation scores 50k QCD and 50k signal test jets using maximal significance improvement $\varepsilon_S/\sqrt{\varepsilon_B}$ for $\varepsilon_B\ge 10^{-3}$ ($\ge 50$ QCD jets), averaged over three seeds varying mixtures and splits (plus a single fully labelled 50k-vs-50k reference). The observables baseline uses scikit-learn \texttt{HistGradientBoostingClassifier} on seven observables ($m_{\mathrm{SD}}$, $\tau_{21}$, $\tau_{32}$, $\tau_{43}$, multiplicity, $\log\pt$, $\eta$), choosing the lower held-out loss between (lr $0.05$, 15 leaves) and (lr $0.1$, 31 leaves); logistic regression on observables is weaker from $1\%$ signal upward.

\begin{table}[t]
\caption{\textbf{Weak supervision on JetClass, per signal} (maximal significance improvement, mean over three seeds; logistic regression on the jet features, boosted trees on the observables). Columns: signal fraction in the mixture.}
\label{tab:cwola-app}
\footnotesize
\setlength{\tabcolsep}{2.5pt}
\begin{ruledtabular}
\begin{tabular}{lccccccc}
& \multicolumn{3}{c}{\Hbb} & \multicolumn{3}{c}{\Tbqq} & \Wqq \\
\cline{2-4}\cline{5-7}\cline{8-8}
Model & 0.5\% & 1\% & 2\% & 0.5\% & 1\% & 2\% & 2\% \\
\colrule
\multicolumn{8}{l}{\emph{\textbf{Ours}}} \\
\colrule
\hjS & 7.7 & 13.0 & 17.0 & 1.9 & 8.4 & 12.5 & 3.1 \\
\hjSd & 5.3 & 14.1 & 17.3 & 1.7 & 6.4 & 13.4 & 3.0 \\
\hjW & 1.4 & 5.3 & 12.0 & 1.6 & 5.3 & 13.5 & 1.3 \\
\hjD & 4.9 & 13.2 & 17.8 & 3.1 & 8.9 & 15.9 & 2.6 \\
\colrule
\multicolumn{8}{l}{\emph{Other self-supervised and references}} \\
\colrule
\hjP{} & 1.0 & 1.1 & 1.4 & 1.0 & 1.1 & 1.1 & 1.0 \\
MPM-S & 1.7 & 8.5 & 14.2 & 1.2 & 2.5 & 7.4 & 1.5 \\
MPM-W & 1.7 & 4.5 & 11.6 & 1.3 & 2.4 & 6.0 & 1.5 \\
Random encoder & 1.0 & 1.0 & 1.0 & 1.0 & 1.0 & 1.0 & 1.0 \\
Observables & 1.0 & 1.2 & 2.3 & 2.4 & 4.6 & 5.4 & 3.6 \\
\end{tabular}
\end{ruledtabular}
\end{table}

\subsection{LHC Olympics}
\label{app:anomaly-lhco}

\noindent We use the second version of the LHC Olympics R\&D dataset \citep{kasieczka2021lhco,kasieczka2019lhcodata} ($\hat p_{\mathrm{T},\min}=500$\,GeV; 1M QCD dijet events plus 100k two-prong and 100k three-prong $W'(3.5\,\text{TeV})\to X(500)\,Y(100)$ events, up to 700 massless particles per event, trigger $\pt>1.2$\,TeV). Anti-$k_\mathrm{T}$ ($R=1.0$) clustering in FastJet keeps the two leading jets ($J_1$ lighter, 128 particles each) fed to our kinematics-only encoders (distilled on JetClass $R=0.8$, $\pt\in[500,1000]$\,GeV; \hjP{} has no kinematics-only encoder). Our clustering and $N$-subjettiness ($\beta=1$, WTA $k_\mathrm{T}$ axes) reproduce both distributed feature files event by event ($|\Delta m_J|<0.01$\,GeV, $|\Delta m_{JJ}|<0.1$\,GeV, median $|\Delta\tau_{21}|<0.01$). The signal region $3.3<m_{JJ}<3.7$\,TeV holds 121{,}350 background events (two fewer than 121{,}352 in \citet{hallin2022cathode} on the lower rounding edge), 75{,}299 two-prong and 79{,}789 three-prong signal events.

Following the idealised anomaly detector split \citep{hallin2022cathode,finke2024trees}, 121{,}350 background events plus $n\in\{300,500,772,1000,2000,5000\}$ injected signal events ($772$ corresponds to 1000 in the full sample, $S/B\approx 0.6\%$) are contrasted against a 272k background template and tested on 340k background and 20k signal events over three seeds, reporting maximal significance improvement where relative $\varepsilon_B$ uncertainty is $\le 20\%$. Frozen read-outs concatenate $J_1$ and $J_2$ jet features, fit 32 unlabelled principal components on each split's training events, and train an ensemble of ten \texttt{HistGradientBoostingClassifier} models (up to 300 iterations, $20\%$ early stopping), matching the 4- and 56-observable baselines. End-to-end fine-tuning of kinematics-only \hjS{} and \hjD{} uses OmniLearn's published recipe \citep{mikuni2025omnilearnprd} (Lion $\beta=(0.95,0.99)$, zero weight decay, per-tensor clip $1$, lr $3\times10^{-5}$ head / $3\times10^{-6}$ encoder, 3-epoch flat + 10-epoch cosine stopped at epoch 10, batch 128, $90\%/10\%$ split, max/mean residual head, last-epoch weights). \Cref{tab:lhco-app} lists all curves in \cref{fig:anomaly}b, c. Scanning 8, 16, 32 and 56 principal components shows a broad optimum around 16--32: 8 components collapse wider encoders (\hjD{} drops to $7.2$ at 772 two-prong events), 16 and 32 stay within $\approx 3$ points (with 16 lifting \hjD/\hjW{} to $12.5/14.3$ vs.\ $8.7/9.2$ at 300 three-prong events), and 56 components hurt small injections yet match Finke's 56-observable supervised ceiling on two prongs ($58.5$--$59.1$ vs.\ $58.1$) and approach it on three ($41.1$--$45.8$ vs.\ $47.7$).

\begin{table*}[t]
\caption{\textbf{On the LHC Olympics in the standard split, fine-tuned \ours{} reaches the highest significance from 772 (two prongs) and 1000 (three prongs) signal-region events upward, while frozen features with boosted trees remain robust at 300 to 500 events.} Idealised anomaly detector in the standard split (121k background plus signal vs.\ 272k template; 340k background and 20k signal test events); maximal significance improvement under the $20\%$ background-efficiency uncertainty rule, mean over three seeds. Columns give the number of signal events injected in the signal region ($772$ is the standard benchmark); Labels denotes the same tree classifier trained with truth labels. Fine-tuned models use OmniLearn's published recipe and last-epoch weights. Frozen encoders use 32 principal components fitted without labels on each split's training events and a 10-tree boosted ensemble, matching the observable baselines.}
\label{tab:lhco-app}
\footnotesize
\begin{ruledtabular}
\begin{tabular}{llcccccccccccccc}
& & \multicolumn{7}{c}{Two prongs} & \multicolumn{7}{c}{Three prongs} \\
\cline{3-9}\cline{10-16}
& Injected events & 300 & 500 & 772 & 1000 & 2000 & 5000 & Labels & 300 & 500 & 772 & 1000 & 2000 & 5000 & Labels \\
\colrule
\multicolumn{16}{c}{\emph{Fine-tuned (published OmniLearn recipe, last epoch)}} \\
\colrule
\multirow{2}{*}{\ours} & S & 5.3 & 27.1 & \textbf{55.4} & \textbf{56.3} & 61.3 & 67.2 & -- & 1.1 & 1.8 & \textbf{28.2} & \textbf{47.0} & \textbf{56.9} & 59.2 & -- \\
& D & 5.9 & \textbf{33.8} & 40.7 & 42.9 & \textbf{61.6} & \textbf{68.1} & -- & 1.0 & 2.2 & 14.7 & 27.8 & 51.8 & \textbf{59.7} & -- \\
\cline{1-16}
\multicolumn{2}{l}{OmniLearn} & 1.0 & 5.7 & 21.8 & 23.1 & 28.9 & 25.7 & -- & 1.0 & 3.2 & 12.4 & 19.1 & 23.9 & 33.6 & -- \\
\colrule
\multicolumn{16}{c}{\emph{Frozen features, 32 principal components + 10 boosted trees}} \\
\colrule
\multirow{4}{*}{\ours} & S & 9.2 & 21.1 & 29.0 & 31.7 & 34.3 & 39.8 & 51.4 & 1.0 & 8.0 & 15.1 & 19.7 & 24.0 & 26.6 & 37.1 \\
& S-distilled & 9.7 & 23.5 & 25.3 & 26.4 & 31.7 & 36.3 & 50.9 & 3.4 & 17.0 & 17.6 & 18.6 & 22.3 & 27.6 & 41.0 \\
& W & \textbf{20.4} & 25.1 & 25.2 & 26.3 & 29.4 & 34.5 & 53.5 & \textbf{9.2} & 16.9 & 19.9 & 21.6 & 23.8 & 26.4 & 38.5 \\
& D & 16.3 & 24.4 & 26.2 & 27.2 & 28.9 & 33.5 & 57.3 & 8.7 & \textbf{18.9} & 19.3 & 19.5 & 22.5 & 27.0 & 39.7 \\
\cline{1-16}
\multicolumn{2}{l}{MPM-S} & 10.6 & 18.0 & 21.9 & 24.1 & 30.4 & 36.1 & 44.8 & 1.1 & 3.3 & 8.9 & 12.2 & 15.9 & 20.0 & 32.5 \\
\multicolumn{2}{l}{MPM-W} & 13.9 & 20.0 & 25.0 & 25.8 & 29.7 & 35.5 & 46.7 & 2.9 & 6.7 & 13.9 & 14.8 & 15.5 & 17.0 & 24.9 \\
\multicolumn{2}{l}{OmniLearn (frozen)} & 6.5 & 15.8 & 18.5 & 20.0 & 25.9 & 31.1 & 46.8 & 2.5 & 8.3 & 10.9 & 10.8 & 12.7 & 15.4 & 29.9 \\
\multicolumn{2}{l}{Random encoder} & 1.1 & 3.3 & 8.9 & 11.7 & 15.2 & 18.0 & 26.7 & 1.0 & 1.1 & 2.0 & 4.8 & 9.5 & 10.8 & 15.5 \\
\colrule
\multicolumn{16}{c}{\emph{Observables + 10 boosted trees}} \\
\colrule
\multicolumn{2}{l}{Standard (4)} & 5.4 & 12.7 & 15.4 & 15.4 & 16.4 & 16.5 & 15.9 & 1.3 & 1.9 & 4.8 & 5.7 & 6.3 & 6.5 & 6.6 \\
\multicolumn{2}{l}{Substructure (56)} & 19.6 & 30.3 & 34.1 & 35.3 & 41.1 & 45.3 & \textbf{58.1} & 2.3 & 12.2 & 26.4 & 31.2 & 33.6 & 36.0 & \textbf{47.7} \\
\end{tabular}
\end{ruledtabular}
\end{table*}

\subsection{Single-block read-outs}
\label{app:anomaly-density}

\paragraph{Single-block and PCA weak supervision.} Comparing four-block jet features against single-block [max, mean] features and 32 unlabelled principal components on $1\%$ JetClass weak supervision (four-signal, three-seed mean; rerun spread $\le 0.8$; boosted trees on observables reach $2.3$) shows that a single deep block outperforms jet features for every pretrained model except \hjP{} (which never exceeds $1.1$; random stays at $1.0$). Specifically, best-block / jet-features / 32-PC maximal significance improvements are $7.2$ (block 7) / $6.7$ / $5.6$ for \hjS, $7.9$ (block 8) / $6.7$ / $5.2$ for \hjSd, $5.7$ (block 8) / $3.6$ / $5.3$ for \hjW, $7.6$ (block 16) / $6.3$ / $4.2$ for \hjD, $4.5$ (block 6) / $3.3$ / $2.2$ for MPM-S, and $4.7$ (block 5) / $2.3$ / $2.1$ for MPM-W. At $0.5\%$ signal, \hjW's block 8 ($2.8$) and 32 principal components ($2.9$) likewise remove most of the deficit of its 4096-dimensional jet features ($1.5$, against $2.6$ for \hjS).

\section{Representation depth and physics-analysis details}
\label{app:scaling}
\label{app:physics}

\subsection{Block profiles, particle identity, and distillation}
\label{app:scaling-blocks}
\label{app:scaling-abstraction}
\label{app:scaling-distill}

\noindent \Cref{tab:profile-app} gives per-block linear read-outs for \hjS, \hjW{} and \hjD{} (using single-block [max, mean] jet features on 5k training and 5k test jets per class for class accuracy and within-class regressions, and the jets of \cref{app:phys-seg} for segmentation, $Z$ flavour and $e/\mu$): across all three encoders, $e/\mu$ peaks in block 1, $m_{\mathrm{SD}}$ and two-prong segmentation peak at mid-depth (blocks 3--4 in \hjS/\hjW, block 6 in \hjD), and class accuracy rises to the final blocks, with \hjD{} spreading this hierarchy across 16 layers. \Cref{tab:ladder-depth-app} extends these block read-outs to the full design ladder, the four runs with and without each term, MPM-S/W, \hjP, and two preliminary target controls (\emph{Codebook only} and \emph{Property targets} predicting type, charge, kinematics and impact parameters directly), adding linear and two-layer 256-unit GELU MLP orientation probes (10k test jets; raw sorted particles give MLP $R^2=0.74$) alongside aligned-EMD correlations and lepton flavour (\cref{fig:depth-org}).

\begin{table*}[t]
\caption{\textbf{All three encoders keep particle identity in the first blocks, kinematics in the middle blocks and the class in the last blocks, and \hjD{} spreads this sequence over more blocks.} Linear read-outs from the output of each block. Class: ten-class accuracy from the jet features of the block. $m_{\mathrm{SD}}$, $\tau_{32}$: within-class $R^2$ of a ridge regression from the jet features of the block. Two-prong segmentation: instance mean IoU of a linear read-out of each particle's embedding (soft-drop prongs and groomed particles). $Z$ flavour and $e/\mu$: balanced accuracy of a linear read-out of the jet features of the block (chance 33 and 50).}
\label{tab:profile-app}
\begin{ruledtabular}
\begin{tabular}{llcccccccccccccccc}
& Block & 1 & 2 & 3 & 4 & 5 & 6 & 7 & 8 & 9 & 10 & 11 & 12 & 13 & 14 & 15 & 16 \\
\colrule
\multirow{3}{*}{\shortstack[l]{Class\\accuracy (\%)}} & S & 65.0 & 68.5 & 72.0 & 74.1 & 76.0 & 77.6 & 78.2 & 78.4 &  &  &  &  &  &  &  &  \\
 & W & 65.7 & 70.2 & 73.7 & 75.5 & 77.3 & 78.4 & 78.7 & 79.2 &  &  &  &  &  &  &  &  \\
 & D & 63.2 & 66.4 & 68.0 & 70.4 & 72.1 & 73.8 & 75.0 & 76.2 & 77.5 & 78.4 & 79.4 & 79.7 & 80.2 & 80.6 & 80.5 & 80.6 \\
\cline{1-18}
\multirow{3}{*}{$m_{\mathrm{SD}}$ ($R^2$)} & S & 0.72 & 0.74 & 0.77 & 0.77 & 0.77 & 0.77 & 0.76 & 0.75 &  &  &  &  &  &  &  &  \\
 & W & 0.74 & 0.77 & 0.77 & 0.77 & 0.76 & 0.76 & 0.76 & 0.75 &  &  &  &  &  &  &  &  \\
 & D & 0.73 & 0.75 & 0.76 & 0.78 & 0.78 & 0.78 & 0.78 & 0.78 & 0.78 & 0.78 & 0.77 & 0.77 & 0.76 & 0.76 & 0.76 & 0.75 \\
\cline{1-18}
\multirow{3}{*}{$\tau_{32}$ ($R^2$)} & S & 0.32 & 0.46 & 0.52 & 0.54 & 0.57 & 0.59 & 0.60 & 0.61 &  &  &  &  &  &  &  &  \\
 & W & 0.27 & 0.45 & 0.53 & 0.57 & 0.62 & 0.62 & 0.63 & 0.63 &  &  &  &  &  &  &  &  \\
 & D & 0.24 & 0.36 & 0.46 & 0.52 & 0.54 & 0.57 & 0.58 & 0.61 & 0.62 & 0.64 & 0.64 & 0.64 & 0.64 & 0.64 & 0.64 & 0.64 \\
\cline{1-18}
\multirow{3}{*}{\shortstack[l]{Segment-\\ation (\%)}} & S & 66.8 & 71.8 & 72.4 & 72.7 & 72.3 & 71.9 & 71.2 & 70.2 &  &  &  &  &  &  &  &  \\
 & W & 68.0 & 72.8 & 74.5 & 74.9 & 74.7 & 74.2 & 73.4 & 72.8 &  &  &  &  &  &  &  &  \\
 & D & 64.2 & 70.3 & 72.1 & 73.6 & 74.0 & 74.5 & 74.3 & 74.4 & 74.2 & 73.6 & 72.9 & 72.5 & 71.7 & 70.5 & 69.9 & 69.6 \\
\cline{1-18}
\multirow{3}{*}{$Z$ flavour (\%)} & S & 68.5 & 70.6 & 72.8 & 75.2 & 77.7 & 83.1 & 84.3 & 85.6 &  &  &  &  &  &  &  &  \\
 & W & 72.7 & 71.9 & 75.6 & 82.4 & 86.3 & 88.1 & 88.5 & 88.7 &  &  &  &  &  &  &  &  \\
 & D & 70.2 & 70.6 & 71.4 & 72.7 & 73.8 & 76.3 & 79.1 & 81.4 & 85.1 & 86.4 & 87.9 & 88.8 & 89.5 & 88.7 & 89.8 & 88.4 \\
\cline{1-18}
\multirow{3}{*}{$e/\mu$ (\%)} & S & 59.8 & 58.6 & 56.1 & 56.0 & 58.0 & 59.4 & 56.0 & 54.8 &  &  &  &  &  &  &  &  \\
 & W & 66.2 & 61.9 & 59.5 & 57.1 & 53.9 & 56.1 & 54.5 & 57.2 &  &  &  &  &  &  &  &  \\
 & D & 67.8 & 67.6 & 63.6 & 58.3 & 62.0 & 57.3 & 58.7 & 55.8 & 56.4 & 55.5 & 56.9 & 56.5 & 56.7 & 57.7 & 58.2 & 58.3 \\
\end{tabular}
\end{ruledtabular}
\end{table*}

\begin{table*}[t]
\caption{\textbf{Only pairing context self-distillation with multi-depth latent supervision drives deep-block refinement and orientation shedding; lepton-flavour loss begins at block 1 whenever the codebook or self-distillation is added.} Summary of per-block linear read-outs at block 1, mid-depth (block 4 of 8, or block 8 of 16 for \hjD{}), and the final block across main encoders, the design ladder (\cref{sec:building}), the four runs with and without each term (\cref{sec:everydepth}), and preliminary target controls. Class: ten-class accuracy (\%). $\tau_{32}$: within-class ridge $R^2$. Orientation: $R^2$ predicting the jet principal energy-flow axis from pooled block features using a linear probe (Lin.) and a nonlinear multilayer perceptron (MLP). Aligned EMD: per-class-pair between-class (Betw.) and within-class (With.) Spearman correlation. $e/\mu$: balanced lepton-flavour accuracy (\%) in \Tbl{} jets. Dashes denote combinations not evaluated.}
\label{tab:ladder-depth-app}
\footnotesize
\setlength{\tabcolsep}{2.5pt}
\begin{ruledtabular}
\begin{tabular}{llccccccc}
& & Class (\%) & $\tau_{32}$ ($R^2$) & \multicolumn{2}{c}{Orientation ($R^2$)} & \multicolumn{2}{c}{Aligned EMD} & $e/\mu$ (\%) \\
\cline{5-6}\cline{7-8}
& Model & b1/mid/end & b1/mid/end & Lin.\ b1${\to}$end & MLP b1${\to}$end & Betw.\ b1${\to}$end & With.\ b1${\to}$end & b1${\to}$end \\
\colrule
\multirow{7}{*}{\shortstack[l]{Main\\encoders}} & \hjS{} (step 5) & 65.0/74.1/78.4 & 0.32/0.54/0.61 & $0.75{\to}0.46$ & $0.86{\to}0.49$ & $0.27{\to}0.18$ & $0.24{\to}0.24$ & $59.8{\to}54.8$ \\
 & \hjW & 65.7/75.5/79.2 & 0.27/0.57/0.63 & $0.82{\to}0.67$ & $0.93{\to}0.64$ & $0.27{\to}0.22$ & $0.25{\to}0.23$ & $66.2{\to}57.2$ \\
 & \hjD{} (16 blks) & 63.2/76.2/80.6 & 0.24/0.61/0.64 & $0.79{\to}0.52$ & $0.90{\to}0.51$ & $0.23{\to}0.15$ & $0.22{\to}0.17$ & $67.8{\to}58.3$ \\
 & MPM-S & 64.5/74.5/75.9 & 0.28/0.48/0.50 & $0.79{\to}0.79$ & $0.92{\to}0.88$ & $0.24{\to}0.27$ & $0.23{\to}0.30$ & $63.1{\to}56.7$ \\
 & MPM-W & 67.0/77.9/78.5 & 0.34/0.54/0.53 & $0.82{\to}0.83$ & $0.92{\to}0.91$ & $0.24{\to}0.25$ & $0.22{\to}0.30$ & $57.8{\to}64.3$ \\
 & \hjP{} (step 0) & 54.8/60.5/60.5 & 0.24/0.29/0.29 & $0.38{\to}0.37$ & $0.41{\to}0.38$ & $0.12{\to}0.26$ & $0.11{\to}0.23$ & $55.8{\to}55.0$ \\
 & Random (S) & -- & -- & $0.18{\to}0.13$ & $0.42{\to}0.36$ & $0.07{\to}0.07$ & $0.08{\to}0.08$ & -- \\
\cline{1-9}
\multirow{6}{*}{\shortstack[l]{Design\\ladder}} & Step 1 (rank) & 65.1/71.1/71.2 & 0.25/0.40/0.40 & $0.79{\to}0.77$ & -- & $0.22{\to}0.22$ & $0.18{\to}0.22$ & $91.9{\to}95.4$ \\
 & Step 2 (deep pred.) & 63.9/71.3/72.5 & 0.26/0.45/0.48 & $0.79{\to}0.80$ & -- & $0.22{\to}0.25$ & $0.20{\to}0.23$ & $96.6{\to}96.7$ \\
 & Step 3 (C/A subtree) & 67.6/74.5/75.2 & 0.31/0.50/0.48 & $0.79{\to}0.81$ & $0.92{\to}0.89$ & $0.30{\to}0.23$ & $0.25{\to}0.26$ & $97.0{\to}97.7$ \\
 & Step 4 (codebook) & 67.8/75.8/76.4 & 0.34/0.51/0.53 & $0.79{\to}0.80$ & $0.89{\to}0.87$ & $0.27{\to}0.21$ & $0.24{\to}0.24$ & $61.0{\to}57.4$ \\
 & Step 5 (4 blocks) & 66.5/74.2/77.2 & 0.35/0.53/0.59 & $0.80{\to}0.64$ & $0.91{\to}0.68$ & $0.28{\to}0.18$ & $0.25{\to}0.24$ & $65.1{\to}57.5$ \\
 & Step 5 (width 96) & 65.4/74.4/78.0 & 0.32/0.56/0.61 & $0.70{\to}0.48$ & $0.81{\to}0.54$ & $0.29{\to}0.19$ & $0.24{\to}0.22$ & $63.0{\to}55.7$ \\
\cline{1-9}
\multirow{4}{*}{\shortstack[l]{Two-term\\ablation}} & Neither addition & 66.7/73.7/73.6 & 0.32/0.51/0.51 & $0.80{\to}0.80$ & $0.92{\to}0.88$ & $0.29{\to}0.31$ & $0.24{\to}0.31$ & $96.8{\to}97.5$ \\
 & Self-distill.\ only & 65.7/72.0/73.3 & 0.41/0.50/0.52 & $0.74{\to}0.69$ & $0.85{\to}0.78$ & $0.27{\to}0.28$ & $0.23{\to}0.27$ & $62.0{\to}54.3$ \\
 & Multi-depth only & 65.8/71.9/73.7 & 0.30/0.49/0.53 & $0.80{\to}0.75$ & $0.92{\to}0.82$ & $0.21{\to}0.21$ & $0.19{\to}0.24$ & $96.2{\to}92.8$ \\
 & Both combined & 63.3/71.8/76.3 & 0.26/0.50/0.58 & $0.73{\to}0.62$ & $0.83{\to}0.68$ & $0.29{\to}0.24$ & $0.24{\to}0.29$ & $57.7{\to}56.3$ \\
\cline{1-9}
\multirow{2}{*}{\shortstack[l]{Prelim.\\controls}} & Codebook only & 65.4/74.9/76.0 & 0.30/0.47/0.50 & $0.79{\to}0.80$ & $0.92{\to}0.90$ & $0.26{\to}0.26$ & $0.23{\to}0.27$ & $55.2{\to}52.6$ \\
 & Property targets & 67.1/74.9/75.4 & 0.32/0.51/0.49 & $0.79{\to}0.80$ & $0.92{\to}0.88$ & $0.26{\to}0.20$ & $0.22{\to}0.23$ & $96.7{\to}97.3$ \\
\end{tabular}
\end{ruledtabular}
\end{table*}

\begin{table*}[t]
\caption{\textbf{Particle identity, distillation and within-class substructure.} (a) Class-balanced linear read-outs from one hard particle's embedding: macro recall of the particle type and recall of hard electrons from block 1 to the last block ($1\to$last), and the last block at which the recall is still at least $0.99$. (b) JetClass read-outs (\%) of \hjS{}, \hjSd{} and \hjW{}; Rec.: share of the gap between \hjS{} and \hjW{} closed by \hjSd{}; prototypes from $k$ labelled jets per class (\cref{app:phys-cf}). (c) $R^2$ of ridge regressions on jet features inside each JetClass class, averaged over the ten classes; other observables: each observable regressed from the remaining ones. S, W, D, S-dist.: \hjS{}, \hjW{}, \hjD{}, \hjSd{}.}
\label{tab:identity-app}
\label{tab:distill-app}
\label{tab:substructure-app}
\footnotesize
\begin{minipage}[t]{0.36\linewidth}
\centering (a) Particle identity\\[2pt]
\begin{tabular*}{\linewidth}{@{\extracolsep{\fill}}lcccc}
\hline\hline & \multicolumn{2}{c}{Type} & \multicolumn{2}{c}{Electrons} \\
\cline{2-3}\cline{4-5}
& 1$\to$last & $\ge0.99$ & 1$\to$last & $\ge0.99$ \\
\hline
S & $0.98\to0.82$ & -- & $0.93\to0.24$ & -- \\
S-dist. & $0.99\to0.83$ & -- & $0.98\to0.27$ & -- \\
W & $1.00\to0.94$ & 4 & $1.00\to0.74$ & 3 \\
D & $1.00\to0.89$ & 6 & $1.00\to0.54$ & 5 \\
\hline\hline
\end{tabular*}
\end{minipage}\hfill
\begin{minipage}[t]{0.29\linewidth}
\centering (b) Distillation\\[2pt]
\begin{tabular*}{\linewidth}{@{\extracolsep{\fill}}lcccc}
\hline\hline & S & S-dist. & W & Rec. \\
\hline
Linear & 80.21 & 80.81 & 81.84 & $37\%$ \\
kNN & 75.57 & 76.32 & 76.68 & $67\%$ \\
Attentive & 83.35 & 83.72 & 84.02 & $55\%$ \\
Prot., $k=1000$ & 70.8 & 72.0 & 72.2 & $80\%$ \\
Prot., $k=10$ & 65.0 & 66.3 & 65.6 & $>$W \\
Last-block kNN & -- & 77.23 & 76.83 & $>$W \\
Fine-tuned & 85.31 & 85.33 & 85.61 & \\
\hline\hline
\end{tabular*}
\end{minipage}\hfill
\begin{minipage}[t]{0.31\linewidth}
\centering (c) Substructure ($R^2$)\\[2pt]
\begin{tabular*}{\linewidth}{@{\extracolsep{\fill}}lcccc}
\hline\hline & $m_{\mathrm{SD}}$ & $\tau_{21}$ & $\tau_{32}$ & Mult. \\
\hline
S & 0.80 & 0.92 & 0.71 & 0.99 \\
S-dist. & 0.80 & 0.92 & 0.71 & 0.99 \\
W & 0.79 & 0.93 & 0.73 & 0.99 \\
D & 0.79 & 0.92 & 0.72 & 0.99 \\
MPM-S & 0.80 & 0.88 & 0.60 & 0.99 \\
MPM-W & 0.79 & 0.90 & 0.61 & 1.00 \\
\hjP{} & 0.76 & 0.77 & 0.39 & 0.97 \\
Random weights & 0.70 & 0.59 & 0.26 & 0.98 \\
Pooled inputs & 0.29 & 0.26 & 0.09 & 0.78 \\
Other observables & 0.59 & 0.51 & 0.15 & 0.72 \\
\hline\hline
\end{tabular*}
\end{minipage}
\end{table*}

\paragraph{Hard-particle identity by block.} Class-balanced linear read-outs from the embedding of one hard particle ($\pt\ge 2.5\%$ of the jet $\pt$, 20k validation jets, disjoint training and test jets) show how quickly each encoder sheds particle identity with depth (\cref{tab:identity-app}). \hjD{} keeps single-particle identity through more early blocks than \hjW{}, but compresses it further at the output.

\paragraph{Distillation.} Distilling frozen \hjW{} into \hjSd{} recovers part of the gap between \hjS{} and \hjW{} on every frozen read-out, and \hjSd{} surpasses \hjW{} on the last-block kNN read-out and on prototypes from ten jets per class (\cref{tab:distill-app,tab:jetclass,app:phys-cf}). After fine-tuning on 100M labels all three lie within $0.3$ points, showing that \hjS's teacher targets cause most of its jet-level deficit while wider embeddings retain more single-particle detail.

\subsection{Substructure regressions, segmentation, and prong context}
\label{app:phys-substructure}
\label{app:phys-seg}
\label{app:phys-context}

\begin{table*}[t]
\caption{\textbf{Subjet roles and particle context in \Tbqq{} jets.} Subjets: logistic regression on each exclusive-$k_\mathrm{T}$ subjet's mean final embedding, $b$ versus $W$ subjets; $b$ found: share of jets in which the subjet with the highest $b$ score is the $b$ subjet (chance $33.3\%$). Particle context: share of each particle's final-embedding variance explained by its own inputs (Own: MLP and quadratic ridge), and the larger $b$-versus-$W$ AUC of the first two principal components of the remainder (\hjW: first component alone). Trees: boosted decision trees. A supervised boosted classifier on a particle's own inputs separates $b$-prong from $W$-prong particles with an AUC of $0.59$.}
\label{tab:context-app}
\footnotesize
\begin{ruledtabular}
\begin{tabular}{lccccc}
& \multicolumn{2}{c}{Subjets} & \multicolumn{3}{c}{Particle context} \\
\cline{2-3}\cline{4-6}
& AUC & $b$ found (\%) & Own, MLP (\%) & Own, ridge (\%) & Remainder AUC \\
\colrule
\hjS{} & 0.857 & 67.7 & 34 & 27 & 0.73 \\
\hjSd{} & 0.861 & 68.3 & 25 & 19 & 0.72 \\
\hjW{} & 0.875 & 70.3 & 21 & 17 & 0.73 \\
\hjD{} & 0.864 & 68.5 & 47 & 38 & 0.62 \\
MPM-S & 0.839 & 66.1 & 77 & 51 & 0.66 \\
MPM-W & 0.863 & 68.7 & 61 & 40 & 0.52 \\
\hjP{} & 0.739 & 56.9 & 71 & 41 & 0.53 \\
Random weights (S / W) & 0.679 / 0.699 & 49.6 / 51.9 & 49--50 & -- & 0.51 \\
\colrule
Hardest subjet & -- & 41.1 & & & \\
Most displaced subjet & -- & 50.2 & & & \\
Trees on the subjet's observables & 0.808 & 64.1 & & & \\
Trees with pairwise subjet masses & 1.000 & 99.4 & & & \\
\end{tabular}
\end{ruledtabular}
\end{table*}

\paragraph{Within-class substructure regressions.} Ridge regressions from standardised jet features, fitted on 20k training jets and scored on 50k test jets inside each JetClass class and averaged over the ten classes (\cref{sec:phys-content}), give the $R^2$ values of \cref{tab:substructure-app}. The last row regresses each observable from the remaining observables ($\log\pt$, $\eta$, $m_{\mathrm{SD}}$, $\tau_1$--$\tau_4$, multiplicity).

\paragraph{Segmentation and truth labels.} Because JetClass stores no per-particle truth, we label particles in FastJet (massless four-momenta) for \cref{tab:seg,fig:seg}: two-prong jets (\Hbb, \Hcc, \Hgg, \Wqq, \Zqq) use C/A ($R=0.8$) soft-drop grooming ($z_{\mathrm{cut}}=0.1,\beta=0$ \citep{larkoski2014softdrop}; present in $\ge 99.6\%$ of jets) into harder prong, softer prong and groomed radiation; three- and four-quark jets (\Tbqq, \Hfq) use three $\pt$-ordered exclusive-$k_\mathrm{T}$ subjets \citep{catani1993kt,ellis1993kt}; and \Tbqq{} decay roles assign the subjet pair closest to $m_W=80.4$\,GeV (within $20$\,GeV, total three-subjet mass $130$--$210$\,GeV; $83\%$ of train and $81\%$ of test jets) to the two $\pt$-ordered $W$ prongs and the third to $b$. Linear particle classifiers on standardised last-four-block embeddings train on 2k jets per class and test on 1k (405k/203k particles for two prongs, 198k/99k for three subjets, 82k/40k for roles; AdamW lr $10^{-3}$, wd $10^{-4}$, cosine 30 epochs, batch 4096) and are scored by instance mean IoU. JetClass decay codes supply truth labels for \Zqq{} flavour ($393$ $b\bar b$, $322$ $c\bar c$, $1285$ light in 2k training jets) and \Tbl{} lepton flavour ($\ge 97\%$ electron and $\ge 99\%$ muon consistency with constituents), read out by a linear layer on jet features (100 epochs, batch 1024, balanced accuracy).

\paragraph{Prong roles and particle context.} On the first 10k \Tbqq{} validation jets with valid role labels ($83\%$), a five-fold, jet-grouped logistic regression on the $\pt$-weighted mean final embedding of each exclusive-$k_\mathrm{T}$ subjet separates $b$ from $W$ subjets (\cref{tab:context-app}; chance for the $b$-found share $33.3\%$; bootstrap uncertainty $0.003$ in AUC and $0.5$ points in share). On the first 3k jets (151k particles, even/odd jet split), a two-layer 512-unit MLP and a quadratic ridge regression predict each particle's final embedding from its 17 inputs plus the logarithms of its impact-parameter significances. \Cref{tab:context-app} also gives the share of the embedding variance that the particle's own inputs explain and the larger $b$-versus-$W$ AUC of the first two principal components of the remainder.

Tracked block by block, the unsupervised role direction rises to the output only when both context self-distillation and multi-depth supervision are active ($0.73$ in \hjS{} and in step 5 with the wider predictor, $0.68$ with both terms in the four-run ablation, peaking at $0.75$ in block 14 of \hjD{} before easing to $0.65$, while a 32-PC linear read-out holds $0.76$ vs.\ $0.74$ for MPM-W); without that pairing it peaks near block 4 and fades ($0.62$--$0.65\to 0.57$--$0.59$ in steps 3--4; $0.57$ with neither term; $0.71\to 0.56$ over top five PCs in MPM-W, while MPM-S holds $0.67$). In random encoders the remainder instead encodes jet mass ($R^2=0.61$--$0.67$, role AUC $\le 0.55$); own-input variance share alone does not isolate the pairing ($42\%$ multi-depth alone vs.\ $43\%$ combined and $70\%$ self-distillation alone).

\subsection{Distances between jets}
\label{app:phys-metric}

\begin{table*}[t]
\caption{\textbf{Class prototypes and the boosted counterfactual} (\%). Prototypes: accuracy of assigning 50k JetClass test jets to the nearest class prototype, the mean jet features of $k$ labelled jets per class. Counterfactual: share of jets nearest to the $W$ or $Z$ prototype (unit-normalised prototypes from all 200k unmodified test jets, maximum cosine similarity; binomial standard error at most $0.6$ points). Top: accuracy on unmodified \Tbqq{} jets. $b$ removed: \Tbqq{} jets without their $b$ prong. Boosted: the same jets boosted back to the original top-quark $\pt$. Real $W$ and QCD: jets in the $60$ to $100$\,GeV mass window.}
\label{tab:cf-app}
\footnotesize
\begin{ruledtabular}
\begin{tabular}{lccccccc}
& \multicolumn{2}{c}{Prototypes} & \multicolumn{5}{c}{Counterfactual} \\
\cline{2-3}\cline{4-8}
& $k=10$ & $k=1000$ & Top & $b$ removed & Boosted & Real $W$ & QCD \\
\colrule
\hjS{} & 65.0 & 70.8 & 94.4 & 73.7 & 89.3 & 89.1 & 22.6 \\
\hjSd{} & 66.3 & 72.0 & 95.0 & 68.9 & 88.0 & 88.8 & 21.4 \\
\hjW{} & 65.6 & 72.2 & 96.2 & 63.7 & 82.8 & 85.2 & 18.6 \\
\hjD{} & 65.9 & 73.2 & 94.4 & 47.8 & 75.0 & 84.1 & 16.7 \\
MPM-S & 50.3 & 62.3 & 95.1 & 51.5 & 78.2 & 76.2 & 16.6 \\
MPM-W & 45.7 & 60.9 & 89.4 & 35.5 & 69.2 & 67.3 & 13.2 \\
\hjP{} & 28.4 & 42.5 & 73.7 & 11.4 & 67.8 & 60.6 & 25.5 \\
Random weights & 17.5 & 22.5 & 42.5 & 20.6 & 55.5 & 50.8 & 20.7 \\
\end{tabular}
\end{ruledtabular}
\end{table*}

\begin{table}[t]
\caption{\textbf{Distances between jet features agree best with the physics metrics that ignore orientation, for every representation.} Spearman correlation between the Euclidean distance of the standardised jet features and each metric. Computed over all 50M pairs of 10k JetClass test jets; the standard error is about $0.003$. Aligned: both jets are rotated so that the principal axis of their energy flow is vertical, which removes the orientation. Particle list: momentum fractions and positions of the $\pt$-ordered particles. EFPs: the 101 energy flow polynomials up to degree five. For comparison, EMD and spectral EMD agree with each other at $0.51$, and at $0.74$ for aligned jets.}
\label{tab:metric}
\begin{ruledtabular}
\begin{tabular}{lcccc}
& EMD & EMD & LOT & Spectral \\
& & aligned & aligned & EMD \\
\colrule
Pooled inputs & 0.08 & 0.09 & 0.11 & 0.22 \\
Particle list & 0.39 & 0.42 & 0.46 & 0.25 \\
EFPs & 0.20 & 0.41 & 0.41 & 0.77 \\
Random encoder & 0.04 & 0.05 & 0.07 & 0.17 \\
\hjP{} & 0.23 & 0.26 & 0.28 & 0.39 \\
MPM-S & 0.33 & 0.29 & 0.31 & 0.44 \\
MPM-W & 0.31 & 0.31 & 0.31 & 0.38 \\
\hjS & 0.15 & 0.22 & 0.22 & 0.42 \\
\hjW & 0.21 & 0.25 & 0.27 & 0.42 \\
\hjD & 0.12 & 0.15 & 0.16 & 0.31 \\
\end{tabular}
\end{ruledtabular}
\end{table}

\noindent Over all $49{,}995{,}000$ pairs of 10k test jets (1k per class, 80 particles with normalised $\pt$ fractions $\sum_i z_i=1$), we compute Spearman correlations between Euclidean distances of standardised jet features and four physics metrics (standard error $\approx 0.003$ from four disjoint quarters; \cref{tab:metric}): exact network-simplex EMD ($\beta=1, R=0.8$ \citep{komiske2019emd}); \emph{aligned} EMD after rotating each jet's principal $\pt$-flow axis vertical \citep{komiske2019emd,cai2020lot}; linearised optimal transport (LOT) from a 225-point $15\times15$ grid on $|\dEta|,|\dPhi|\le 0.8$ (correlation $0.99$ with exact 2-Wasserstein on 250k pairs \citep{cai2020lot}); and exact $p=2$ orientation-invariant spectral EMD \citep{larkoski2023spectral,gambhir2024specter}. References are the 80 $\pt$-ordered particles' $(z_i,\dEta_i,\dPhi_i)$ list and the logarithms of the 101 degree-$\le 5$ EFPs ($\beta=1$ \citep{komiske2018efp}). Every representation agrees two to three times better with orientation-free spectral EMD than plain EMD, a ratio shared by random weights and pooled inputs and thus driven mainly by pooling; MPM and \hjP{} stay closer than \ours{} to transport metrics because their targets stay closer to particle coordinates.

Tracked block by block against aligned EMD (\cref{fig:metric,tab:metric-block-app}), the between-class correlation, averaged over the 45 distinct class pairs, drops in the deep blocks of \ours{}, stays flat in MPM-S and MPM-W, rises in \hjP{} and stays at $0.07$ to $0.08$ for random weights. Within each class it stays moderate in \hjS{} and \hjW{} and eases in the deepest blocks of \hjD{}, whereas it rises to $0.30$ in MPM-S and MPM-W and to $0.23$ in \hjP{}.

\begin{table}[!htbp]
\caption{\textbf{Agreement of block distances with the aligned EMD} (Spearman correlation over 10k test jets; the data of \cref{fig:metric}). Between: mean over the 45 distinct class pairs. Within: mean over pairs of jets of the same class. First block, highest value (block in brackets) and last block.}
\label{tab:metric-block-app}
\footnotesize
\begin{ruledtabular}
\begin{tabular}{lcccccc}
& \multicolumn{3}{c}{Between classes} & \multicolumn{3}{c}{Within a class} \\
\cline{2-4}\cline{5-7}
& First & Highest & Last & First & Highest & Last \\
\colrule
\hjS{} & 0.27 & 0.29 (4) & 0.18 & 0.24 & 0.29 (5) & 0.24 \\
\hjW{} & 0.27 & 0.27 (1) & 0.22 & 0.25 & 0.25 (1) & 0.23 \\
\hjD{} & 0.23 & 0.25 (6) & 0.15 & 0.22 & 0.25 (7) & 0.17 \\
MPM-S & 0.24 & 0.29 (3) & 0.27 & 0.23 & 0.30 (8) & 0.30 \\
MPM-W & 0.24 & 0.26 (7) & 0.25 & 0.22 & 0.30 (7) & 0.30 \\
\hjP{} & 0.12 & 0.26 (8) & 0.26 & 0.11 & 0.23 (8) & 0.23 \\
Random (S) & 0.07 & 0.08 (6) & 0.07 & 0.08 & 0.08 (6) & 0.08 \\
\end{tabular}
\end{ruledtabular}
\end{table}

\subsection{Class prototypes and boosted counterfactual}
\label{app:phys-cf}

\paragraph{Class prototypes.} Each JetClass test jet (50k) is assigned to the class whose prototype, the mean jet features of $k$ labelled jets per class, lies closest, with no trained head (\cref{tab:cf-app}). All four \ours{} encoders are well ahead of MPM-S, MPM-W, \hjP{} and random weights.

\paragraph{Boosted counterfactual.} From the 20k \Tbqq{} jets of \cref{app:phys-sys}, we keep the $15{,}167$ jets with valid $W$-candidate role labels (\cref{app:phys-seg}), remove the $b$-prong particles, and recompute all inputs centred on the remaining particles (median $\pt=384$\,GeV, median mass $81$\,GeV with $99.5\%$ in $60$--$100$\,GeV; impact parameters unchanged). In the boosted version, a jet-axis Lorentz boost restores the original top-quark $\pt$ (median $585$\,GeV) at fixed mass. Unit-normalised class prototypes are formed from all 200k unmodified test jets, and jets are assigned by maximum cosine similarity (\cref{fig:counterfactual,tab:cf-app}). The $60$ to $100$\,GeV window holds $84\%$ of real \Wqq{} jets and $30\%$ of QCD jets.

\clearpage

\bibliography{refs}

\end{document}